\documentclass[a4paper,12pt]{article}
\usepackage[utf8]{inputenc}
\usepackage[top=1in, bottom=1in, left=1in, right=1in]{geometry}

\usepackage{comment}
\usepackage{color}
\usepackage{amsmath}
\usepackage{amssymb}
\usepackage{amsthm}
\usepackage{graphics}
\usepackage{graphicx}
\usepackage{epstopdf}
\usepackage{epsfig}
\usepackage{comment}
\usepackage{multirow} 
\usepackage{caption}
\usepackage{subcaption}
\usepackage{hyperref}
\usepackage{xurl}
\usepackage{enumerate}
\usepackage{float}
\usepackage{placeins}
\usepackage{natbib}
\usepackage{algorithm}
\usepackage{algorithmic}
\usepackage{amsfonts}
\usepackage{mathtools}
\usepackage{booktabs}
\usepackage{threeparttable}
\usepackage{siunitx}
\usepackage{adjustbox}
\usepackage[doublespacing]{setspace}
\usepackage{titlesec}
\titleformat*{\section}{\large\bfseries}
\titleformat*{\subsection}{\large\bfseries}
\titleformat*{\subsubsection}{\normalsize\bfseries}

\newtheorem{theorem}{Theorem}
\newtheorem{proposition}{Proposition}
\newtheorem{lemma}{Lemma}
\newtheorem{corollary}{Corollary}

\newtheorem{assumption}{Assumption}

\newcommand{\bA}{\mathbf{A}} 
\newcommand{\cA}{\mathcal{A}} 
\newcommand{\ba}{\mathbf{a}}

\newcommand{\bX}{\mathbf{X}} 
\newcommand{\bx}{\mathbf{x}} 
 
\newcommand{\EE}{\mathbb{E}} 
\newcommand{\PP}{\mathbb{P}} 
\newcommand{\cD}{\mathcal{D}} 
\newcommand{\cW}{\mathcal{W}} 
 
\newcommand{\bm}{\mathbf{m}} 
\newcommand{\cM}{\mathcal{M}} 
\newcommand{\cG}{\mathcal{G}}

\usepackage{authblk}

\title{\Large {Matching-Based Evaluation for Dynamic Treatment Regimes}}

\author[1]{Tianyang Jiang}
\author[2]{Mengxin Yu}
\author[3]{Ying-Qi Zhao}
\author[4]{Dylan Small}
\author[1]{Ruoqi Yu\thanks{Address for correspondence. Ruoqi Yu, University of Illinois Urbana-Champaign, Champaign, IL 61820, USA. Email:  ruoqi.yu.ry@gmail.com}}
\affil[1]{Department of Statistics, University of Illinois Urbana-Champaign, Champaign, IL 61820, USA}
\affil[2]{Department of Statistics and Data Science, Washington University in St.\ Louis, St.\ Louis, MO 63130, USA}
\affil[3]{Fred Hutchinson Cancer Center, Seattle, WA 98109, USA}
\affil[4]{Department of Statistics and Data Science, University of Pennsylvania, Philadelphia, PA 19104, USA}
\date{}

\makeatletter
\newcommand{\dwidetilde}[1]{{%
		\mathpalette\double@widetilde{#1}%
}}
\newcommand{\double@widetilde}[2]{%
	\sbox\z@{$\m@th#1\widetilde{#2}$}%
	\ht\z@=.9\ht\z@
	\widetilde{\box\z@}%
}

\titlespacing*{\section}{0pt}{*1}{*0.5}

\renewenvironment{abstract}
{\small
	\begin{center}
		\bfseries \abstractname\vspace{-.5em}\vspace{0pt}
	\end{center}
	\list{}{
		\setlength{\leftmargin}{.05cm}%
		\setlength{\rightmargin}{\leftmargin}%
	}%
	\item\relax}
{\endlist}

\makeatother
\begin{document}
	
	\begin{onehalfspacing}
		\maketitle     
	\end{onehalfspacing}

	\vspace{-20pt}
	
\begin{abstract}
	Dynamic treatment regimes are commonly evaluated by modeling the sequential treatment assignment, the outcome, or both. Such methods can be sensitive to model misspecification and limited empirical support when few individuals with a given history follow the regime. We instead evaluate multiple prespecified regimes from an outcome-blind design perspective. Using treatment and covariate histories alone, we first construct a common matched sample that improves comparability within each treatment-history branch while limiting departure from the target population. We then partition this sample into strata that group units with similar covariate histories and contain a prespecified minimum number of followers of each candidate regime. The estimator weights regime followers using reference probabilities fixed by the matching ratios rather than estimated treatment assignment probabilities. We distinguish errors controlled by design from residual variation due to sampling and sample selection, and give conditions for consistency for the population regime mean. Under an oracle reference design, we show how stratification affects precision and establish asymptotic normality and consistent variance estimation for the matched-sample regime mean. We extend these results to an optional outcome-model augmentation for residual covariate imbalance. An application to two Early Childhood Longitudinal Study cohorts compares grade-retention rules with different thresholds and timing.
\end{abstract}
	
\noindent%
{\it Keywords:} {Design-based inference; Dynamic treatment regime; Matching; Observational study; Stratification; Time-varying confounding.}

	\section{Introduction} \label{sec:intro}

	In many scientific, educational, and policy settings, treatment decisions are made repeatedly over time and adapted to an individual's evolving needs and responses. Such decision processes are naturally studied through dynamic treatment regimes, also called adaptive treatment strategies \citep{lavori_dawson2003,murphy2005}. Examples include repeated adjustment of treatment type or intensity for chronic conditions such as hypertension, depression, and substance abuse \citep{breslin1999,glasgow1989,untzer2001}, as well as decisions about whether to retain or promote a struggling student based on the student's academic progress to date.  
	 
	This paper focuses on regime evaluation, in which the mean outcomes under a small number of prespecified regimes are estimated and compared. This differs from learning an optimal regime through Q-learning, A-learning, or value search \citep{murphy2003optimal,schulte2015q,zhang2013robust}. Evaluation is the relevant task when candidate regimes are specified in advance based on scientific knowledge, established practice, or policy considerations 
	 rather than selected from the data. Even when the regimes are fixed, however, individuals who follow a given regime may differ systematically from the target population and from individuals following other treatment paths. In longitudinal settings, adjustment is further complicated by {time-varying confounding}. Past treatment may affect intermediate covariates that subsequently influence both future treatment and the final outcome \citep{robins1986}.
	
	Existing approaches address time-varying confounding by modeling the sequential treatment-assignment process, the intermediate covariates and final outcome conditional on past history, or both. 
	Inverse probability weighting uses models for the sequential treatment-assignment process to estimate regime-specific means directly \citep{hernan2006comparison,murphy_vanderlaan_robins_2001} or to fit marginal structural models \citep{hernan2001marginal,orellana2010dynamicii}. As the number of decision points increases, however, products of estimated treatment probabilities can become small, producing extreme weights and unstable finite-sample estimates. Outcome-based approaches, including the parametric g-formula implemented through g-computation, avoid inverse weighting by modeling the conditional distributions of the time-varying covariates and the outcome given past treatment and covariate history \citep{naimi2017introduction,robins1986,snowden2011implementation}. Because estimation proceeds recursively, misspecification at any stage can affect the resulting estimate of the regime-specific mean, while limited support may require substantial model-based extrapolation. 
	Semiparametric approaches, including augmented inverse probability weighting, longitudinal targeted minimum loss-based estimation, and doubly robust g-estimation of structural nested mean models, combine treatment-assignment and outcome models and remain consistent if either
	model is correctly specified \citep{bang2005doubly,robins1989,robins1994correcting,vanderlaan2012ltmle}. Double robustness protects against model misspecification rather than limited empirical support. 
	When empirical support for a regime is limited, semiparametric estimators remain subject to extreme weights and extrapolation. Matching has also been used to improve comparability in studies with time-dependent treatments \citep{li2001balanced,lu2005propensity}. Even with good covariate balance at each treatment decision, a longitudinal match can leave few individuals who follow a particular dynamic treatment regime from start to finish.
	
We address these challenges with a design-based approach to estimation and inference for prespecified dynamic treatment regimes. The design consists of two steps. The first step constructs a single outcome-blind matched sample that balances covariate histories between treatment groups within each treatment-history branch and keeps its covariate distribution close to that of the target population. The second step groups units with similar covariate histories into strata and imposes a minimum number of complete followers of each prespecified regime in each relevant branch-stratum cell. The matching ratios fix the reference probabilities that our stratified H\'ajek estimator uses to weight regime followers. We decompose the estimation error into terms controlled by the design and terms due to sampling and sample selection, and give conditions for consistency for the population regime mean. Under an oracle reference design, we characterize how stratification affects conditional precision and establish asymptotic normality and consistent variance estimation for the matched-sample regime mean. We extend these results to an estimator augmented with working outcome models for residual covariate imbalance.
	
	The main advantage of this approach over existing methods is stability under limited empirical support. The weights are bounded by design, and the estimator allows model-free inference for the matched-sample regime mean under an oracle reference design. In addition, covariate balance, target preservation, and regime support are assessed before outcomes are examined. 
	
	We apply the proposed method to grade retention, the practice of
	having a student repeat a grade rather than be promoted to the next grade.
	Evidence on whether retention improves subsequent achievement is mixed \citep{jimerson2001,jacob2009,schwerdt2017}.
	A child promoted in kindergarten may be considered for retention a year later, using updated achievement scores and other information. Rules governing these successive decisions can therefore be represented as dynamic treatment regimes.
	Using two Early Childhood Longitudinal Study cohorts, we compare prespecified achievement-based rules that differ in their score thresholds and in whether retention occurs in kindergarten or in first or second grade. 
	

	\section{Problem Setup}\label{sec:setup}
	
	Let $Q$ denote the fixed target population law represented by the original study population before matching. Consider a longitudinal setting with a time-varying binary treatment $A_k$ at each decision point $k = 1, \dots, K$. Let $X_k$ denote time-dependent covariates measured prior to treatment at time $k$, and let $Y$ denote the final outcome of interest. The observed data for each unit can be written as
	$O = (X_1, A_1, \dots, X_K, A_K, Y)$. 
	We use bold notation to denote histories, for example $\bA_k = (A_1, \dots, A_k)$ and $\bX_k = (X_1, \dots, X_k)$.
	
	A dynamic treatment regime $g = (g_1, \dots, g_K)$ is a sequence of decision rules, where each $g_k$ maps the observed history $H_k=(\bA_{k-1}, \bX_k)$ to a treatment decision at time $k$. Static regimes are special cases in which treatment is fixed at each decision point, regardless of the observed history. Let $\cG$ denote the prespecified set of candidate regimes. Some applications have no further treatment decision after a particular treatment history. 
	We allow such absorbing stopping rules. For simplicity, the formulas in the main paper assume a treatment decision at every stage; Appendix~\ref{app:stopped_decisions} gives the conventions for stopped decisions.
	
	For a given regime $g$, let $Y(g)$ denote the potential outcome that would be observed if treatment were assigned according to $g$ at every time point. The scientific target is the regime-specific mean in the original target population,
	$
	\mu_Q(g)=\EE_Q\{Y(g)\},
	$
	for each prespecified candidate regime, as well as contrasts between these regime-specific means.
%
	Identification of $\mu_Q(g)$ requires consistency, sequential exchangeability, and regime-specific positivity under the target population law $Q$ \citep{hernan2020causal}. 
	\begin{assumption}[Identification in the target population]
		\label{ass:identification_target}
		For each candidate regime $g\in\cG$ and $k=1,\ldots,K$, \\
		(i) consistency: the observed outcome equals the potential outcome under
		the observed treatment sequence;\\
		(ii) sequential exchangeability:
		$Y(g)\perp A_k\mid H_k$ under $Q$ for histories compatible with $g$ through decision point $k-1$, that is, with $A_\ell=g_\ell(H_\ell)$ for $\ell<k$;\\
		(iii) regime-specific positivity:
		$\PP_Q\{A_k=g_k(H_k)\mid H_k\}>0$ almost surely over histories compatible with $g$ through decision point $k-1$.
	\end{assumption}
	Positivity is a population-level identification condition. In a finite sample, however, the treatment $g_k(H_k)$ may be observed only rarely for some histories, even when its conditional probability under $Q$ is strictly positive. Empirical support may therefore be limited without a formal violation of positivity, and this  limited overlap is a primary source of instability in observational regime evaluation and a motivation for the proposed matching method.
	
	Dynamic treatment regimes arise in both sequentially randomized experiments and observational studies. In sequentially randomized experiments, treatment is randomized at each decision point conditional on the observed history, and the assignment probabilities are known by design \citep{murphy2005,almirall2018}. In observational studies, treatment assignment is not controlled by the investigator, and identification relies on adjustment for time-varying confounding under the assumptions above.
	
	To describe the weighting representation on which our method builds, define the sequential treatment-assignment probability under the target population law $Q$ by $e_k(a\mid H_k)=\PP_Q(A_k=a\mid H_k).$ Under the identification assumptions above,
	$$
	\mu_Q(g)
	=\EE_Q\left[Y W(g)\right],
	\textrm{ where }
	W(g)=\prod_{k=1}^K\frac{I\{A_k=g_k(H_k)\}}{e_k\{g_k(H_k)\mid H_k\}}.
	$$
	Since positivity is assumed only for histories relevant to $g$, we set $W(g)=0$ for paths that deviate from $g$. 
In a conventional analysis of observational studies, these probabilities are estimated from the observed data.
	Substituting these estimates into $W(g)$ and normalizing the weights gives
	the H\'ajek IPW estimator \citep{hajek1971,cole2008constructing}. 
The proposed estimator retains this treatment-path weighting structure but uses reference probabilities fixed by the matching design rather than estimated observational treatment assignment probabilities. Because the two probabilities need not coincide, Sections 3 and 4 distinguish the discrepancies controlled by the design from the additional conditions needed to consistently estimate $\mu_Q(g)$.
	
	\section{A Two-Step Matching Design for Dynamic Treatment Regimes}\label{sec:matching}
	
	\subsection{Matching as an outcome-blind design stage}
	
	Matching has a long history as an outcome-blind design tool for observational studies. A wide range of procedures has been developed, including 
	pair and full matching, optimal matching, coarsened exact matching, and optimization-based matching that directly targets covariate balance
	\citep{rosenbaum1989,hansen2004,iacus2012,zubizarreta2012}. 
	For time-dependent treatments, risk-set matching compares individuals initiating treatment at a given time with not-yet-treated individuals who have similar covariate histories \citep{li2001balanced}.  
	These methods allow investigators to assess and improve balance before examining outcomes. In addition, matching can restrict analysis to regions of adequate empirical support and make the tradeoff between covariate comparability and preservation of the target population explicit \citep{stuart2010}. By separating study design from outcome analysis, it supports more objective and interpretable causal analysis and facilitates integration with qualitative analysis \citep{rubin2007,rubin2008,yu2021a}.  
	
	We also use matching as an outcome-blind design step, but the matched sample serves a different purpose. Conventional matching for a single binary treatment and risk-set matching form matched sets for a direct treated-versus-control outcome comparison. Here, using treatment and covariate histories, but not final outcomes, the design selects a common sample for all candidate regimes. 
	
We use a two-step design. The first step constructs the common matched sample. 
The second step groups individuals in the matched sample into strata with similar covariate histories to improve precision. 
The matching ratios fix the proportion of treated individuals within each branch at each decision point. These proportions serve as known probabilities of assigning treatment under a hypothetical sequentially randomized experiment, which we call the reference design. We use these reference probabilities to weight the outcomes of each regime’s observed followers, giving more weight to treatment paths that are less likely under the reference design.
	
	\subsection{Step 1: A common matched sample}
	\label{sec:sequential_matching}
	
We construct the common matched sample sequentially across the $K$ decision points. At each decision point, we select a subset of the sample from the previous decision point, starting with the full sample. Within each group of individuals with the same past treatment history, the selected sample must have the prespecified treated-to-control ratio, and both the covariate imbalance between treatment groups and the departures from target covariate benchmarks must stay within prespecified limits. The requirements from earlier decision points are imposed again at each later decision point. Subject to these requirements, we select as many individuals as possible while penalizing the two kinds of discrepancies.
	
Let $\mathcal M_0=\{1,\ldots,n\}$ denote the original sample. At decision point $k$, a subset $\mathcal M_k\subseteq\mathcal M_{k-1}$ is selected. Let $m_i^{(k)}$ indicate whether unit $i$ belongs to $\mathcal M_k$, so that $m_i^{(0)}=1$ for $i=1,\ldots,n$. The final common matched sample is $\mathcal M=\mathcal M_K$.
For each $k$, we prespecify a treated-to-control matching ratio $\alpha_k:\beta_k$, where $\alpha_k$ and $\beta_k$ are fixed positive integers. 
Then $q_k=\alpha_k/(\alpha_k+\beta_k)$ serves as the corresponding reference treatment probability, determined by the design.
	
	Units sharing the same observed treatment history through decision point $k-1$ form a treatment-history branch. For any
	$
	\ba=(a_1,\ldots,a_{k-1})
	\in
	\cA_{k-1}$, where
	$\cA_{k}=
	\{0,1\}^{k}
	$ for $k\geq 1$ and $\cA_0=\{\emptyset\}$,
	the indicator that unit $i$ belongs to the branch with history 
	$\ba$ is
	$
	I_i^{(k,\ba)}
	=
\mathbb I\{\mathbf A_{i,k-1}=\mathbf a\}$
	and
	$I_i^{(1,\emptyset)}=1$.
	The units selected through the matching for decision
	point $k-1$ and observed in branch $\ba$ form
	$
	\mathcal M_{k-1}(\ba)
	=
	\left\{
	i\in\mathcal M_{k-1}:
	\bA_{i,k-1}=\ba
	\right\}.
	$
	Throughout this subsection, branch-specific targets and constraints are imposed only for branches represented in $\cM_{k-1}$; branches for which $\cM_{k-1}(\ba)=\emptyset$ are omitted.
	
	For notational simplicity, we present the procedure using the observed covariate vector $X_{ik}$, with realized value $x_{ik}$
	and components $x_{ikj}$. 
	In practice, $X_{ik}$ can also include prespecified, outcome-blind transformations, such as polynomial terms, interactions, spline basis functions, or regime-related features (e.g., decision-rule indicators, prior regime-following indicators, and their interactions with covariate histories).  These features can be centered and scaled before matching so that the discrepancies are on comparable scales.
	
	The design imposes two families of constraints at each decision point $k$: covariate balance constraints and target preservation constraints.
	The balance constraints apply to the full covariate history $\bX_k$ because both the treatment decision at $k$ and the outcome may depend on it. We write $\bx_{ik}$ for unit $i$’s realized history and $\bx_{ik,j}$ for its $j$th component. Let $p_k^{(\mathrm{bal})}$ denote the number of balance features in $\bX_k$.
	For a candidate selection vector $\bm=(m_1,\ldots,m_n)$, each decision point $\ell=1,\ldots,k$,
	$\ba\in\cA_{\ell-1}$, and
	$j=1,\ldots,p_\ell^{(\mathrm{bal})}$, define the
	within-branch covariate balance discrepancy
	$	\cD_{j}^{(\ell,\ba,\mathrm{bal})}(\bm)
		=
		\sum_{i=1}^n
		m_i I_i^{(\ell,\ba)}
		\left\{
		\frac{\beta_\ell}{\alpha_\ell} A_{i\ell}\bx_{i\ell,j}
		-
		(1-A_{i\ell})\bx_{i\ell,j}
		\right\}$. 
When the prespecified matching ratio is satisfied, this discrepancy is proportional to the difference between the treated and control means of the covariate history within the corresponding treatment-history branch. 
	
	Target preservation constraints are imposed on the covariates
	$X_k$ measured at decision point $k$, since earlier covariates are already covered by the constraints from earlier decision points. 
	Let $p_k^{(\mathrm{tar})}=p_k$ denote the dimension of $X_k$.
	Let $X_k(\ba)$ denote the potential
	covariate vector that would be observed at decision point $k$ under
	treatment history 
	$\ba\in\cA_{k-1}$. Define the corresponding branch-specific
	potential covariate mean by
	$
	\mu_j^{(k,\ba)}
	=
	\mathbb E_Q\{X_{kj}(\ba)\},
	j=1,\ldots,p_k.
	$
	Because $\mu_j^{(k,\ba)}$ is unknown, we replace it with an empirical benchmark computed from the sample retained through decision point $k-1$ and held fixed in the step-$k$ optimization and all subsequent matching steps. 
	For each branch represented in $\mathcal M_{k-1}$, 
	the benchmark is the mean of $x_{ikj}$ among the units in that branch, weighted by the inverse of the reference probability of their treatment history. This probability is the same for every unit with history $\ba$, so the weights cancel and the benchmark reduces to the branch mean 
$
		\widehat\mu_j^{(k,\ba)}
=\frac{1}{|\mathcal M_{k-1}(\ba)|}\sum_{i\in\mathcal M_{k-1}(\ba)}x_{ikj}.
$
	The quantity $\widehat\mu_j^{(k,\ba)}$ is a recursive design benchmark rather than an unadjusted estimator that is automatically identified with $\mathbb E_Q\{X_{kj}(\ba)\}$. 
	Appendix~\ref{app:target_transfer} discusses when $\widehat\mu_j^{(k,\ba)}$ approximates $\mu_j^{(k,\ba)}$  and how it enters the target calibration discrepancy.
	When an external sample representing the target population is available, the branch-specific target moments may instead be estimated from that sample before matching. 
	Define the sequential target preservation discrepancy by
$		\cD_{j}^{(\ell,\ba,\mathrm{tar})}(\bm)
		=
		\sum_{i=1}^n
		m_i I_i^{(\ell,\ba)}
		\left\{
		x_{i\ell j}
		-
		\widehat\mu_j^{(\ell,\ba)}
		\right\}$. 
	
	Let $C_{\mathrm{bal}}<\infty$ and $C_\mathrm{tar}<\infty$ denote prespecified uniform bounds on the covariate balance and target preservation discrepancies, respectively. These bounds keep both families of discrepancies from growing with the sample size.
	The prespecified nonnegative penalty parameters $\lambda_{j}^{(\ell,\ba,r)}$ can be chosen to prioritize features expected to be more strongly related to the outcome. The step-$k$ sample is then selected by solving
	\begin{equation}\label{eq:step_k_matching}
		\begin{aligned}
			\max_{\bm,\delta}\quad
			&
			\sum_{i=1}^n m_i
			-
			\sum_{\ell=1}^{k}
			\sum_{\ba\in\cA_{\ell-1}}
			\sum_{r\in\{\mathrm{bal},\mathrm{tar}\}}
			\sum_{j=1}^{p_\ell^{(r)}}
			\lambda_{j}^{(\ell,\ba,r)}\delta_j^{(\ell,\ba,r)}
			\\
			\mathrm{s.t.}\quad
			&
			\left|
			\cD_{j}^{(\ell,\ba,r)}(\bm)
			\right|
			\le
			\delta_j^{(\ell,\ba,r)}, \quad
			\ell=1,\ldots,k,\ 
			\ba\in\cA_{\ell-1},\ 
			r\in\{\mathrm{bal},\mathrm{tar}\},\ 
			j=1,\ldots,p_\ell^{(r)},
			\\
			&
			\beta_\ell
			\sum_{i=1}^n
			m_i I_i^{(\ell,\ba)}A_{i\ell}
			=
			\alpha_\ell
			\sum_{i=1}^n
			m_i I_i^{(\ell,\ba)}(1-A_{i\ell}), \quad
			\ell=1,\ldots,k,\ 
			\ba\in\cA_{\ell-1},
			\\
			&
			m_i\le m_i^{(k-1)},
			\quad
			m_i\in\{0,1\},
			\ 
			i=1,\ldots,n,
			\\
			&
			0\le\delta_j^{(\ell,\ba,r)}
			\le C_{r},
			\quad
			\ell=1,\ldots,k,\ 
			\ba\in\cA_{\ell-1},\ r\in\{\mathrm{bal},\mathrm{tar}\},\ 
			j=1,\ldots,p_\ell^{(r)}.
		\end{aligned}
	\end{equation}
	The nesting constraint $m_i\le m_i^{(k-1)}$ prevents units discarded at an earlier decision point from reentering the matched sample. Reimposing earlier-stage constraints ensures that subsequent selections continue to satisfy the prespecified discrepancy bounds, although the mean balance attained at earlier steps need not be preserved exactly.

	Let $(m_1^{(k)},\ldots,m_n^{(k)})$ be the selection vector from an optimal solution at step $k$, and set 
	$
	\mathcal M_k
	=
	\left\{
	i:m_i^{(k)}=1
	\right\}.
	$
	Repeating this procedure for $k=1,\ldots,K$ yields the final common matched sample $\mathcal M=\mathcal M_K$, with size $N=|\mathcal M|$. 
	
%
%
%
%
%
%
%
%

	\subsection{Step 2: Stratification of the matched sample}
	\label{sec:multi_time_stratification}
	
Even with good balance after the first step, individuals in the same treatment-history branch can have quite different covariate histories. To improve precision under the reference design, we partition the matched sample $\mathcal M$ into a prespecified number $S$ of strata that group individuals with similar histories. Grouping by similarity alone can leave some strata with too few individuals who follow a candidate regime at every decision point or with treatment proportions far from those implied by the matching ratios. We therefore constrain treatment counts within each branch-stratum cell and the allocation of each regime's reference weight across strata, and require minimum sample and follower counts. The objective also penalizes covariate imbalance between treatment groups within each branch-stratum cell.
	
	Let $Z_{is}\in\{0,1\}$ indicate whether unit $i\in\mathcal M$ is assigned to stratum $s$. Define the size of stratum $s$ as $n_s(Z)=\sum_{i\in\mathcal M}Z_{is}$ and
	the size of branch-stratum cell $(k,\ba,s)$ as $N_{k,\ba,s}(Z)=\sum_{i\in\mathcal M}Z_{is}I_i^{(k,\ba)}.$
	Let
	$\cA_{k-1}^{\mathcal M}
	=\left\{\ba\in\cA_{k-1}: N_{k,\ba}=\sum_{i\in\mathcal M}I_i^{(k,\ba)}>0\right\}$
	denote the treatment-history branches retained in the common matched sample.
	Define the longitudinal feature vector
	$\Phi_i=\left(\left\{I_i^{(k,\ba)}X_{ik}:k=1,\ldots,K,\quad \ba\in\cA_{k-1}^{\mathcal M}\right\}\right),$ 
	which stacks the branch-indexed feature blocks $X_{ik}$ measured at each decision point and therefore represents the full covariate history. 
	Strata are formed from these vectors so that the partition minimizes the squared Euclidean distance between each unit's $\Phi_i$ and the center of its stratum $\overline\Phi_s$.
	Because $I_i^{(1,\emptyset)}=1$, the baseline features are included for all units.	Later-time features enter only through the component for each unit's own branch, so they are compared primarily among units in the same treatment-history branch. 

	The first set of constraints keeps each branch-stratum cell close to the reference
	design. 
	For each decision point $k$, treatment-history branch $\ba$, and
	stratum $s$, define the within-stratum treatment ratio discrepancy
	$	\cD_s^{(k,\ba,\mathrm{rat})}(Z)
		=
		\sum_{i\in\mathcal M}
		Z_{is}I_i^{(k,\ba)}(A_{ik}-q_k)$. 
	Its absolute value is bounded by a prespecified constant
	$C_{\mathrm{rat}}<\infty$ in \eqref{eq:stratification_assignment}. This bound implies that the proportion of treated units in cell $(k,\ba,s)$ is within $C_{\mathrm{rat}}/N_{k,\ba,s}(Z)$ of $q_k$. This tolerance can accommodate rounding when the treated count implied by $q_k$ is not an integer.
	For each decision point $k$, treatment-history branch $\ba$,
	covariate-history component $j=1,\ldots,p_k^{(\mathrm{bal})}$, and stratum
	$s$, define the within-stratum covariate balance discrepancy
	$	\cD_{js}^{(k,\ba,\mathrm{bal})}(Z)
		=
		\sum_{i\in\mathcal M}
		Z_{is}I_i^{(k,\ba)}
		\left\{
		\frac{\beta_k}{\alpha_k}A_{ik}\bx_{ik,j}
		-
		(1-A_{ik})\bx_{ik,j}
		\right\}$. 
	Since $\beta_k/\alpha_k=(1-q_k)/q_k$,
	$
	\frac{\beta_k}{\alpha_k}A_{ik}-(1-A_{ik})
	=
	\frac{A_{ik}-q_k}{q_k},
	$
	so $\cD_{js}^{(k,\ba,\mathrm{bal})}(Z)$ measures covariate imbalance
	relative to the reference treatment probability $q_k$. It is the
	stratum-specific analogue of the within-branch covariate balance discrepancy
	used in Step~1.
	
	The second set of constraints concerns how the reference weight of each candidate regime
	is allocated across strata. For a candidate regime $g\in\cG$, define the
	regime-following indicator
	$
	I_i^{(g)}
	=
	\prod_{k=1}^K
	\mathbb I\{A_{ik}=g_k(H_{ik})\}.
	$
	We call a unit with $I^{(g)}_i=1$ a complete follower of $g$, as distinct from a unit that follows $g$ only through some decision point $k<K$.
	The matching ratios define a reference sequential randomization design under
	which treatment is assigned at decision point $k$ with probability $q_k$.
	Under this reference design, the probability that unit $i$ follows $g$ is
	$
	\pi_i^{\mathrm{ref}}(g) =\prod_{k=1}^K e_{ik}^{\mathrm{ref}}(g)$, where 
	$e_{ik}^{\mathrm{ref}}(g)=
	q_k^{g_k(H_{ik})}
	(1-q_k)^{1-g_k(H_{ik})}$.
	Denote the cumulative regime-following reference weight through decision point
	$k$ by
	$
	W_{i,k}^{\mathrm{ref}}(g)
	=
	\prod_{\ell=1}^k
	\frac{
		\mathbb I\{A_{i\ell}=g_\ell(H_{i\ell})\}
	}{
		e_{i\ell}^{\mathrm{ref}}(g)
	}$,
	$W_{i,0}^{\mathrm{ref}}(g)=1.
	$
	The corresponding full treatment-path reference weight is
	$
	W_i^{\mathrm{ref}}(g)
	=
	W_{i,K}^{\mathrm{ref}}(g)
	=
	\frac{I_i^{(g)}}{\pi_i^{\mathrm{ref}}(g)}.
	$
	Define the matched-sample average full-path reference weight and, for a
	candidate stratification $Z$, the stratum-specific reference-weight total
	for regime $g$ by
	$
	\widehat d_g
	=
	\frac{1}{N}
	\sum_{i\in\mathcal M}
	W_i^{\mathrm{ref}}(g)$
	 and
	$\cW_{gs}(Z)
	=
	\sum_{i\in\mathcal M}
	Z_{is}W_i^{\mathrm{ref}}(g),
	$ respectively. 
	The regime-weight balance constraint in \eqref{eq:stratification_assignment}
	requires $\cW_{gs}(Z)$ to be approximately proportional to stratum size,
	with discrepancy bounded by a prespecified constant $C_{\mathrm{reg}}<\infty$. In
	other words, each stratum's share of the reference weight for regime $g$
	is close to its share of the matched sample. 
	
	The third set of constraints maintains minimum local support. 
	For $b_{\min}^{\mathrm{cell}}\in(0,1]$, define
	$
	n_{k,\ba,\min}^{\mathrm{cell}}
	=
	\max\left\{
	1,
	\left\lfloor
	b_{\min}^{\mathrm{cell}}\frac{N_{k,\ba}}{S}
	\right\rfloor
	\right\},
	k=1,\ldots,K,
	\ba\in\cA_{k-1}^{\mathcal M}.
	$
	The cell-size constraint $N_{k,\ba,s}(Z)\ge n_{k,\ba,\min}^{\mathrm{cell}}$
	guarantees that every retained branch is represented in every stratum.
	Requiring $n_{k,\ba,\min}^{\mathrm{cell}}$ to be proportional
	to $N_{k,\ba}$ keeps each retained branch's share of every stratum from shrinking as the sample grows. At the first decision point the only branch is $\emptyset$, so this constraint also bounds every stratum size from below.
	
	Cell size alone does not ensure local support for each regime. The variance
	estimator developed in Section~\ref{sec:asymptotic_normality} uses, within
	each branch-stratum cell, only the units that follow the regime under
	evaluation. For each decision point, define the branches relevant to regime
	$g$ in the matched sample by
	$
	\cA_{k-1}^{g,\mathcal M}
	=
	\left\{
	\ba\in\cA_{k-1}^{\mathcal M}:
	\sum_{i\in\mathcal M}
	I_i^{(k,\ba)}W_{i,k-1}^{\mathrm{ref}}(g)>0
	\right\},
	$
	the retained branches containing at least one unit who follows $g$ through
	decision point $k-1$. Define the regime-follower counts
	$
	N_{k,\ba}^{(g)}
	=
	\sum_{i\in\mathcal M}
	I_i^{(k,\ba)}I_i^{(g)},
	N_{k,\ba,s}^{(g)}(Z)
	=
	\sum_{i\in\mathcal M}
	Z_{is}I_i^{(k,\ba)}I_i^{(g)},
	$
	and, for $b_{\min}^{\mathrm{fol}}\in(0,1]$,
	$
	n_{g,k,\ba,\min}^{\mathrm{fol}}
	=
	\max\left\{
	2,
	\left\lfloor
	b_{\min}^{\mathrm{fol}}
	\frac{N_{k,\ba}^{(g)}}{S}
	\right\rfloor
	\right\},
	\ba\in\cA_{k-1}^{g,\mathcal M}.
	$
	The lower bound of two allows within-cell variance estimation, and the proportional term makes the minimum count grow with the number of complete followers in the corresponding branch.
	
	Given current centers $\overline\Phi_1,\ldots,\overline\Phi_S$, the stratum
	assignment is obtained by solving
	\begin{equation}
		\label{eq:stratification_assignment}
		\begin{aligned}
			\min_{Z,\delta}\quad
			&
			\sum_{i\in\mathcal M}
			\sum_{s=1}^S
			Z_{is}\|\Phi_i-\overline\Phi_s\|_2^2
			+
			\sum_{k=1}^K
			\sum_{\ba\in\cA_{k-1}^{\mathcal M}}
			\sum_{s=1}^S
			\lambda^{(k,\ba,\mathrm{rat})}
			\delta_s^{(k,\ba,\mathrm{rat})}\\
			&\quad\quad+
			\sum_{k=1}^K
			\sum_{\ba\in\cA_{k-1}^{\mathcal M}}
			\sum_{j=1}^{p_k^{(\mathrm{bal})}}
			\sum_{s=1}^S
			\lambda_j^{(k,\ba,\mathrm{bal})}
			\delta_{js}^{(k,\ba,\mathrm{bal})}
			+
			\lambda_{\mathrm{reg}}
			\sum_{g\in\cG}
			\sum_{s=1}^S
			\delta_{gs}^{\mathrm{reg}}
			\\[2pt]
			\mathrm{s.t.}\quad
			&
			\sum_{s=1}^S Z_{is}=1,
			\qquad
			i\in\mathcal M,
			\\
			&
			\left|
			\cD_s^{(k,\ba,\mathrm{rat})}(Z)
			\right|
			\le
			\delta_s^{(k,\ba,\mathrm{rat})}\leq C_{\mathrm{rat}},
			\quad
			k=1,\ldots,K,\
			\ba\in\cA_{k-1}^{\mathcal M},\
			s=1,\ldots,S,
			\\
			&
			\left|
			\cD_{js}^{(k,\ba,\mathrm{bal})}(Z)
			\right|
			\le
			\delta_{js}^{(k,\ba,\mathrm{bal})},
			\quad
			k=1,\ldots,K,\
			\ba\in\cA_{k-1}^{\mathcal M},
			j=1,\ldots,p_k^{(\mathrm{bal})},\
			s=1,\ldots,S,
			\\
			&
			\left|
			\cW_{gs}(Z)-n_s(Z)\widehat d_g
			\right|
			\le
			\delta_{gs}^{\mathrm{reg}}\leq C_{\mathrm{reg}},
			\quad
			g\in\cG,\
			s=1,\ldots,S,
			\\
			&
			N_{k,\ba,s}(Z)
			\ge
			n_{k,\ba,\min}^{\mathrm{cell}},
			\quad
			k=1,\ldots,K,\
			\ba\in\cA_{k-1}^{\mathcal M},\
			s=1,\ldots,S,
			\\
			&
			N_{k,\ba,s}^{(g)}(Z)
			\ge
			n_{g,k,\ba,\min}^{\mathrm{fol}},
			\quad
			g\in\cG,\
			k=1,\ldots,K,\
			\ba\in\cA_{k-1}^{g,\mathcal M},\
			s=1,\ldots,S,
			\\
			&
			Z_{is}\in\{0,1\},
			\qquad
			i\in\mathcal M,\ 
			s=1,\ldots,S.
		\end{aligned}
	\end{equation}
	The objective function uses the prespecified nonnegative parameters $\lambda^{(k,\ba,\mathrm{rat})}$, $\lambda_j^{(k,\ba,\mathrm{bal})}$, and $\lambda_{\mathrm{reg}}$ to penalize the treatment-ratio, covariate balance, and regime-weight discrepancies, respectively. 

	After solving \eqref{eq:stratification_assignment}, update the stratum centers
	by
	$	\overline\Phi_s
		=\sum_{i\in\mathcal M}
			\widehat Z_{is}\Phi_i/
			\sum_{i\in\mathcal M}
			\widehat Z_{is}$,
	$	s=1,\ldots,S.
$
	Starting from initial centers
	$\overline\Phi_1^{(0)},\ldots,\overline\Phi_S^{(0)}$, we alternate between
	the constrained assignment step \eqref{eq:stratification_assignment} and the
	center update until the assignments
	stabilize or a prespecified maximum number of iterations is reached. We then check that every retained branch-stratum cell used for a treatment comparison contains both treated and control units; if so, the resulting assignment matrix $\widehat Z$ defines the final strata. If this check fails or the optimization is infeasible, the design is revised
	before outcomes are examined.
	Infeasibility 
	indicates that the number of strata is too large for the available support or that a regime is too rarely followed to be evaluated locally.
	
	\subsection{Treatment-path weighting after stratification}
	\label{sec:weighting_estimation}
	
	After obtaining the final stratum assignment $\widehat Z$, define
	$
	n_s
	=
	n_s(\widehat Z)
	=
	\sum_{i\in\mathcal M}\widehat Z_{is},
	\cW_{gs}
	=
	\cW_{gs}(\widehat Z)
	=
	\sum_{i\in\mathcal M}
	\widehat Z_{is}W_i^{\mathrm{ref}}(g).
	$
	The follower-count constraints of Section~\ref{sec:multi_time_stratification} ensure that $\cW_{gs}>0$ for all $g\in\cG$ and $s=1,\ldots,S$, so the stratum-specific reference-weighted H\'ajek estimator for regime $g$, 
$
		\label{eq:stratum_hajek_estimator}
		\widehat\mu_s(g)
		=
			\sum_{i\in\mathcal M}
			\widehat Z_{is}W_i^{\mathrm{ref}}(g)Y_i/
			\cW_{gs}$,
	is well-defined. 	If the reference path
	probability is constant among followers of regime $g$, then
	$
	W_i^{\mathrm{ref}}(g)
	=
	c_g I_i^{(g)}
	$
	for some $c_g>0$. 
	Each stratum-specific estimator then reduces to the mean outcome among regime followers in that stratum. This simplification applies to static regimes and, more generally, to dynamic regimes when $q_k=1/2$ at every decision point. For a dynamic regime under asymmetric reference probabilities, followers may have different treatment paths and therefore carry different reference weights, so no such simplification is generally available.
	
Among regime followers, the weights account for
	differences in the reference probabilities of their observed treatment
	paths.
	The final stratified estimator combines the stratum-specific estimates using
	the empirical stratum proportions:
	\vspace{-0.25cm}
	\begin{equation}
		\label{eq:stratified_hajek_estimator}
		\widehat\mu_{\mathrm{strat}}(g)
		=
		\sum_{s=1}^S
		\widehat\alpha_s
		\widehat\mu_s(g),
		\qquad
		\textrm{with }\widehat\alpha_s
		=
		\frac{n_s}{N}.
	\end{equation}
	For comparison, the unstratified reference-weighted H\'ajek estimator in the
	same matched sample is
	\vspace{-0.25cm}
	\begin{equation}
		\label{eq:matched_hajek_estimator}
		\widehat\mu_{\mathrm{match}}(g)
		=
			\sum_{i\in\mathcal M}
			W_i^{\mathrm{ref}}(g)Y_i
			/\sum_{i\in\mathcal M}
			W_i^{\mathrm{ref}}(g)
		=
		\sum_{s=1}^S
		\widehat\lambda_s(g)\widehat\mu_s(g), \textrm{ with } \widehat\lambda_s(g)
		=\cW_{gs}/N\widehat d_g.
	\end{equation}
	Here, 
	$
	\widehat\lambda_s(g)
	$
	is the contribution of stratum $s$ to the H\'ajek denominator for regime
	$g$. Thus, the stratified and unstratified estimators combine the same
	stratum-specific estimates using different weights. The former uses the
	stratum-size shares $\widehat\alpha_s$, whereas the latter uses the
	regime-specific H\'ajek denominator shares
	$\widehat\lambda_s(g)$. The regime-weight balance constraint in
	Section~\ref{sec:multi_time_stratification} limits the discrepancy between
	these two weighting schemes. Stratification therefore changes the point estimate only slightly. Its role is to improve precision under the reference design.
	
	
	\subsection{Augmentation under residual imbalance}
	\label{sec:augmented_estimator}
	
	When covariate imbalance remains after matching and stratification, working outcome models can provide additional covariate adjustment. Set $m_{g,K+1}=Y$ and define
	the regime-specific backward outcome functions recursively by
	$m_{g,k}(H_k)=
	\mathbb E_Q
	\{
	m_{g,k+1}(H_{k+1})
	\mid
	H_k,
	A_k=g_k(H_k)
	\}$, for 
	$k=K,\ldots,1
	$.
Let
	$\widehat m_{g,k}$ denote working outcome models for these functions,
	with $\widehat m_{g,K+1}=Y$. 
	Define the
	stratum-specific augmented estimator by
	\vspace{-0.25cm}
	\begin{equation}
		\widehat\mu_s^{\mathrm{aug}}(g)
		={}
		\frac{1}{n_s}
		\sum_{i\in\mathcal M}
		\widehat Z_{is}\widehat m_{g,1}(H_{i1})
		+
		\sum_{k=1}^{K}
		\frac{
			\displaystyle
			\sum_{i\in\mathcal M}
			\widehat Z_{is}W_{i,k}^{\mathrm{ref}}(g)
			\left\{
			\widehat m_{g,k+1}(H_{i,k+1})
			-
			\widehat m_{g,k}(H_{ik})
			\right\}
		}{
			\displaystyle
			\sum_{i\in\mathcal M}
			\widehat Z_{is}W_{i,k}^{\mathrm{ref}}(g)
		}.
	\end{equation}
	The aggregate estimator 	$
	\widehat\mu_{\mathrm{aug}}(g)
	=
	\sum_{s=1}^S
	\widehat\alpha_s\widehat\mu_s^{\mathrm{aug}}(g)
	$ uses the same stratum-size shares as in
	\eqref{eq:stratified_hajek_estimator}.

The working outcome models are fitted after the matched sample and strata have been constructed, so the design remains outcome-blind. They may be fitted on  external data or cohort members not included in the matched sample, or cross-fitted on the matched sample. 
	
	The estimator follows the sequential form of longitudinal augmented inverse-probability estimators \citep{bang2005doubly}, but uses reference probabilities instead of estimated observational assignment probabilities. Because these probabilities need not equal the true assignment probabilities, the usual double-robustness guarantee does not apply. We use augmentation as a model-assisted adjustment for residual imbalance.
	

	\section{Theoretical Properties}
	\label{sec:theory}
	This section develops the theoretical properties of the proposed estimator in four parts. Section~\ref{sec:bias_consistency} decomposes the estimation error relative to the target-population regime mean and gives conditions for consistency. Section~\ref{sec:oracle_variance} examines how stratification
	affects precision under an oracle reference design. We then derive finite-population inference for the matched-sample regime mean, conditional on the constructed design, in Section~\ref{sec:asymptotic_normality}. Section~\ref{sec:augmented_theory} extends these results to the augmented estimator. 
	
	\subsection{Target population consistency}
	\label{sec:bias_consistency}
	
	
We decompose the error of $\widehat\mu_{\mathrm{strat}}(g)$ relative to $\mu_Q(g)$ into terms controlled by the design and a selected-sample residual term that reflects sampling variation and selection into the matched sample.	For any function $f$, write
	$
	\mathbb P_{\mathcal M}f
	=
	\frac{1}{N}
	\sum_{i\in\mathcal M}f_i
	$
	for its empirical average over the common matched sample.
	For $k=1,\ldots,K$, define
	$
	\zeta_{g,k}(H_k)
	=
	W_{k-1}^{\mathrm{ref}}(g)
	\left\{
	\frac{g_k(H_k)}{q_k}
	-
	\frac{1-g_k(H_k)}{1-q_k}
	\right\}
	\{m_{g,k}(H_k)-\mu_Q(g)\},
	$
	where $W^{\mathrm{ref}}_k(g)$ is the cumulative regime-following reference weight of Section~\ref{sec:multi_time_stratification}, written without the unit index, and $m_{g,k}$ denotes the backward outcome function of Section~\ref{sec:augmented_estimator}.
	At stopped decisions, set $\zeta_{g,k}=0$, as in
	Appendix~\ref{app:stopped_decisions}.
	Define the sequential residuals
	$
	R_{g,0}=m_{g,1}(H_1)-\mu_Q(g),
	R_{g,k}
	=
	W_k^{\mathrm{ref}}(g)
	\{m_{g,k+1}(H_{k+1})-m_{g,k}(H_k)\},
	k=1,\ldots,K.
	$
	
	\begin{proposition}[Exact error decomposition]
		\label{prop:target_error_decomposition}
		Fix $g\in\cG$, and suppose that the positivity condition in Assumption~\ref{ass:identification_target} holds. 
On the event
		$\mathcal E_g=
		\left\{
		\widehat d_g>0,\ 
		\min_{1\le s\le S}\cW_{gs}>0
		\right\},$ where $\widehat d_g$ and $\cW_{gs}$ are the matched-sample mean reference weight and the stratum reference-weight totals of Section~\ref{sec:multi_time_stratification}, we have 
\begin{equation}
	\label{eq:direct_stratified_target_decomposition}
	\begin{aligned}
		\widehat\mu_{\mathrm{strat}}(g)-\mu_Q(g)
		={}&
		\{\widehat\mu_{\mathrm{strat}}(g)-\widehat\mu_{\mathrm{match}}(g)\}
		\\
		&+
		\underbrace{\frac{1}{\widehat d_g}\sum_{k=1}^K\mathbb P_{\mathcal M}\left[(A_k-q_k)\zeta_{g,k}(H_k)\right]}_{\mathcal B_{\mathcal M,Q}(g)}
		+
		\underbrace{\frac{1}{\widehat d_g}\sum_{k=0}^K\mathbb P_{\mathcal M}R_{g,k}}_{\mathcal S_{\mathcal M,Q}(g)}.
	\end{aligned}
\end{equation}
	\end{proposition}
	
	We call $\mathcal B_{\mathcal M,Q}(g)$ the component controlled by the design and $\mathcal S_{\mathcal M,Q}(g)$ the selected-sample residual component. 
	The proof is included in Appendix~\ref{app:proof_overall_bias_consistency}. 
	The matching-ratio and covariate balance constraints of Step~1 bound $\mathcal B_{\mathcal M,Q}(g)$ under Assumption~\ref{ass:sequential_design_representation} below, while the regime-weight constraint bounds the stratification discrepancy. Under
	Assumption~\ref{ass:identification_target}, each $R_{g,k}$ has mean zero
	under $Q$, but adaptive selection may not preserve these means in the matched sample. Thus, $\mathcal S_{\mathcal M,Q}(g)$ contains the matched sample’s departure from the target population at baseline and weighted sequential residual variation, which the design constraints do not fully control.
	
	Let
	$
	\cA_{k-1}^Q
	=
	\{\ba\in\cA_{k-1}:
	\mathbb{P}_Q(\bA_{k-1}=\ba)>0\}
	$
	denote the $Q$-supported treatment histories before decision point $k$. The following assumption requires each sequential bias function $\zeta_{g,k}(H_k)$ to lie in the linear span of the covariate-history features balanced within the corresponding treatment-history branch. The exact matching-ratio constraints eliminate the intercept terms, while the covariate balance constraints control the remaining linear terms.
	
	\begin{assumption}[Sequential design representation]
		\label{ass:sequential_design_representation}
		Fix $g\in\cG$. For every $k=1,\ldots,K$ and
		$\ba\in\cA_{k-1}^Q$, there exist bounded coefficients
		$\gamma_{k,\ba,0}^{(g)},\ldots,
		\gamma_{k,\ba,p_k^{(\mathrm{bal})}}^{(g)}$ such that, on the branch
		$\bA_{k-1}=\ba$,
		$
		\zeta_{g,k}(H_k)
		=
		\gamma_{k,\ba,0}^{(g)}
		+
		\sum_{j=1}^{p_k^{(\mathrm{bal})}}
		\gamma_{k,\ba,j}^{(g)}\bX_{k,j},
		$
		where $\bX_{k,j}$ are the components of the balanced covariate history
		defined in Section~\ref{sec:sequential_matching}.
	\end{assumption}
	
	The plausibility of
	Assumption~\ref{ass:sequential_design_representation} depends on the
	richness of the prespecified feature set. Transformations involving the
	candidate decision rules may improve approximation of the
	outcome-relevant functions for dynamic regimes. 
	Appendix~\ref{app:approximate_representations} gives the corresponding bound
	when the representation holds only approximately.
	
	
	Under the positivity condition in Assumption~\ref{ass:identification_target}, Assumption~\ref{ass:sequential_design_representation} and additional regularity conditions, Lemma~\ref{lem:design_component_bounds} in Appendix~\ref{app:proof_overall_bias_consistency} shows that the two terms in \eqref{eq:direct_stratified_target_decomposition} controlled by the design are $O_p(N^{-1})$. We next give a condition under which the selected-sample residual component converges to zero.
	
	\begin{assumption}[Selected-sample residual representativeness]
		\label{ass:selected_sample_representativeness}
		For fixed $g\in\cG$, assume 
		$
		\max_{0\le k\le K}
		\left|
		\mathbb P_{\mathcal M}R_{g,k}-\mathbb E_QR_{g,k}
		\right|
		=o_p(1).
		$
	\end{assumption}
	
	Assumption~\ref{ass:selected_sample_representativeness} requires residual
	representativeness after adaptive, outcome-blind sample selection. Although selection does not use outcomes, the assumption may fail if units whose covariates change in outcome-relevant ways between decision points are more likely to be selected, and these changes are not captured by the preserved features. 
Appendix~\ref{app:selection_sufficient} gives a sufficient condition. 
	For $k=0$, the assumption requires the matched-sample average of $m_{g,1}(H_1)$ to converge to $\mu_Q(g)$. Preserving baseline covariate moments can help satisfy this condition when the preserved features adequately represent $m_{g,1}$ and the benchmarks approximate their moments under $Q$.
	
	\begin{theorem}[Consistency for the target population regime mean]
		\label{thm:overall_bias_consistency}
		Fix $g\in\cG$. Under
		Assumptions~\ref{ass:identification_target},
		\ref{ass:sequential_design_representation}, and
		\ref{ass:selected_sample_representativeness}, together with the design
		feasibility and matched-sample regularity conditions stated in
		Appendix~\ref{app:proof_overall_bias_consistency}, we have
		$
		\widehat\mu_{\mathrm{strat}}(g)
		\overset{p}{\longrightarrow}
		\mu_Q(g).
		$
	\end{theorem}
The bounded treatment-ratio	discrepancy introduced in Step~2 is not needed for consistency. It connects the implemented stratification to the oracle comparison below.
	
	\subsection{Variance reduction from stratification}\label{sec:oracle_variance}
	
	We examine the first-order conditional precision gain from stratification under an oracle reference design. Conditional on the constructed outcome-blind design, we hold fixed the matched units, their Step~2 stratum labels, and their potential covariate histories and regime-specific potential outcomes. Treatments are then reassigned sequentially by a hypothetical oracle, so each unit's history and treatment-history branch follow the oracle assignments. 
	We compare an unstratified reference treatment assignment within each retained treatment-history branch with a stratified reference treatment assignment within the corresponding branch-stratum cells. At each decision point, conditional on the oracle history before treatment is assigned, the randomizations are independent across branches under the unstratified design and across branch-stratum cells under the stratified design.
	
Let $s_i$ denote the stratum of unit $i$ under $\widehat Z$. For a treatment-history branch $\ba\in\cA_{k-1}^{\mathcal M}$ retained in the matched sample (Section~\ref{sec:multi_time_stratification}), define
	$
	\mathcal I_{k,\ba}
	=
	\{i\in\mathcal M:\bA_{i,k-1}=\ba\},
	\mathcal I_{k,\ba,s}
	=
	\{i\in\mathcal I_{k,\ba}:s_i=s\},
	$
	with sizes $N_{k,\ba}$ and $N_{k,\ba,s}$, respectively. These sets depend on the earlier oracle assignments and are therefore determined by the oracle history
	$\mathcal F_{k-1}$. Sums over
	$\cA_{k-1}^{\mathcal M}$ in the variance formulas refer to branches that are nonempty and decision-eligible given $\mathcal F_{k-1}$; stopped branches contribute zero.

	The unstratified reference design assigns exactly $q_kN_{k,\ba}$ units to treatment by complete randomization within branch $\ba$. The stratified reference design assigns exactly $n_{k,\ba,s}^{\mathrm{str}}$ units to treatment by complete randomization within each branch-stratum cell, with
	$
	\sum_{s=1}^S n_{k,\ba,s}^{\mathrm{str}}=q_kN_{k,\ba},
	\left|n_{k,\ba,s}^{\mathrm{str}}-q_kN_{k,\ba,s}\right|\le C_{\mathrm{rat}},
	$
	where $C_{\mathrm{rat}}$ is the treatment-ratio discrepancy cap of Step~2. Write $q_{k,\ba,s}^{\mathrm{str}}=n_{k,\ba,s}^{\mathrm{str}}/N_{k,\ba,s}$ for the treatment probability in the cell. Appendix~\ref{app:proof_variance} describes how the cell counts are chosen.
	
	For a candidate regime $g$, let
	$
	\overline Y_{\mathcal M}(g)
	=
	\frac{1}{N}
	\sum_{i\in\mathcal M}Y_i(g)
	$ denote the matched-sample mean of the potential outcomes, 
	and define the decision-$k$ linearized coefficient
	$
	c_{ik}(g)
	=
	W_{i,k-1}^{\mathrm{ref}}(g)
	\{Y_i(g)-\overline Y_{\mathcal M}(g)\}
	\left\{
	\frac{g_k(H_{ik})}{q_k}
	-
	\frac{1-g_k(H_{ik})}{1-q_k}
	\right\}.
	$
	Let $\overline c_{k,\ba}(g)$ and
	$\overline c_{k,\ba,s}(g)$ denote the corresponding means within
	$\mathcal I_{k,\ba}$ and $\mathcal I_{k,\ba,s}$, and define
	$
	\Delta_{k,N}(g)
	=N^{-1}
	\sum_{\ba\in\cA_{k-1}^{\mathcal M}}
	\sum_{s=1}^S N_{k,\ba,s}
\allowbreak{
 	\{
	\overline c_{k,\ba,s}(g)
	-
	\overline c_{k,\ba}(g)
	\}}^2.
	$
	The quantity $\Delta_{k,N}(g)$ is nonnegative and measures the
	between-stratum variation in the decision-$k$ linearized coefficients
	remaining after conditioning on prior treatment history.

	For $d\in\{\mathrm{unstr},\mathrm{str}\}$, let $p^d_{ik}$ denote the assignment probability of unit $i$ at decision point $k$ under design $d$, so that $p^{\mathrm{unstr}}_{ik}=q_k$ and $p^{\mathrm{str}}_{ik}=q^{\mathrm{str}}_{k,\ba,s}$ for $i\in\mathcal I_{k,\ba,s}$, and define  
	$
	L_{d,k}(g)
	=
	\frac{1}{N}
	\sum_{i\in\mathcal M}
	c_{ik}(g)\{A_{ik}-p_{ik}^d\}.
	$
	For design $d$, define the cumulative conditional variance of this
	linearization by
	$
	V_{d,N}(g)
	=
	\sum_{k=1}^K
	\operatorname{Var}_d
	\{L_{d,k}(g)\mid\mathcal F_{k-1}\}, 
	$
	the predictable quadratic variation of the martingale $\sum_k L_{d,k}(g)$.
	In a same-history comparison, we hold the oracle history $\mathcal F_{k-1}$ fixed across the two reference treatment assignments at each decision point $k$. This history determines the treatment-history branches, branch-stratum cells, and coefficients $c_{ik}(g)$. Only the conditional assignment mechanism at that decision point is changed from $\mathrm{unstr}$ to $\mathrm{str}$. 
	
	\begin{theorem}[Same-history variance comparison]
		\label{thm:first_order_hajek_variance}
		Suppose that the reference-design regularity conditions in Appendix~\ref{app:proof_variance} hold. Along any
		oracle-history sequence entering the same-history comparison, we have 
		$$V_{\mathrm{unstr},N}(g)
		-
		V_{\mathrm{str},N}(g)
		=
		\frac{1}{N}
		\sum_{k=1}^K q_k(1-q_k)\Delta_{k,N}(g)
		+
		O(N^{-2}).$$
		If, along the
		same oracle-history sequence,
		$\liminf_{N\to\infty}
		\sum_{k=1}^K q_k(1-q_k)\Delta_{k,N}(g)>0$,
		then 
		$
		\liminf_{N\to\infty}
		N
		\left\{
		V_{\mathrm{unstr},N}(g)
		-
		V_{\mathrm{str},N}(g)
		\right\}>0.
		$
	\end{theorem}
	
	Since $\Delta_{k,N}(g)\ge0$, stratification does not increase the cumulative conditional variance to first order, and it strictly reduces it when the strata capture between-stratum heterogeneity in the regime-specific linearized coefficients within each branch. 
	For $K\ge2$, earlier assignments change the histories reached under the two designs, so the theorem compares the conditional variances stage by stage instead of the unconditional variances of the two estimators.  Theorem~\ref{thm:first_order_hajek_variance} compares $\widehat\mu_{\mathrm{match}}(g)$, the H\'ajek ratio over the whole matched sample \eqref{eq:matched_hajek_estimator}, under the two assignment mechanisms. The reported estimator $\widehat\mu_{\mathrm{strat}}(g)$ normalizes within each stratum before averaging across strata, and Section~\ref{sec:asymptotic_normality} provides a corresponding variance estimator under the reference design.
	
	\subsection{Finite-population inference under the reference design}
	\label{sec:asymptotic_normality}
	
	We continue to condition on the constructed outcome-blind design and use the
	branch-stratum oracle reference treatment assignment $\mathrm{str}$ defined above.
	Under this oracle reference experiment, the finite-population
	regime mean $\overline Y_{\mathcal M}(g)$ 
	is the fixed estimand, and the randomness arises only from the reference treatment assignment. This is a finite-population analysis in the Neyman sense. All probability statements in this subsection are
	under $\mathrm{str}$, conditional on the constructed design.
	Let $\sigma_{\mathrm{str},g,N}^2$ denote the scaled cumulative conditional variance of the first-order martingale linearization of $\widehat\mu_{\mathrm{strat}}(g)$;  Appendix~\ref{app:proof_asymptotic_normality} gives its explicit form. 
	For $i\in\mathcal I_{k,\ba,s}$, let
	$
	e_{ik}^{\mathrm{str}}(g)
	=
	\{q_{k,\ba,s}^{\mathrm{str}}\}^{g_k(H_{ik})}
	\{1-q_{k,\ba,s}^{\mathrm{str}}\}^{1-g_k(H_{ik})},
	\xi_{ik}^{\mathrm{ref}}(g)
	=
	\frac{g_k(H_{ik})}{q_k}
	-
	\frac{1-g_k(H_{ik})}{1-q_k},
	$
	and define the remaining regime-following weight
	$
	\widetilde W_{i,k:K}^{\mathrm{str}}(g)
	=
	\prod_{\ell=k}^{K}
	\frac{
		\mathbb I\{A_{i\ell}=g_\ell(H_{i\ell})\}
	}{
		e_{i\ell}^{\mathrm{str}}(g)
	},
	$ 
	the sequential inverse-probability weight under $\mathrm{str}$ for following
	$g$ from decision point $k$ through $K$. Factors of $\widetilde W_{i,k:K}^{\mathrm{str}}(g)$ for stopped decisions
	are one, and $\xi_{ik}^{\mathrm{ref}}(g)=0$ at those decisions, as specified
	in Appendix~\ref{app:stopped_decisions}.
For each branch-stratum cell, define the estimated $r$th moment of the linearized coefficient by
	$
	\widehat M_{r,k,\ba,s}^{\mathrm{str}}(g)
	=
	\frac{1}{N_{k,\ba,s}}
	\sum_{i\in\mathcal I_{k,\ba,s}}
	\widetilde W_{i,k:K}^{\mathrm{str}}(g)
	\left[
	W_{i,k-1}^{\mathrm{ref}}(g)
	\{Y_i-\widehat\mu_s(g)\}
	\xi_{ik}^{\mathrm{ref}}(g)
	\right]^r,  r=1,2,
	$
	and the corresponding cell variance estimator
	$
	\widehat V_{c,k,\ba,s}^{2,\mathrm{str}}(g)
	=
	\frac{N_{k,\ba,s}}{N_{k,\ba,s}-1}
	\left[
	\widehat M_{2,k,\ba,s}^{\mathrm{str}}(g)
	-
	\{\widehat M_{1,k,\ba,s}^{\mathrm{str}}(g)\}^2
	\right]_+$, where
	$[x]_+=\max(x,0).
	$
	Writing
	$\nu_{k,\ba}=N_{k,\ba}/N$ and
	$\nu_{s\mid k,\ba}=N_{k,\ba,s}/N_{k,\ba}$, the variance estimator is
	\begin{equation}
		\label{eq:variance_estimator}
		\widehat\sigma_{\mathrm{str},g}^2
		=
		\sum_{k=1}^{K}
		\sum_{\ba\in\cA_{k-1}^{\mathcal M}}
		\nu_{k,\ba}
		\sum_{s=1}^{S}
		\nu_{s\mid k,\ba}
		q_{k,\ba,s}^{\mathrm{str}}
		(1-q_{k,\ba,s}^{\mathrm{str}})
		\widehat V_{c,k,\ba,s}^{2,\mathrm{str}}(g).
	\end{equation}
	Thus, the estimated variance of
	$\widehat\mu_{\mathrm{strat}}(g)$ under the reference design is 
	$\widehat\sigma_{\mathrm{str},g}^2/N$.
	
	\begin{assumption}[Reference-design variance stabilization]
		\label{ass:asymptotic_normality}
		For fixed $g\in\cG$, suppose that  
		$
		\sigma_{\mathrm{str},g,N}^2
		\overset{p}{\longrightarrow}
		\sigma_{\mathrm{str},g}^2$ as $N\to\infty$ for 
		$0<\sigma_{\mathrm{str},g}^2<\infty.
		$
	\end{assumption}
	
	
	\begin{theorem}[Inference under the stratified reference design]
		\label{thm:asymptotic_normality}
		Fix $g\in\cG$. Suppose that Assumption~\ref{ass:asymptotic_normality}
		holds and that the reference-design regularity conditions
		(Assumption~\ref{ass:variance_comparison}) in
		Appendix~\ref{app:proof_variance} hold with probability tending to one
		under $\mathrm{str}$. Then, conditionally on the constructed design,
		\vspace{-0.2cm}
		$$
		\frac{\sqrt{N}\{\widehat\mu_{\mathrm{strat}}(g)-\overline Y_{\mathcal M}(g)\}}
		{\widehat\sigma_{\mathrm{str},g}}
		\overset{d}{\longrightarrow}N(0,1)	\vspace{-0.2cm}
		$$
		under the stratified reference treatment assignment.
	\end{theorem}
	
The proof is given in Appendix~\ref{app:proof_asymptotic_normality}.
	Conservative inference for contrasts between regimes can be obtained by combining Bonferroni-adjusted marginal confidence intervals.
	
	The error relative to the population regime mean can be written as
	\vspace{-0.2cm}
	$$
	\widehat\mu_{\mathrm{strat}}(g)-\mu_Q(g)
	=
	\{\widehat\mu_{\mathrm{strat}}(g)-\overline Y_{\mathcal M}(g)\}
	+
	\{\overline Y_{\mathcal M}(g)-\mu_Q(g)\}.	\vspace{-0.2cm}
	$$
	Theorem~\ref{thm:asymptotic_normality} characterizes the first term conditionally on the constructed design. Along a sequence of constructed designs satisfying the theorem's conditions, the Wald interval based on Theorem~\ref{thm:asymptotic_normality} has asymptotically nominal coverage for $\mu_Q(g)$ if $\overline Y_{\mathcal M}(g)-\mu_Q(g)=o(N^{-1/2})$.
	Appendix~\ref{app:target_transfer} gives sufficient conditions and characterizes the contribution of the target preservation constraints. This rate condition is stronger than consistency. Across samples, this difference can include selection bias and sampling variation, and the latter is generally of order $N^{-1/2}$ \citep{abadie2020sampling}, so the condition holds only in special cases.
	
	\subsection{Extension to the augmented estimator}
	\label{sec:augmented_theory}
	
Under the reference design, the augmented estimator of Section~\ref{sec:augmented_estimator} behaves as the H\'ajek estimator applied, at decision point $k$, to the stage-$k$ residual $Y_i(g)-\widehat m_{g,k}(H_{ik}(g))$ in place of the outcome $Y_i(g)$, where $H_{ik}(g)$ is the history generated by following $g$ through decision point $k-1$. The results of Sections~\ref{sec:oracle_variance} and~\ref{sec:asymptotic_normality} therefore carry over with this substitution. 
The theory treats the working outcome models as fixed under the reference design.
	Proposition~\ref{prop:augmented_reference_design} in Appendix~\ref{app:augmented_theory} states these results for bounded working functions. It shows that $\widehat\mu_{\mathrm{aug}}(g)-\overline Y_{\mathcal M}(g)=O_p(N^{-1/2})$, that the variance comparison of Theorem~\ref{thm:first_order_hajek_variance} continues to hold, and that $\widehat\mu_{\mathrm{aug}}(g)$ is asymptotically normal with the variance estimator \eqref{eq:variance_estimator} computed from the stage-$k$ residuals. 

	\section{Simulation}
	\label{sec:simulation}
	\label{sec:sim}
	This simulation study has two aims. The first is to examine how the number of strata should be chosen to balance estimated precision under the reference design against local empirical support for the candidate regimes. The second is to compare the proposed stratified H\'ajek estimator, under the resulting design specification, with commonly used weighting and model-based estimators for the target population regime mean. 
	
We consider all four combinations of linear and nonlinear treatment-assignment mechanisms with linear and nonlinear outcome surfaces. The four scenarios are LL, LN, NL, and NN; the first letter denotes treatment assignment and the second denotes the outcome. Each uses 1,000 independent replications of $n=10{,}000$ individuals with five covariates at each of two treatment decision points. We evaluate two static regimes, always treat (Static~1) and never treat (Static~2), and two dynamic regimes that assign treatment when selected covariates fall below fixed thresholds (Dynamic~1 and Dynamic~2). Matching uses a 1:1 ratio at both decision points, so $q_1=q_2=1/2$. Appendix~\ref{app:simulation_setting} gives the data-generating mechanism and the decision rules.
The balance features are the covariate history at each decision together with regime-related terms formed from the decision rules and follower indicators, listed in Appendix~\ref{app:sim_features}. The same features enter the within-stratum balance penalties.

	\subsection{Choosing the number of strata}
	\label{sec:sim_strata}
	
	Increasing $S$ allows finer grouping, but each stratum must still contain the required minimum number of followers of every candidate regime. As the resulting branch-stratum cells shrink, these support constraints can bind more tightly and group units with dissimilar covariates together, so within-stratum homogeneity need not improve and variance estimation may become less stable. We repeat the
	stratification step over $S\in\{3,5,10,15,20\}$ to examine this tradeoff.
	Matching and stratification succeeded in every replication, and final absolute
	SMDs after matching were below $0.10$ throughout, including for the regime-related features.
	Support and balance diagnostics are reported in
	Appendix~\ref{app:simulation_detailed_tables}. 
	
	Table~\ref{tab:v7-strata-tradeoff} summarizes this tradeoff. Intervals are narrowest at $S=3$ or $S=5$, and the width returns to roughly its unstratified value by $S=10$ under linear treatment assignment and by $S=15$ under nonlinear assignment. The strata obtained at different $S$ are reoptimized and nonnested, and the outcome-blind clustering criterion does not directly optimize the between-stratum heterogeneity $\Delta_{k,N}(g)$ of Theorem~\ref{thm:first_order_hajek_variance}, so there is no reason to expect monotone improvement. Local support generally declines as $S$ grows. The smallest follower count falls from $8$ to $2$ under linear assignment and from $15$ to $2$ under nonlinear assignment. Empirical coverage varies little across $S$. Coverage was at or above the nominal level in all reported cases except LN at $S=3$, where it was $0.936$.
		This suggests a selection rule that uses no outcome information. The rule excludes values of $S$ that produce weak follower support and then takes the smallest remaining value beyond which gains in covariate homogeneity are modest. This rule gives $S$ between $3$ and $5$, and we use $S=5$ in the comparison below. Complete $S$-specific results appear in
	Appendix~\ref{app:sim_results}.


	Point estimates are largely unaffected by this choice. 
	The stratified and unstratified estimates differ only through the small regime-mass discrepancies across strata, and their Monte Carlo biases and RMSEs agree to three decimal places in most cells.
The estimated reference-design variance changes with $S$. For all four regimes, it is smallest at $S=3$ or $S=5$ and returns toward the unstratified value as the partition is refined further. 
	The unstratified matched estimator is reported alongside the proposed one
	to show the effect of stratification.
	
	\subsection{Comparison with alternative estimators}
	\label{sec:sim_performance}
	
	The primary comparison includes full-sample IPW, the proposed two-step
	estimator with $S=5$, parametric g-computation, longitudinal targeted maximum
	likelihood estimation (LTMLE), and sequentially doubly robust estimation (SDR).
	IPW, LTMLE, and SDR use logistic treatment models, and g-computation, LTMLE, and SDR use working outcome models with linear predictors. All estimators are reported with 95\% Wald intervals, and the proposed estimator uses the variance estimator of Section~\ref{sec:asymptotic_normality}. Further implementation
	details are given in Appendix~\ref{app:simulation_implementation}.

	For each method and regime, we report Monte Carlo bias, root mean squared
	error, and empirical coverage probability (i.e., the proportion of nominal 95\% intervals containing $\mu_Q(g)$).  Results are summarized in Table~\ref{tab:v7-comparison-S5}. Appendix~\ref{app:sim_results} reports interval widths, variance estimates, and performance relative to the finite
	matched-sample regime mean.

	The proposed design is much more stable than full-sample IPW when the logistic treatment models are misspecified. Under nonlinear treatment assignment the IPW RMSE ranges from $0.92$ to $2.88$, against $0.23$ to $0.33$ for the proposed estimator, and IPW coverage ranges from $0.83$ to $0.92$.
	
	The comparison with the model-based estimators depends on which working models are correctly specified. Under linear  assignment, the treatment models used by IPW, LTMLE, and SDR are correctly specified. Under linear outcomes, the sequential outcome regressions are correctly specified for the static regimes but not for the dynamic regimes, whose decision rules make the earlier-stage regressions nonlinear.
	With linear outcomes (LL and NL), the model-based estimators are more precise than the proposed one across the four regimes, with RMSE between $0.19$ and $0.24$ against $0.22$ to $0.37$, and their coverage is between $0.93$ and $0.96$. Under LN, where the treatment models remain correct, LTMLE and SDR are nearly unbiased, with coverage between $0.95$ and $0.96$ and RMSE  similar to that of the proposed estimator.
	Under NN, where both working models are misspecified, the model-based estimators have larger bias and lower coverage, especially for the static regimes, although g-computation retains near-nominal coverage for the dynamic regimes. 
	Across all sixteen regime-by-scenario cells, the proposed estimator 
	has coverage between $0.949$ and $0.998$, whereas the model-based estimators range from $0.316$ to $0.961$.
	
	Overall, the proposed design achieves strong covariate balance that can be
	checked before outcomes are examined, and much greater stability than
	misspecified full-sample IPW, at the cost of intervals wider than those from model-based estimators with correctly specified working models. Appendix~\ref{app:boot} evaluates the augmented estimator in the same settings.
	
\section{Application: Grade Retention and Academic Performance}
\label{sec:data}

\subsection{Design}
\label{sec:application_design}
As of 2026, seventeen states have adopted policies requiring retention of third graders who do not meet reading benchmarks, and twelve additional states and the District of Columbia allow it \citep{ECS2026K3}. In the remaining states, students may still be retained under local policies. The evidence on whether retention improves later achievement is mixed. Older studies of retention as a discretionary decision generally found retained children doing worse than their promoted peers \citep{jimerson2001}. Studies of the test-based rules themselves have been more favorable \citep{jacob2009}, though the findings depend on the comparison group.  \citet{schwerdt2017} reported that the gains from third-grade retention in Florida disappear within five years when retained children are compared with peers of the same age, while persisting when they are compared with peers in the same grade. \citet{hong2021} studied test-based promotion in third grade using ECLS-K:1998, one of the two cohorts analyzed here. 
Retention decisions are also sequential. 
\citet{vandecandelaere2016} treat early retention as a time-varying treatment and estimate its effects with marginal structural models.

We applied the proposed framework to compare achievement-based retention regimes at two time points: kindergarten and, among children with no kindergarten retention, first or second grade. We analyzed two independent cohorts from the Early Childhood Longitudinal Study: the Kindergarten Class of 1998-99 (ECLS-K:1998) and the Kindergarten Class of 2010-11 (ECLS-K:2011).
The outcomes were reading and mathematics achievement measured by item response theory (IRT) scale scores at the nominal fifth-grade follow-up. 
Scores were taken at this common follow-up within each cohort, regardless of the child's attained grade, so the comparisons below are same-age comparisons.
The two cohorts were analyzed separately because their achievement scales are not directly comparable \citep{tourangeau2019eclsk2011}.

The analytic cohorts contained 8,252 students in ECLS-K:1998 and 9,007 in ECLS-K:2011.
The covariates covered 21 domains at each time point, spanning prior achievement, noncognitive skills, demographic characteristics, family circumstances, and teacher, classroom, and school characteristics. 
Missing covariate values were imputed, and indicators of missingness were added to the balance features at each time point (Appendix~\ref{app:application_balance}).
Let $A_{i1}$ indicate kindergarten retention and $A_{i2}$ indicate retention in first or second grade. The second decision was active only when $A_{i1}=0$, yielding the histories $(0,0)$, $(0,1)$, and $(1,\mathrm{stop})$. 
Retention was identified from longitudinal grade progression, which in ECLS-K:2011 required an indirect classification for some children (Appendix~\ref{app:ecls_details}).

We evaluated the following five regimes: $g_1$, no retention at either time point; $g_2$, retention at each active time point if both reading and mathematics are at or below their respective 10th-percentile cutoffs; $g_3$, the same rule using the respective 20th-percentile cutoffs; $g_4$, the rule in $g_2$ at kindergarten, followed by no retention at the second time point when it is active; and $g_5$, no kindergarten retention, followed by the rule in $g_2$ at the second time point.
%
Cutoffs were calculated separately by cohort, subject, and time point from the full eligible analytic cohort before matching, and were then held fixed. Regimes $g_2$, $g_4$, and $g_5$ used identical 10th-percentile cutoffs, so their comparisons isolate differences in timing. 
Requiring low scores in both subjects assigns retention less often than the rules that states actually use. 
We therefore also examined reading-only and either-subject rules with the same cutoffs. These rules assigned retention more often and had fewer complete followers than the both-subjects rules and were not included among the primary regimes (Appendix~\ref{app:application_support_details}). 

The matched sample contained 2,400 students in each cohort, with a retention-to-no-retention ratio of $1{:}19$ at each active decision. Each sample was divided into three strata, and the same matched students and strata were used for all five regimes and both outcomes. Matching and stratification used covariates, their missingness indicators, treatment histories, and the regimes' decision rules. Fifth-grade outcomes were excluded from both design steps.

Figures~\ref{fig:tp1} and \ref{fig:tp2} in Appendix~\ref{app:application_balance} compare covariate balance before and after matching.  Matching reduced the largest absolute standardized mean difference from 1.610 to 0.995 in ECLS-K:1998 and from 1.340 to 0.596 in ECLS-K:2011. However, substantial differences between the retention groups remained after matching.
We estimated regime means in the matched sample using the stratified reference-weighted H\'ajek estimator of Section~\ref{sec:weighting_estimation} and its augmented counterpart. For augmentation, we fitted sequential ridge outcome regressions separately for reading and mathematics using the eligible children outside the matched sample, 5,852 in ECLS-K:1998 and 6,607 in ECLS-K:2011. Each regression used the covariate, missingness, and regime-related terms available at its time point in the matching and stratification design. 
Appendix~\ref{app:application_augmentation} gives the details.

We report marginal 95\% intervals for regime means using the analytic reference-design variances in Sections~\ref{sec:asymptotic_normality} and \ref{sec:augmented_theory} for H\'ajek and augmented estimation, respectively. 
For analytic contrasts, we used Bonferroni-adjusted 99\% confidence intervals for the five regime means within each cohort, outcome, and estimator. Each contrast interval was centered at the estimated difference, with a half-width equal to the sum of the two regime-specific half-widths. 
Under the stratified reference design and the conditions of Theorem~\ref{thm:asymptotic_normality}, this construction gives asymptotic simultaneous coverage of at least 95\% for the seven matched-sample regime contrasts.
Because substantial imbalance remained after matching, we also obtained augmented mean and contrast intervals from 1,000 bootstrap resamples per cohort. 
All intervals used the normal approximation. The bootstrap intervals also reflect variation in the training and matched samples, which the analytic intervals hold fixed. Appendix~\ref{app:application_augmentation} gives the resampling scheme.

\subsection{Results}
\label{sec:application_results}
Table~\ref{tab:estimates} reports the follower counts and the estimated regime means for reading scores. The estimated regime means for mathematics scores are in Table~\ref{tab:estimates_math} in Appendix~\ref{app:application_math}. The H\'ajek estimates were highest under always no retention for both outcomes in both cohorts. Six of the fourteen H\'ajek contrast intervals excluded zero in 1998 and three in 2011 after multiplicity adjustment in Tables~\ref{tab:contrasts} and \ref{tab:contrasts_math}. In 1998, the 10\% and 20\% rules applied at both time points and the later-only rule yielded lower estimates than the benchmark for both outcomes. In 2011, the 10\% rule applied at both time points yielded lower estimates than the benchmark for both outcomes, and the kindergarten-only rule did so for mathematics. None of the timing contrasts excluded zero in either cohort. All nine contrasts that excluded zero indicated lower achievement under a retention regime than under always no retention, the pattern reported in earlier studies of discretionary retention \citep{jimerson2001}.

Augmentation brought the achievement-based regime means closer to the no-retention benchmark. Across the four regimes and two outcomes, the augmented differences from the benchmark ranged from $-2.25$ to $0.88$ points in ECLS-K:1998 and from $-1.42$ to $0.72$ points in ECLS-K:2011. 
Both analytic and bootstrap inference gave intervals containing zero for all 28 augmented contrasts in Tables~\ref{tab:contrasts} and \ref{tab:contrasts_math}, including comparisons with no retention and comparisons of retention timing. 

For comparison, Appendix~\ref{app:additional_estimators} reports IPW, g-computation, LTMLE, and SDR estimates for the full analytic cohorts.
Three of the twenty-eight adjusted IPW contrast intervals, all comparing the two-time-point 20\% rule with the benchmark, and twenty of the g-computation intervals excluded zero, whereas all LTMLE and SDR intervals included zero. 

	
	\section{Discussion}
	\label{sec:discussion}
	
The proposed design replaces estimated sequential assignment probabilities by reference probabilities fixed by the matching ratios. Its main advantage over existing methods is stability under limited empirical support. The weights are bounded by construction, and the estimator allows model-free inference for the matched-sample regime mean under the stratified oracle reference design. Inverse-probability and semiparametric estimators rely on estimated assignment probabilities and can be unstable in this setting. In the application, the unpenalized treatment models for these estimators did not converge or gave fitted probabilities numerically 0 or 1, and penalized models were needed. In addition, covariate balance, target preservation, and regime support are explicit objectives of the design and are assessed before outcomes are examined.

The proposed design also has limitations. It does not guarantee greater efficiency. When their working models are adequate, model-based estimators can attain smaller root mean squared error and narrower intervals. Consistency for the target population regime mean requires additional representativeness conditions, which the design does not guarantee. The design-conditional intervals also do not include sampling uncertainty \citep{abadie2020sampling}. The balance and support diagnostics show whether the prespecified requirements have been achieved. They do not verify the identifying assumptions or the outcome-relevant feature representations. For the augmented estimator, misspecified working outcome models can increase the bias relative to the H\'ajek estimator.

In the application, the design diagnostics showed limited support and substantial residual imbalance before outcomes were examined. Retention is uncommon in both ECLS-K cohorts, leading to highly asymmetric matching ratios and single-digit follower counts in some path-stratum cells. Substantial imbalance in prior achievement also remains after matching. These findings raise concerns about both residual bias from measured covariates and the reliability of local variance estimates. Outcome adjustment substantially changes several regime comparisons, so these comparisons depend on the remaining imbalance and on the working outcome models. Neither the reference-weighted nor the augmented analysis therefore provides definitive evidence about the relative benefits of the retention rules.

Limited support also affects analyses based on sequential outcome or assignment models. Such methods can use support diagnostics, but point estimates and standard errors alone do not reveal the extent of extrapolation or model misspecification. In the application, g-computation gave much narrower intervals than the other methods, with twenty of its twenty-eight contrast intervals excluding zero, although the design diagnostics had shown limited support and substantial residual imbalance. The undercoverage of some model-based estimators in our simulations is specific to the working models used here, but it suggests that regime estimates should be accompanied by covariate balance and support diagnostics. When support is limited, the wider intervals from the proposed design give a more cautious summary of the evidence.

\paragraph{Data availability.}
The public-use Early Childhood Longitudinal Study data are available from the National Center for Education Statistics at \url{https://nces.ed.gov/ecls/dataproducts.asp}. Code to reproduce the simulation and empirical results is available at \url{https://github.com/tjiang16/sequential-dtr-matching}.

\paragraph{Acknowledgements.}
During the preparation of this manuscript, the authors used ChatGPT and Claude to assist with language editing, proofreading, and checking the manuscript for errors and inconsistencies. The authors reviewed and edited all content and take full responsibility for the manuscript.
	\bibliography{bib}

	\begin{table}[p]\centering
	\caption{Interval width, population-target coverage, and local support as the partition is refined, for Static~1 over 1,000 replications. Min.\ follower count is the smallest second-decision follower count over all relevant regime-branch-stratum cells and replications.}
		\label{tab:v7-strata-tradeoff}
		\resizebox*{0.9\textwidth}{!}{
		\begin{tabular}{lrrrrrrrrrr}\hline
			& \multicolumn{4}{c}{CI width} & \multicolumn{4}{c}{Coverage$_Q$} & \multicolumn{2}{c}{Min. follower count} \\
			\cmidrule(lr){2-5}\cmidrule(lr){6-9}\cmidrule(l){10-11}
			Design & LL & LN & NL & NN & LL & LN & NL & NN & LL/LN & NL/NN \\
			\midrule
			Unstratified & 1.156 & 1.296 & 1.353 & 1.474 & 0.987 & 0.971 & 0.994 & 0.992 & --- & --- \\
			$S=3$ & 0.977 & 1.113 & 1.124 & 1.240 & 0.959 & 0.936 & 0.975 & 0.978 & 8 & 15 \\
			$S=5$ & 1.092 & 1.228 & 1.063 & 1.199 & 0.979 & 0.966 & 0.963 & 0.969 & 4 & 9 \\
			$S=10$ & 1.154 & 1.293 & 1.263 & 1.384 & 0.986 & 0.970 & 0.979 & 0.983 & 4 & 4 \\
			$S=15$ & 1.152 & 1.291 & 1.345 & 1.465 & 0.987 & 0.971 & 0.994 & 0.992 & 4 & 5 \\
			$S=20$ & 1.151 & 1.290 & 1.342 & 1.462 & 0.985 & 0.971 & 0.993 & 0.992 & 2 & 2 \\
			\hline\end{tabular}}
	\end{table}

	\begin{table}[p]\centering
		\caption{Repeated-sampling performance for the two static and two dynamic regimes at $S=5$. Entries are population-target bias, Monte Carlo RMSE, and interval coverage over 1,000 replications.}
		\label{tab:v7-comparison-S5}
		\resizebox*{0.76\textwidth}{!}{
		\begin{tabular}{llrrrrrr}\hline
			&  & \multicolumn{3}{c}{Static 1: $(1,1)$} & \multicolumn{3}{c}{Static 2: $(0,0)$} \\
			\cmidrule(lr){3-5}\cmidrule(l){6-8}
			Scenario & Method & Bias$_Q$ & RMSE$_Q$ & Coverage$_Q$ & Bias$_Q$ & RMSE$_Q$ & Coverage$_Q$ \\\hline
			LL & IPW & 0.001 & 1.281 & 0.908 & -0.003 & 1.100 & 0.916 \\
			& Proposed ($S=5$) & 0.071 & 0.233 & 0.979 & -0.014 & 0.221 & 0.994 \\
			& G-computation & 0.021 & 0.224 & 0.951 & 0.021 & 0.224 & 0.954 \\
			& LTMLE & 0.021 & 0.227 & 0.959 & 0.021 & 0.226 & 0.953 \\
			& SDR & 0.021 & 0.227 & 0.958 & 0.021 & 0.226 & 0.953 \\
			\addlinespace[2pt]
			LN & IPW & 0.007 & 1.283 & 0.907 & -0.016 & 1.233 & 0.902 \\
			& Proposed ($S=5$) & -0.138 & 0.293 & 0.966 & -0.074 & 0.262 & 0.989 \\
			& G-computation & 0.001 & 0.245 & 0.959 & 0.056 & 0.254 & 0.946 \\
			& LTMLE & 0.031 & 0.317 & 0.952 & 0.011 & 0.283 & 0.948 \\
			& SDR & 0.031 & 0.320 & 0.950 & 0.011 & 0.285 & 0.950 \\
			\addlinespace[2pt]
			NL & IPW & -0.566 & 2.877 & 0.881 & -0.030 & 0.915 & 0.917 \\
			& Proposed ($S=5$) & 0.110 & 0.250 & 0.963 & -0.003 & 0.227 & 0.998 \\
			& G-computation & 0.021 & 0.224 & 0.955 & 0.021 & 0.224 & 0.948 \\
			& LTMLE & 0.020 & 0.233 & 0.957 & 0.021 & 0.225 & 0.953 \\
			& SDR & 0.020 & 0.235 & 0.959 & 0.021 & 0.225 & 0.953 \\
			\addlinespace[2pt]
			NN & IPW & 0.021 & 2.678 & 0.845 & -0.376 & 1.131 & 0.826 \\
			& Proposed ($S=5$) & 0.074 & 0.269 & 0.969 & -0.039 & 0.266 & 0.997 \\
			& G-computation & 0.599 & 0.647 & 0.316 & -0.358 & 0.433 & 0.675 \\
			& LTMLE & 0.734 & 0.959 & 0.585 & -0.292 & 0.406 & 0.785 \\
			& SDR & 0.742 & 1.002 & 0.581 & -0.291 & 0.407 & 0.786 \\
			\midrule
			&  & \multicolumn{3}{c}{Dynamic 1} & \multicolumn{3}{c}{Dynamic 2} \\
			\cmidrule(lr){3-5}\cmidrule(l){6-8}
			Scenario & Method & Bias$_Q$ & RMSE$_Q$ & Coverage$_Q$ & Bias$_Q$ & RMSE$_Q$ & Coverage$_Q$ \\\hline
			LL & IPW & -0.041 & 1.419 & 0.960 & -0.034 & 1.433 & 0.960 \\
			& Proposed ($S=5$) & -0.092 & 0.233 & 0.993 & -0.290 & 0.369 & 0.949 \\
			& G-computation & 0.003 & 0.185 & 0.950 & 0.092 & 0.211 & 0.927 \\
			& LTMLE & 0.006 & 0.199 & 0.949 & 0.003 & 0.204 & 0.960 \\
			& SDR & 0.006 & 0.199 & 0.948 & 0.003 & 0.204 & 0.958 \\
			\addlinespace[2pt]
			LN & IPW & -0.046 & 1.508 & 0.959 & -0.039 & 1.528 & 0.956 \\
			& Proposed ($S=5$) & -0.168 & 0.320 & 0.969 & -0.223 & 0.352 & 0.972 \\
			& G-computation & 0.024 & 0.206 & 0.954 & 0.018 & 0.211 & 0.951 \\
			&LTMLE & 0.008 & 0.328 & 0.960 & 0.002 & 0.326 & 0.959 \\
			& SDR & 0.009 & 0.332 & 0.961 & 0.004 & 0.330 & 0.960 \\
			\addlinespace[2pt]
			NL & IPW & -0.209 & 2.559 & 0.896 & -0.038 & 2.530 & 0.877 \\
			& Proposed ($S=5$) & -0.038 & 0.251 & 0.997 & -0.186 & 0.314 & 0.974 \\
			& G-computation & -0.018 & 0.185 & 0.951 & 0.073 & 0.203 & 0.932 \\
			& LTMLE & 0.036 & 0.212 & 0.947 & 0.093 & 0.230 & 0.926 \\
			& SDR & 0.037 & 0.213 & 0.945 & 0.093 & 0.232 & 0.925 \\
			\addlinespace[2pt]
			NN & IPW & -0.016 & 2.452 & 0.902 & 0.173 & 2.451 & 0.878 \\
			& Proposed ($S=5$) & 0.069 & 0.328 & 0.989 & -0.084 & 0.310 & 0.985 \\
			& G-computation & 0.053 & 0.207 & 0.953 & 0.066 & 0.217 & 0.944 \\
			& LTMLE & 0.396 & 0.733 & 0.901 & 0.463 & 0.765 & 0.859 \\
			& SDR & 0.410 & 0.779 & 0.900 & 0.479 & 0.816 & 0.855 \\\hline
			\end{tabular}}
	\end{table}

\begin{table}[!t]
	\centering\fontsize{9.5}{12}\selectfont\setlength{\tabcolsep}{4pt}
	\caption{Regime support and outcome estimates for reading with marginal 95\% confidence intervals. Followers denotes complete-regime followers; Min.\ cell is the smallest follower count over the applicable path-stratum cells, which are defined by stratum and complete observed treatment history. The augmented point estimates are identical under analytic and bootstrap inference. Score scales differ across cohorts. Results for mathematics are in Appendix~\ref{app:application_math}.}
	\label{tab:estimates}
	\begin{tabular}{lrrccc}
		\hline
		& & & H\'ajek & \multicolumn{2}{c}{Augmented}\\
		\cline{5-6}
		Regime & Followers & Min. cell & Analytic & Analytic & Bootstrap\\
		\hline
		\multicolumn{6}{l}{\textbf{ECLS-K:1998, reading}}\\
		$g_1$ & 2166 & 678 & $153.42\,[153.09, 153.75]$ & $152.36\,[152.14, 152.58]$ & $152.36\,[151.34, 153.38]$\\
		$g_2$ & 1936 & 4 & $145.97\,[142.20, 149.74]$ & $151.24\,[148.82, 153.65]$ & $151.24\,[148.94, 153.53]$\\
		$g_3$ & 1657 & 2 & $146.69\,[143.00, 150.38]$ & $150.11\,[147.60, 152.62]$ & $150.11\,[147.65, 152.57]$\\
		$g_4$ & 1988 & 4 & $151.03\,[148.45, 153.62]$ & $151.71\,[150.49, 152.92]$ & $151.71\,[150.17, 153.24]$\\
		$g_5$ & 2067 & 9 & $146.50\,[143.16, 149.84]$ & $152.07\,[149.61, 154.52]$ & $152.07\,[149.81, 154.32]$\\
		\hline
		\multicolumn{6}{l}{\textbf{ECLS-K:2011, reading}}\\
		$g_1$ & 2166 & 584 & $136.30\,[136.08, 136.52]$ & $135.90\,[135.76, 136.04]$ & $135.90\,[135.19, 136.60]$\\
		$g_2$ & 1819 & 4 & $132.20\,[129.90, 134.50]$ & $135.06\,[133.56, 136.56]$ & $135.06\,[133.55, 136.58]$\\
		$g_3$ & 1533 & 2 & $132.89\,[130.48, 135.31]$ & $134.89\,[133.18, 136.61]$ & $134.89\,[133.19, 136.60]$\\
		$g_4$ & 1937 & 5 & $133.31\,[131.24, 135.38]$ & $134.70\,[133.36, 136.03]$ & $134.70\,[133.31, 136.08]$\\
		$g_5$ & 1945 & 5 & $135.04\,[133.48, 136.61]$ & $136.42\,[135.72, 137.12]$ & $136.42\,[135.39, 137.45]$\\
		\hline\end{tabular}\end{table}

\begin{table}[!t]
	\centering\fontsize{9.5}{12}\selectfont\setlength{\tabcolsep}{5pt}
	\caption{Regime contrasts for reading with multiplicity-adjusted 95\% confidence intervals. Each entry gives the estimated mean under the first regime minus that under the second. Results for mathematics are in Appendix~\ref{app:application_math}.}
	\label{tab:contrasts}
	\begin{tabular}{lccc}
		\hline
		& H\'ajek & \multicolumn{2}{c}{Augmented}\\
		\cline{3-4}
		Contrast & Analytic & Analytic & Bootstrap\\
		\hline
		\multicolumn{4}{l}{\textbf{ECLS-K:1998, reading}}\\
		$g_2-g_1$ & $-7.45\,[-12.84, -2.06]$ & $-1.12\,[-4.58, 2.34]$ & $-1.12\,[-4.08, 1.84]$\\
		$g_3-g_1$ & $-6.73\,[-12.01, -1.45]$ & $-2.25\,[-5.83, 1.33]$ & $-2.25\,[-5.50, 1.00]$\\
		$g_4-g_1$ & $-2.39\,[-6.22, 1.45]$ & $-0.65\,[-2.54, 1.23]$ & $-0.65\,[-2.33, 1.02]$\\
		$g_5-g_1$ & $-6.92\,[-11.75, -2.10]$ & $-0.30\,[-3.81, 3.22]$ & $-0.30\,[-3.22, 2.63]$\\
		$g_2-g_4$ & $-5.06\,[-13.42, 3.29]$ & $-0.47\,[-5.24, 4.30]$ & $-0.47\,[-2.98, 2.04]$\\
		$g_2-g_5$ & $-0.53\,[-9.87, 8.82]$ & $-0.83\,[-7.24, 5.58]$ & $-0.83\,[-2.95, 1.29]$\\
		$g_4-g_5$ & $4.54\,[-3.25, 12.33]$ & $-0.36\,[-5.19, 4.47]$ & $-0.36\,[-3.67, 2.95]$\\
		\hline
		\multicolumn{4}{l}{\textbf{ECLS-K:2011, reading}}\\
		$g_2-g_1$ & $-4.10\,[-7.42, -0.79]$ & $-0.83\,[-2.99, 1.32]$ & $-0.83\,[-2.80, 1.13]$\\
		$g_3-g_1$ & $-3.41\,[-6.87, 0.06]$ & $-1.00\,[-3.44, 1.43]$ & $-1.00\,[-3.27, 1.26]$\\
		$g_4-g_1$ & $-2.99\,[-6.00, 0.03]$ & $-1.20\,[-3.14, 0.74]$ & $-1.20\,[-2.87, 0.47]$\\
		$g_5-g_1$ & $-1.26\,[-3.61, 1.10]$ & $0.52\,[-0.58, 1.63]$ & $0.52\,[-0.74, 1.79]$\\
		$g_2-g_4$ & $-1.12\,[-6.86, 4.63]$ & $0.37\,[-3.36, 4.09]$ & $0.37\,[-0.74, 1.47]$\\
		$g_2-g_5$ & $-2.85\,[-7.93, 2.23]$ & $-1.36\,[-4.25, 1.53]$ & $-1.36\,[-3.04, 0.32]$\\
		$g_4-g_5$ & $-1.73\,[-6.51, 3.05]$ & $-1.72\,[-4.40, 0.95]$ & $-1.72\,[-3.81, 0.36]$\\
		\hline\end{tabular}\end{table}

\clearpage
\appendix
\begin{center}\large\textbf{Supplement to ``Matching-Based Evaluation for Dynamic Treatment Regimes"}
\end{center}
	\normalsize
		\section{Extension to the augmented estimator}
	\label{app:augmented_theory}
	
In this section, we establish the theoretical properties for the augmented estimator.
	
	\begin{assumption}[Fixed bounded working functions]
		\label{ass:fixed_working_models}
		Fix $g\in\cG$. Conditionally on the constructed design, the working functions $\widehat m_{g,1},\ldots,\widehat m_{g,K}$ do not depend on the reference treatment assignment in $\mathcal M$, and there is a constant $C_m<\infty$, not depending on $N$, such that
		$\max_{i\in\mathcal M}|\widehat m_{g,k}(H_{ik}(g))|\le C_m$ for $k=1,\ldots,K$.
	\end{assumption}
	
	The first part of Assumption~\ref{ass:fixed_working_models} holds when the working models are fitted on external data or the unmatched units, or on a model-fitting sample separated from $\mathcal M$ before the analysis, so that the fitted functions are constants under the reference design. It excludes models fitted on the units of $\mathcal M$, because such models change with the reference assignment. 
	The second part is the counterpart of the bounded-outcome condition in Assumption~\ref{ass:variance_comparison} and can be enforced by truncating predictions to the range of the outcome. The assumption does not require the working functions to be correctly specified. Under the reference design, Proposition~\ref{prop:augmented_reference_design} gives the same first-order centering for all such functions, with a variance that depends on their choice. 
	
	Let $\Delta^{\mathrm{aug}}_{k,N}(g)$, $V^{\mathrm{aug}}_{d,N}(g)$, and $\sigma^2_{\mathrm{aug},g,N}$ denote the counterparts of $\Delta_{k,N}(g)$, $V_{d,N}(g)$, and $\sigma^2_{\mathrm{str},g,N}$ computed from the stage-$k$ residuals in place of $Y_i(g)$; Appendix~\ref{app:proof_augmented} gives the explicit forms. Let $\widehat\mu^{\mathrm{aug}}_{\mathrm{match}}(g)$ denote the unstratified augmented estimator, obtained by setting $S=1$.
	Let $\widehat\sigma_{\mathrm{aug},g}^2$ denote the counterpart of the variance estimator \eqref{eq:variance_estimator} computed from the stage-$k$ residuals in place of the outcomes, as defined in Appendix~\ref{app:proof_augmented}. The estimated first-order variance of $\widehat\mu_{\mathrm{aug}}(g)$ under the reference design is $\widehat\sigma_{\mathrm{aug},g}^2/N$.
	
	\begin{proposition}[The augmented estimator under the reference designs]
		\label{prop:augmented_reference_design}
		Fix $g\in\cG$ and suppose that Assumption~\ref{ass:fixed_working_models} holds. 
		\begin{enumerate}
			\item[(i)] (Consistency for any working functions.) If Assumption~\ref{ass:variance_comparison} holds with probability tending to one under $\mathrm{str}$, then, conditionally on the constructed design, $\widehat\mu_{\mathrm{aug}}(g)-\overline Y_{\mathcal M}(g)=O_p(N^{-1/2})$ under $\mathrm{str}$ for every choice of working functions satisfying Assumption~\ref{ass:fixed_working_models}.
			\item[(ii)] (Same-history variance comparison.) If Assumption~\ref{ass:variance_comparison} holds along the oracle-history sequence, then Theorem~\ref{thm:first_order_hajek_variance} holds for $\widehat\mu^{\mathrm{aug}}_{\mathrm{match}}(g)$, with $V_{d,N}(g)$ and $\Delta_{k,N}(g)$ replaced by $V^{\mathrm{aug}}_{d,N}(g)$ and $\Delta^{\mathrm{aug}}_{k,N}(g)$.
			\item[(iii)] (Inference.) If Assumption~\ref{ass:variance_comparison} holds with probability tending to one under $\mathrm{str}$ and
			$\sigma^2_{\mathrm{aug},g,N}\overset{p}{\longrightarrow}\sigma^2_{\mathrm{aug},g}$ with $0<\sigma^2_{\mathrm{aug},g}<\infty$, then, conditionally on the constructed design,
			$$
			\frac{\sqrt{N}\{\widehat\mu_{\mathrm{aug}}(g)-\overline Y_{\mathcal M}(g)\}}
			{\widehat\sigma_{\mathrm{aug},g}}
			\overset{d}{\longrightarrow}N(0,1)
			$$
			under $\mathrm{str}$.
		\end{enumerate}
	\end{proposition}
	
	The working functions change the first-order variance through the stagewise linearized coefficients, as in regression adjustment for randomized experiments \citep{lin2013agnostic,li2017general}. 
	The proof is given in Appendix~\ref{app:proof_augmented}, which also extends parts (i) and (iii) to cross-fitted working models. 
	
	Appendix~\ref{app:boot} evaluates the augmented estimator in the simulation settings of Section~\ref{sec:simulation}.
	\section{Simulation Details}
	\label{app:simulation_detailed_tables}
	
		\subsection{Simulation setting}\label{app:simulation_setting}
	
	We consider all four combinations of linear and nonlinear treatment-assignment mechanisms with linear and nonlinear outcome surfaces. The four scenarios are LL, LN, NL, and NN; the	first letter denotes treatment assignment and the second denotes the outcome.
	Each uses $B=1000$ independent replications of $n=10{,}000$ individuals with
	two treatment decision points. 
	
	Let $X_{i1}=(X_{i1,1},\ldots,X_{i1,5})^\top$ denote the baseline covariates and
	$X_{i2}(a_1)$ the potential intermediate covariates under first-period treatment
	$a_1$. We generate
	$$
	X_{i1}\sim N_5(\mu_X,R),
	$$
	where
	$$ \mu_X=(0.4,0.5,0.3,0.6,0.3)^\top, \qquad
	R=\begin{pmatrix}
		1&0.60&0.40&0.40&0.40\\
		0.60&1&0.40&0.40&0.40\\
		0.40&0.40&1&0.35&0.25\\
		0.40&0.40&0.35&1&0.30\\
		0.40&0.40&0.25&0.30&1
	\end{pmatrix}.
	$$
	The intermediate covariates satisfy
	$$
	X_{i2}(a_1)=0.7X_{i1}+0.1a_1\mathbf 1_5+\varepsilon_{i2},
	\qquad \varepsilon_{i2}\sim N_5(0,0.1^2R),
	$$
	with $\varepsilon_{i2}$ independent of $X_{i1}$. The two potential intermediate histories share the same $\varepsilon_{i2}$, so they differ only through the treatment shift, and the observed value is $X_{i2}=X_{i2}(A_{i1})$.
	
	Write $p_{i1}=\mathbb{P}(A_{i1}=1\mid X_{i1})$ and
	$p_{i2}=\mathbb{P}(A_{i2}=1\mid X_{i1},A_{i1},X_{i2})$. Treatment is generated from
	Bernoulli distributions with
	\begin{align*}
		\operatorname{logit}(p_{i1})
		&=\eta_{10}+X_{i1}^\top\beta_1+\gamma f_A(X_{i1}),\\
		\operatorname{logit}(p_{i2})
		&=\eta_{20}-0.8A_{i1}+X_{i2}^\top\beta_2+\gamma f_A(X_{i2}),
	\end{align*}
	where
	$$
	\beta_1=(0.2,0.3,0.4,0.3,0.3)^\top,\qquad
	\beta_2=(0.3,0.3,0.4,0.2,0.3)^\top.
	$$
	For linear assignment, $(\eta_{10},\eta_{20})=(-0.7,-0.1)$ and $\gamma=0$.
	For nonlinear assignment, $\gamma=0.2$ and
	$$
	f_A(v)=2\sin(\pi v_1)+\frac{v_2^2}{1+v_2^2}
	+1.5\tanh(v_4v_5)+\frac{2}{1+v_3^2}.
	$$
	The nonlinear-assignment intercepts are
	$\eta_{10}=-1.5$ and $\eta_{20}=-1.0$.
	
	The linear potential outcome is
	$$
	Y_{Li}(a_1,a_2)=X_{i1}^\top b_1+X_{i2}(a_1)^\top b_2
	+2.7a_1+12a_2+\varepsilon_{Yi},
	$$
	where $b_1=(3,3,4,3,4)^\top$, $b_2=(3,5,3,4,5)^\top$, and
	$\varepsilon_{Yi}\sim N(0,1)$ is independent of the covariate innovations.
	The nonlinear outcome is
	\begin{align*}
		Y_{Ni}(a_1,a_2)&=Y_{Li}(a_1,a_2)+f_Y(X_{i1})+f_Y\{X_{i2}(a_1)\}, \textrm{ where }
		f_Y(v)=2v_4v_5+\frac{6}{1+v_3^2}.
	\end{align*}
	The observed outcome is evaluated at
	$(A_{i1},A_{i2})$.
	
	We consider four regimes: two static, $g^{\mathrm{S1}}=(1,1)$ and
	$g^{\mathrm{S2}}=(0,0)$, and two dynamic,
	$g^{\mathrm{D1}}=(g_1^{\mathrm{D1}},g_2^{\mathrm{D1}})$ and
	$g^{\mathrm{D2}}=(g_1^{\mathrm{D2}},g_2^{\mathrm{D2}})$. With
	$H_{i2}=(X_{i1},A_{i1},X_{i2})$, the dynamic decision rules are
	\begin{align*}
		g_1^{\mathrm{D1}}(H_{i1})&=\mathbb I\{X_{i1,1}<0.6,\ X_{i1,2}<0.6\},&
		g_2^{\mathrm{D1}}(H_{i2})&=\mathbb I\{X_{i2,3}<0.3\},\\
		g_1^{\mathrm{D2}}(H_{i1})&=\mathbb I\{X_{i1,3}<0.25\},&
		g_2^{\mathrm{D2}}(H_{i2})&=\mathbb I\{X_{i2,3}<0.2\}.
	\end{align*}
	The follower indicator $I_i^{(g)}$ is evaluated on the observed history,
	whereas the potential outcome under $g$ uses the counterfactual intermediate
	covariates $X_{i2}\{g_1(H_{i1})\}$. 
	
	The proposed sequential matching and common-stratification procedures consider balance features using the covariate history at each decision together with the regime-related terms: at the first decision, $g_1(H_1)$ and
	its products with the baseline covariates; at the second, the first-stage
	follower indicator $\mathbb I\{A_1=g_1(H_1)\}$, its product with
	$g_2(H_2)$, and the products of both with the covariate history. Terms in
	$g_2(H_2)$ alone are omitted, since $\zeta_{g,2}$ carries the follower
	indicator as a factor and so vanishes for non-followers. Feature counts are
	recorded in Appendix~\ref{app:simulation_detailed_tables}. The same features
	enter the within-stratum balance penalties.
	
	Target preservation constraints use raw covariates, with the full-sample
	baseline mean and the observed intermediate-covariate means in the retained
	first-period branches as benchmarks. These are empirical benchmarks, not known
	population potential covariate means. The matching treatment ratios are 1:1 at both decisions and within both first-period branches. Features are standardized before optimization, and the
	matching and stratification problems are solved with Gurobi.
	Each partition is common to all four regimes and uses covariate distances, balance penalties, and support constraints. For each relevant regime and decision-history branch, the stratum-specific follower lower bound is
	$\max\{2,\lfloor 0.25F/S\rfloor\}$,
	where $F$ is the corresponding follower count in the full matched sample.
	Outcomes differing only in their outcome surface share the
	same matched sample and partitions.
	
	Because the reference probabilities are $1/2$ at both decisions, the
	reference weights are constant among followers of a given regime, so
	$\widehat\mu_{\mathrm{match}}(g)$ and $\widehat\mu_{\mathrm{strat}}(g)$
	reduce to the follower means described in
	Section~\ref{sec:weighting_estimation}.
	
	\subsection{Balance features}\label{app:sim_features}
	
	At the first decision, the balance features are the five baseline covariates
	together with $g_1(H_1)$ and $g_1(H_1)X_{1j}$, $j=1,\ldots,5$, for each of
	the two dynamic regimes, giving 17 features. At the second decision, write
	$$
	F_1^{(g)}=\mathbb I\{A_1=g_1(H_1)\},
	\qquad
	\bx_2=(X_1^\top,X_2^\top)^\top .
	$$
	Within each $A_1$ branch we balance the ten variables in $\bx_2$ together
	with the two blocks
	$$
	\{F_1^{(g)},\ F_1^{(g)}\bx_{2j}:j=1,\ldots,10\},
	\qquad
	\{F_1^{(g)}g_2(H_2),\ F_1^{(g)}g_2(H_2)\bx_{2j}:j=1,\ldots,10\},
	$$
	for each dynamic regime, giving 54 features per branch. The second matching
	problem also reimposes the first-decision constraints on the final sample.
	
	\subsection{Covariate balance}\label{app:sim_balance}
	Table~\ref{tab:smd-summary} summarizes covariate balance before and after matching. The reported SMDs describe the common matched sample before stratification; their invariance across $S$ does not establish comparable within-stratum balance. Because matching does not use outcomes, scenarios that share a treatment-assignment mechanism also share the same design; linear assignment
	(LL/LN) and nonlinear assignment (NL/NN) are therefore each reported once.
	Each entry is the largest absolute standardized mean difference across replications, features, and treatment comparisons within the indicated feature family, and thus represents worst-case rather than typical imbalance.
	For both families of balance features, including the raw covariates and the regime-related features, the maximum absolute standardized mean difference
	falls from approximately 0.8 before matching to below 0.04 after matching.
	
	\begin{table}[H]\centering
		\small\setlength{\tabcolsep}{8pt}
		\caption{Maximum absolute standardized mean differences for the prespecified balance features, before and after matching, over 1,000 replications. }
		\label{tab:smd-summary}
		\begin{tabular}{@{}lrrrr@{}}\toprule
			& \multicolumn{2}{c}{Linear (LL/LN)} & \multicolumn{2}{c}{Nonlinear (NL/NN)} \\
			\cmidrule(lr){2-3}\cmidrule(l){4-5}
			Feature family & Before & After & Before & After \\
			\midrule
			Raw covariates & 0.7774 & 0.0341 & 0.8103 & 0.0131 \\
			Regime-related features & 0.6666 & 0.0393 & 0.7065 & 0.0284 \\
			\bottomrule\end{tabular}
	\end{table}
	
	\subsection{Implementation of the model-based estimators} 	\label{app:simulation_implementation}
		Full-sample IPW fits logistic regressions of $A_1$ on $X_1$ and of $A_2$ on
	$(X_1,A_1,X_2)$, then forms a H\'ajek estimator. G-computation regresses $Y$ linearly on $(X_1,A_1,X_2,A_2)$ at the
	second stage and the stage two prediction under the regime linearly on
	$(X_1,A_1)$ at the first stage. These working models use the original covariates and treatment indicators. They do not include the regime-related features used for matching and stratification, which the proposed H\'ajek estimator uses only for balance and not for outcome prediction. LTMLE and SDR use the same predictor sets
	for their outcome working models. Their treatment probabilities come from
	the logistic regressions used for full-sample IPW, and the stage-specific
	weights are formed directly from these estimated probabilities. Both methods
	use five-fold cross-fitting, with folds shared across methods and regimes
	within each replication. For G-computation, standard errors come from a
	sandwich variance estimator for the stacked estimating equations of both
	regression stages and the final empirical average. For LTMLE and SDR, they
	come from the empirical variance of the estimated efficient influence
	function, evaluated with the cross-fitted nuisance estimates.
	
	\subsection{Complete performance results}\label{app:sim_results} Tables~\ref{tab:v7-full-ll}-\ref{tab:v7-full-nn} report complete	results for all four regimes in each scenario, including the unstratified	matched estimator and every value of $S$ considered, over $1{,}000$	replications per cell. Beyond the quantities in the main text, they give	Bias$_M$, the mean estimated variance, the Monte Carlo variance of the point	estimates, and the mean interval width. Coverage$_Q$ is defined as in Section~\ref{sec:sim_performance}, and Coverage$_M$ is the corresponding proportion of intervals containing the matched-sample regime mean; for full-sample IPW, g-computation, LTMLE, and SDR, Coverage$_M$ is a cross-target diagnostic only. Because the potential outcomes are known in the simulation, the tables also	separate error around the finite matched-sample regime mean from the	departure of that mean from the population target. For replication $b$, let	$\overline Y_{\mathcal M_b}(g)=|\mathcal M_b|^{-1}\sum_{i\in\mathcal	M_b}Y_i(g)$, and let $\mathrm{Bias}_{\mathcal M}(g)$ be the Monte Carlo	average of $\widehat\mu_b(g)-\overline Y_{\mathcal M_b}(g)$. Then	$$	\mathrm{Bias}_Q(g)	=	\mathrm{Bias}_{\mathcal M}(g)	+	\frac{1}{B}\sum_{b=1}^B	\{\overline Y_{\mathcal M_b}(g)-\mu_Q(g)\},	$$	where the final term is the average difference between the matched-sample and population regime means, which arises from selection. For the proposed estimator with $S=5$, this gap is largest for the	two dynamic regimes under linear treatment assignment, ranging from	$-0.142$ to $-0.271$ in LL and LN, against at most $0.113$ in absolute value	in NL and NN. Close balance on the prespecified features therefore need not	eliminate population-target error when those features do not span the	relevant outcome functions.
	
	
	\begin{table}[!htbp]\centering
		\caption{LL: linear treatment, linear outcome. Bias, variance, RMSE, and interval performance over 1,000 replications.}
		\label{tab:v7-full-ll}
		\resizebox*{\textwidth}{!}{
		\begin{tabular}{lrrrrrrrr}\hline
			Method & Bias$_Q$ & Bias$_M$ & Est. var. & MC var. & RMSE$_Q$ & Coverage$_Q$ & Coverage$_M$ & Width \\
			\hline
			\multicolumn{9}{l}{\itshape Static 1: $(1,1)$} \\
			IPW & 0.001 & -0.033 & 1.620 & 1.644 & 1.281 & 90.8 & 91.6 & 4.370 \\
			Unstratified matched & 0.071 & 0.038 & 0.087 & 0.049 & 0.233 & 98.7 & 100.0 & 1.156 \\
			Stratified ($S=3$) & 0.071 & 0.038 & 0.062 & 0.049 & 0.233 & 95.9 & 100.0 & 0.977 \\
			Stratified ($S=5$) & 0.071 & 0.038 & 0.078 & 0.049 & 0.233 & 97.9 & 100.0 & 1.092 \\
			Stratified ($S=10$) & 0.071 & 0.038 & 0.087 & 0.049 & 0.233 & 98.6 & 100.0 & 1.154 \\
			Stratified ($S=15$) & 0.071 & 0.038 & 0.087 & 0.049 & 0.233 & 98.7 & 100.0 & 1.152 \\
			Stratified ($S=20$) & 0.071 & 0.038 & 0.086 & 0.049 & 0.233 & 98.5 & 100.0 & 1.151 \\
			Matched (refit PS) & 0.033 & 0.000 & 0.064 & 0.049 & 0.223 & 96.9 & 100.0 & 0.987 \\
			G-computation & 0.021 & -0.013 & 0.050 & 0.050 & 0.224 & 95.1 & 100.0 & 0.874 \\
			LTMLE & 0.021 & -0.012 & 0.051 & 0.051 & 0.227 & 95.9 & 100.0 & 0.884 \\
			SDR & 0.021 & -0.012 & 0.051 & 0.051 & 0.227 & 95.8 & 100.0 & 0.884 \\
			\addlinespace[3pt]
			\multicolumn{9}{l}{\itshape Static 2: $(0,0)$} \\
			IPW & -0.003 & -0.036 & 1.178 & 1.212 & 1.100 & 91.6 & 91.4 & 3.921 \\
			Unstratified matched & -0.015 & -0.048 & 0.101 & 0.049 & 0.221 & 99.7 & 100.0 & 1.246 \\
			Stratified ($S=3$) & -0.015 & -0.048 & 0.076 & 0.049 & 0.221 & 99.1 & 100.0 & 1.077 \\
			Stratified ($S=5$) & -0.014 & -0.048 & 0.092 & 0.049 & 0.221 & 99.4 & 100.0 & 1.186 \\
			Stratified ($S=10$) & -0.015 & -0.048 & 0.101 & 0.049 & 0.221 & 99.6 & 100.0 & 1.243 \\
			Stratified ($S=15$) & -0.015 & -0.048 & 0.101 & 0.049 & 0.221 & 99.7 & 100.0 & 1.242 \\
			Stratified ($S=20$) & -0.014 & -0.048 & 0.100 & 0.049 & 0.221 & 99.6 & 100.0 & 1.240 \\
			Matched (refit PS) & 0.028 & -0.005 & 0.064 & 0.049 & 0.222 & 97.6 & 100.0 & 0.989 \\
			G-computation & 0.021 & -0.012 & 0.050 & 0.050 & 0.224 & 95.4 & 100.0 & 0.874 \\
			LTMLE & 0.021 & -0.012 & 0.051 & 0.051 & 0.226 & 95.3 & 100.0 & 0.882 \\
			SDR & 0.021 & -0.012 & 0.051 & 0.051 & 0.226 & 95.3 & 100.0 & 0.882 \\
			\addlinespace[3pt]
			\multicolumn{9}{l}{\itshape Dynamic 1} \\
			IPW & -0.041 & 0.101 & 2.068 & 2.014 & 1.419 & 96.0 & 95.1 & 5.142 \\
			Unstratified matched & -0.093 & 0.050 & 0.099 & 0.046 & 0.233 & 99.6 & 100.0 & 1.230 \\
			Stratified ($S=3$) & -0.093 & 0.050 & 0.079 & 0.046 & 0.233 & 98.9 & 100.0 & 1.097 \\
			Stratified ($S=5$) & -0.092 & 0.050 & 0.091 & 0.046 & 0.233 & 99.3 & 100.0 & 1.178 \\
			Stratified ($S=10$) & -0.093 & 0.050 & 0.098 & 0.046 & 0.233 & 99.6 & 100.0 & 1.222 \\
			Stratified ($S=15$) & -0.093 & 0.050 & 0.097 & 0.046 & 0.233 & 99.6 & 100.0 & 1.218 \\
			Stratified ($S=20$) & -0.093 & 0.050 & 0.096 & 0.046 & 0.233 & 99.5 & 100.0 & 1.214 \\
			Matched (refit PS) & -0.085 & 0.057 & 0.130 & 0.046 & 0.230 & 99.9 & 100.0 & 1.413 \\
			G-computation & 0.003 & 0.146 & 0.035 & 0.034 & 0.185 & 95.0 & 98.5 & 0.730 \\
			LTMLE & 0.006 & 0.149 & 0.040 & 0.039 & 0.199 & 94.9 & 97.9 & 0.784 \\
			SDR & 0.006 & 0.149 & 0.040 & 0.040 & 0.199 & 94.8 & 97.9 & 0.784 \\
			\addlinespace[3pt]
			\multicolumn{9}{l}{\itshape Dynamic 2} \\
			IPW & -0.034 & 0.191 & 2.083 & 2.054 & 1.433 & 96.0 & 95.0 & 5.175 \\
			Unstratified matched & -0.289 & -0.065 & 0.128 & 0.052 & 0.369 & 96.6 & 100.0 & 1.399 \\
			Stratified ($S=3$) & -0.289 & -0.064 & 0.097 & 0.052 & 0.369 & 93.0 & 100.0 & 1.217 \\
			Stratified ($S=5$) & -0.290 & -0.065 & 0.117 & 0.052 & 0.369 & 94.9 & 100.0 & 1.336 \\
			Stratified ($S=10$) & -0.289 & -0.065 & 0.126 & 0.052 & 0.369 & 96.6 & 100.0 & 1.392 \\
			Stratified ($S=15$) & -0.289 & -0.065 & 0.126 & 0.052 & 0.368 & 96.5 & 100.0 & 1.388 \\
			Stratified ($S=20$) & -0.290 & -0.065 & 0.125 & 0.052 & 0.369 & 96.4 & 100.0 & 1.384 \\
			Matched (refit PS) & -0.282 & -0.058 & 0.171 & 0.052 & 0.363 & 99.2 & 100.0 & 1.618 \\
			G-computation & 0.092 & 0.316 & 0.037 & 0.036 & 0.211 & 92.7 & 73.0 & 0.755 \\
			LTMLE & 0.003 & 0.228 & 0.042 & 0.042 & 0.204 & 96.0 & 92.5 & 0.807 \\
			SDR & 0.003 & 0.228 & 0.042 & 0.042 & 0.204 & 95.8 & 92.5 & 0.807 \\
			\hline\end{tabular}}
	\end{table}
	\clearpage
	\begin{table}[!htbp]\centering
		\fontsize{8.8}{10.8}\selectfont\setlength{\tabcolsep}{4.1pt}
		\caption{LN: linear treatment, nonlinear outcome. Bias, variance, RMSE, and interval performance over 1,000 replications.}
		\label{tab:v7-full-ln}
		\begin{tabular}{@{}lrrrrrrrr@{}}\toprule
			Method & Bias$_Q$ & Bias$_M$ & Est. var. & MC var. & RMSE$_Q$ & Coverage$_Q$ & Coverage$_M$ & Width \\
			\midrule
			\multicolumn{9}{l}{\itshape Static 1: $(1,1)$} \\
			IPW & 0.007 & 0.074 & 1.640 & 1.647 & 1.283 & 90.7 & 90.6 & 4.466 \\
			Unstratified matched & -0.139 & -0.072 & 0.110 & 0.067 & 0.293 & 97.1 & 100.0 & 1.296 \\
			Stratified ($S=3$) & -0.139 & -0.072 & 0.081 & 0.067 & 0.293 & 93.6 & 100.0 & 1.113 \\
			Stratified ($S=5$) & -0.138 & -0.071 & 0.099 & 0.067 & 0.293 & 96.6 & 100.0 & 1.228 \\
			Stratified ($S=10$) & -0.139 & -0.072 & 0.109 & 0.067 & 0.293 & 97.0 & 100.0 & 1.293 \\
			Stratified ($S=15$) & -0.139 & -0.072 & 0.109 & 0.067 & 0.293 & 97.1 & 100.0 & 1.291 \\
			Stratified ($S=20$) & -0.139 & -0.072 & 0.109 & 0.067 & 0.293 & 97.1 & 100.0 & 1.290 \\
			Matched (refit PS) & -0.177 & -0.110 & 0.083 & 0.066 & 0.311 & 93.1 & 100.0 & 1.128 \\
			G-computation & 0.001 & 0.068 & 0.061 & 0.060 & 0.245 & 95.9 & 100.0 & 0.965 \\
			LTMLE & 0.031 & 0.098 & 0.107 & 0.100 & 0.317 & 95.2 & 99.9 & 1.211 \\
			SDR & 0.031 & 0.098 & 0.107 & 0.101 & 0.320 & 95.0 & 99.9 & 1.210 \\
			\addlinespace[3pt]
			\multicolumn{9}{l}{\itshape Static 2: $(0,0)$} \\
			IPW & -0.016 & 0.016 & 1.478 & 1.522 & 1.233 & 90.2 & 90.9 & 4.341 \\
			Unstratified matched & -0.074 & -0.042 & 0.123 & 0.063 & 0.262 & 99.4 & 100.0 & 1.373 \\
			Stratified ($S=3$) & -0.074 & -0.042 & 0.094 & 0.063 & 0.262 & 98.3 & 100.0 & 1.196 \\
			Stratified ($S=5$) & -0.074 & -0.042 & 0.112 & 0.063 & 0.262 & 98.9 & 100.0 & 1.308 \\
			Stratified ($S=10$) & -0.074 & -0.043 & 0.123 & 0.063 & 0.262 & 99.5 & 100.0 & 1.370 \\
			Stratified ($S=15$) & -0.074 & -0.043 & 0.122 & 0.063 & 0.262 & 99.4 & 100.0 & 1.368 \\
			Stratified ($S=20$) & -0.074 & -0.042 & 0.122 & 0.063 & 0.262 & 99.4 & 100.0 & 1.366 \\
			Matched (refit PS) & -0.030 & 0.002 & 0.082 & 0.063 & 0.253 & 97.3 & 100.0 & 1.120 \\
			G-computation & 0.056 & 0.088 & 0.061 & 0.062 & 0.254 & 94.6 & 100.0 & 0.971 \\
			LTMLE & 0.011 & 0.042 & 0.085 & 0.080 & 0.283 & 94.8 & 100.0 & 1.114 \\
			SDR & 0.011 & 0.043 & 0.085 & 0.081 & 0.285 & 95.0 & 100.0 & 1.113 \\
			\addlinespace[3pt]
			\multicolumn{9}{l}{\itshape Dynamic 1} \\
			IPW & -0.046 & 0.177 & 2.340 & 2.273 & 1.508 & 95.9 & 94.8 & 5.508 \\
			Unstratified matched & -0.168 & 0.055 & 0.134 & 0.075 & 0.320 & 97.8 & 100.0 & 1.434 \\
			Stratified ($S=3$) & -0.168 & 0.055 & 0.106 & 0.075 & 0.320 & 95.4 & 100.0 & 1.274 \\
			Stratified ($S=5$) & -0.168 & 0.055 & 0.123 & 0.075 & 0.320 & 96.9 & 100.0 & 1.373 \\
			Stratified ($S=10$) & -0.168 & 0.055 & 0.133 & 0.075 & 0.320 & 97.8 & 100.0 & 1.425 \\
			Stratified ($S=15$) & -0.168 & 0.055 & 0.132 & 0.074 & 0.320 & 97.7 & 100.0 & 1.420 \\
			Stratified ($S=20$) & -0.168 & 0.055 & 0.131 & 0.075 & 0.321 & 97.7 & 100.0 & 1.416 \\
			Matched (refit PS) & -0.160 & 0.063 & 0.177 & 0.075 & 0.316 & 99.1 & 100.0 & 1.646 \\
			G-computation & 0.024 & 0.247 & 0.043 & 0.042 & 0.206 & 95.4 & 86.8 & 0.813 \\
			LTMLE & 0.008 & 0.231 & 0.117 & 0.108 & 0.328 & 96.0 & 96.1 & 1.255 \\
			SDR & 0.009 & 0.232 & 0.117 & 0.110 & 0.332 & 96.1 & 96.0 & 1.254 \\
			\addlinespace[3pt]
			\multicolumn{9}{l}{\itshape Dynamic 2} \\
			IPW & -0.039 & 0.232 & 2.368 & 2.337 & 1.528 & 95.6 & 95.2 & 5.556 \\
			Unstratified matched & -0.223 & 0.048 & 0.162 & 0.074 & 0.351 & 98.0 & 100.0 & 1.577 \\
			Stratified ($S=3$) & -0.222 & 0.048 & 0.123 & 0.074 & 0.351 & 95.8 & 100.0 & 1.375 \\
			Stratified ($S=5$) & -0.223 & 0.048 & 0.149 & 0.074 & 0.352 & 97.2 & 100.0 & 1.508 \\
			Stratified ($S=10$) & -0.223 & 0.048 & 0.161 & 0.074 & 0.352 & 97.8 & 100.0 & 1.570 \\
			Stratified ($S=15$) & -0.223 & 0.048 & 0.160 & 0.074 & 0.351 & 97.7 & 100.0 & 1.565 \\
			Stratified ($S=20$) & -0.223 & 0.047 & 0.159 & 0.074 & 0.352 & 97.8 & 100.0 & 1.561 \\
			Matched (refit PS) & -0.218 & 0.052 & 0.219 & 0.074 & 0.349 & 99.3 & 100.0 & 1.833 \\
			G-computation & 0.018 & 0.289 & 0.045 & 0.044 & 0.211 & 95.1 & 81.6 & 0.836 \\
			LTMLE & 0.002 & 0.273 & 0.120 & 0.107 & 0.326 & 95.9 & 95.6 & 1.271 \\
			SDR & 0.004 & 0.274 & 0.120 & 0.109 & 0.330 & 96.0 & 95.3 & 1.270 \\
			\bottomrule\end{tabular}
	\end{table}
	\clearpage
	\begin{table}[!htbp]\centering
		\caption{NL: nonlinear treatment, linear outcome. Bias, variance, RMSE, and interval performance over 1,000 replications.}
		\label{tab:v7-full-nl}
		\resizebox*{\textwidth}{!}{
		\begin{tabular}{lrrrrrrrr}\hline
			Method & Bias$_Q$ & Bias$_M$ & Est. var. & MC var. & RMSE$_Q$ & Coverage$_Q$ & Coverage$_M$ & Width \\
			\hline
			\multicolumn{9}{l}{\itshape Static 1: $(1,1)$} \\
			IPW & -0.566 & -0.619 & 6.172 & 7.966 & 2.877 & 88.1 & 89.4 & 7.797 \\
			Unstratified matched & 0.110 & 0.057 & 0.119 & 0.051 & 0.250 & 99.4 & 100.0 & 1.353 \\
			Stratified ($S=3$) & 0.110 & 0.058 & 0.083 & 0.051 & 0.250 & 97.5 & 100.0 & 1.124 \\
			Stratified ($S=5$) & 0.110 & 0.057 & 0.074 & 0.051 & 0.250 & 96.3 & 100.0 & 1.063 \\
			Stratified ($S=10$) & 0.109 & 0.057 & 0.105 & 0.051 & 0.251 & 97.9 & 100.0 & 1.263 \\
			Stratified ($S=15$) & 0.110 & 0.057 & 0.118 & 0.051 & 0.250 & 99.4 & 100.0 & 1.345 \\
			Stratified ($S=20$) & 0.109 & 0.057 & 0.117 & 0.051 & 0.250 & 99.3 & 100.0 & 1.342 \\
			Matched (refit PS) & 0.060 & 0.008 & 0.095 & 0.051 & 0.233 & 99.0 & 100.0 & 1.207 \\
			G-computation & 0.021 & -0.032 & 0.050 & 0.050 & 0.224 & 95.5 & 100.0 & 0.876 \\
			LTMLE & 0.020 & -0.032 & 0.055 & 0.054 & 0.233 & 95.7 & 100.0 & 0.911 \\
			SDR & 0.020 & -0.032 & 0.055 & 0.055 & 0.235 & 95.9 & 100.0 & 0.911 \\
			\addlinespace[3pt]
			\multicolumn{9}{l}{\itshape Static 2: $(0,0)$} \\
			IPW & -0.030 & -0.082 & 0.803 & 0.837 & 0.915 & 91.7 & 91.1 & 3.196 \\
			Unstratified matched & -0.003 & -0.055 & 0.171 & 0.051 & 0.227 & 100.0 & 100.0 & 1.618 \\
			Stratified ($S=3$) & -0.003 & -0.056 & 0.131 & 0.051 & 0.227 & 99.8 & 100.0 & 1.413 \\
			Stratified ($S=5$) & -0.003 & -0.056 & 0.121 & 0.052 & 0.227 & 99.8 & 100.0 & 1.359 \\
			Stratified ($S=10$) & -0.003 & -0.056 & 0.155 & 0.052 & 0.227 & 99.9 & 100.0 & 1.538 \\
			Stratified ($S=15$) & -0.003 & -0.055 & 0.169 & 0.052 & 0.227 & 100.0 & 100.0 & 1.608 \\
			Stratified ($S=20$) & -0.003 & -0.055 & 0.168 & 0.052 & 0.227 & 100.0 & 100.0 & 1.604 \\
			Matched (refit PS) & 0.068 & 0.016 & 0.096 & 0.051 & 0.237 & 99.0 & 100.0 & 1.214 \\
			G-computation & 0.021 & -0.031 & 0.050 & 0.050 & 0.224 & 94.8 & 100.0 & 0.873 \\
			LTMLE & 0.021 & -0.031 & 0.050 & 0.050 & 0.225 & 95.3 & 100.0 & 0.877 \\
			SDR & 0.021 & -0.031 & 0.050 & 0.050 & 0.225 & 95.3 & 100.0 & 0.877 \\
			\addlinespace[3pt]
			\multicolumn{9}{l}{\itshape Dynamic 1} \\
			IPW & -0.209 & -0.163 & 5.116 & 6.514 & 2.559 & 89.6 & 89.7 & 7.167 \\
			Unstratified matched & -0.037 & 0.010 & 0.159 & 0.061 & 0.250 & 99.9 & 100.0 & 1.562 \\
			Stratified ($S=3$) & -0.037 & 0.010 & 0.125 & 0.061 & 0.250 & 99.7 & 100.0 & 1.381 \\
			Stratified ($S=5$) & -0.038 & 0.008 & 0.118 & 0.061 & 0.251 & 99.7 & 100.0 & 1.346 \\
			Stratified ($S=10$) & -0.037 & 0.010 & 0.145 & 0.061 & 0.250 & 99.7 & 100.0 & 1.487 \\
			Stratified ($S=15$) & -0.037 & 0.010 & 0.154 & 0.061 & 0.250 & 99.8 & 100.0 & 1.536 \\
			Stratified ($S=20$) & -0.036 & 0.010 & 0.152 & 0.061 & 0.250 & 99.8 & 100.0 & 1.527 \\
			Matched (refit PS) & -0.022 & 0.024 & 0.209 & 0.061 & 0.249 & 100.0 & 100.0 & 1.789 \\
			G-computation & -0.018 & 0.029 & 0.034 & 0.034 & 0.185 & 95.1 & 98.7 & 0.728 \\
			LTMLE & 0.036 & 0.083 & 0.044 & 0.043 & 0.212 & 94.7 & 97.2 & 0.812 \\
			SDR & 0.037 & 0.083 & 0.044 & 0.044 & 0.213 & 94.5 & 96.9 & 0.812 \\
			\addlinespace[3pt]
			\multicolumn{9}{l}{\itshape Dynamic 2} \\
			IPW & -0.038 & 0.074 & 5.019 & 6.404 & 2.530 & 87.7 & 85.9 & 7.084 \\
			Unstratified matched & -0.185 & -0.073 & 0.174 & 0.064 & 0.313 & 99.3 & 100.0 & 1.635 \\
			Stratified ($S=3$) & -0.185 & -0.072 & 0.127 & 0.064 & 0.313 & 97.7 & 100.0 & 1.396 \\
			Stratified ($S=5$) & -0.186 & -0.073 & 0.123 & 0.064 & 0.314 & 97.4 & 100.0 & 1.375 \\
			Stratified ($S=10$) & -0.187 & -0.074 & 0.157 & 0.064 & 0.314 & 98.9 & 100.0 & 1.549 \\
			Stratified ($S=15$) & -0.185 & -0.073 & 0.170 & 0.064 & 0.314 & 99.2 & 100.0 & 1.613 \\
			Stratified ($S=20$) & -0.186 & -0.073 & 0.168 & 0.064 & 0.314 & 99.2 & 100.0 & 1.605 \\
			Matched (refit PS) & -0.177 & -0.064 & 0.233 & 0.064 & 0.308 & 99.9 & 100.0 & 1.892 \\
			G-computation & 0.073 & 0.185 & 0.037 & 0.036 & 0.203 & 93.2 & 89.5 & 0.754 \\
			LTMLE & 0.093 & 0.205 & 0.046 & 0.044 & 0.230 & 92.6 & 88.1 & 0.834 \\
			SDR & 0.093 & 0.206 & 0.046 & 0.045 & 0.232 & 92.5 & 88.1 & 0.834 \\
			\hline\end{tabular}}
	\end{table}
	\clearpage
	\begin{table}[!htbp]\centering
		\caption{NN: nonlinear treatment, nonlinear outcome. Bias, variance, RMSE, and interval performance over 1,000 replications.}
		\label{tab:v7-full-nn}
		\resizebox*{\textwidth}{!}{
		\begin{tabular}{lrrrrrrrr}\hline
			Method & Bias$_Q$ & Bias$_M$ & Est. var. & MC var. & RMSE$_Q$ & Coverage$_Q$ & Coverage$_M$ & Width \\
			\hline
			\multicolumn{9}{l}{\itshape Static 1: $(1,1)$} \\
			IPW & 0.021 & -0.029 & 5.718 & 7.177 & 2.678 & 84.5 & 85.3 & 7.674 \\
			Unstratified matched & 0.074 & 0.025 & 0.142 & 0.067 & 0.269 & 99.2 & 100.0 & 1.474 \\
			Stratified ($S=3$) & 0.075 & 0.025 & 0.101 & 0.067 & 0.269 & 97.8 & 100.0 & 1.240 \\
			Stratified ($S=5$) & 0.074 & 0.024 & 0.094 & 0.067 & 0.269 & 96.9 & 100.0 & 1.199 \\
			Stratified ($S=10$) & 0.074 & 0.024 & 0.126 & 0.067 & 0.269 & 98.3 & 100.0 & 1.384 \\
			Stratified ($S=15$) & 0.075 & 0.025 & 0.140 & 0.067 & 0.269 & 99.2 & 100.0 & 1.465 \\
			Stratified ($S=20$) & 0.074 & 0.024 & 0.139 & 0.067 & 0.269 & 99.2 & 100.0 & 1.462 \\
			Matched (refit PS) & 0.025 & -0.025 & 0.117 & 0.067 & 0.259 & 98.9 & 100.0 & 1.342 \\
			G-computation & 0.599 & 0.549 & 0.060 & 0.059 & 0.647 & 31.6 & 29.1 & 0.961 \\
			LTMLE & 0.734 & 0.684 & 0.454 & 0.382 & 0.959 & 58.5 & 71.0 & 1.715 \\
			SDR & 0.742 & 0.692 & 0.455 & 0.454 & 1.002 & 58.1 & 69.8 & 1.716 \\
			\addlinespace[3pt]
			\multicolumn{9}{l}{\itshape Static 2: $(0,0)$} \\
			IPW & -0.376 & -0.462 & 1.087 & 1.139 & 1.131 & 82.6 & 82.2 & 3.636 \\
			Unstratified matched & -0.039 & -0.125 & 0.208 & 0.069 & 0.266 & 99.9 & 100.0 & 1.787 \\
			Stratified ($S=3$) & -0.039 & -0.125 & 0.163 & 0.069 & 0.266 & 99.7 & 100.0 & 1.578 \\
			Stratified ($S=5$) & -0.039 & -0.125 & 0.155 & 0.069 & 0.266 & 99.7 & 100.0 & 1.542 \\
			Stratified ($S=10$) & -0.039 & -0.125 & 0.191 & 0.069 & 0.266 & 99.8 & 100.0 & 1.706 \\
			Stratified ($S=15$) & -0.039 & -0.125 & 0.206 & 0.069 & 0.266 & 99.9 & 100.0 & 1.776 \\
			Stratified ($S=20$) & -0.039 & -0.125 & 0.205 & 0.069 & 0.266 & 99.8 & 100.0 & 1.772 \\
			Matched (refit PS) & 0.035 & -0.050 & 0.126 & 0.070 & 0.266 & 99.1 & 100.0 & 1.390 \\
			G-computation & -0.358 & -0.444 & 0.060 & 0.060 & 0.433 & 67.5 & 61.2 & 0.959 \\
			LTMLE & -0.292 & -0.378 & 0.084 & 0.080 & 0.406 & 78.5 & 73.1 & 1.090 \\
			SDR & -0.291 & -0.377 & 0.084 & 0.081 & 0.407 & 78.6 & 72.9 & 1.090 \\
			\addlinespace[3pt]
			\multicolumn{9}{l}{\itshape Dynamic 1} \\
			IPW & -0.016 & 0.005 & 4.892 & 6.018 & 2.452 & 90.2 & 90.8 & 7.243 \\
			Unstratified matched & 0.070 & 0.091 & 0.214 & 0.103 & 0.328 & 99.7 & 100.0 & 1.813 \\
			Stratified ($S=3$) & 0.071 & 0.091 & 0.166 & 0.103 & 0.328 & 98.9 & 100.0 & 1.596 \\
			Stratified ($S=5$) & 0.069 & 0.089 & 0.162 & 0.103 & 0.328 & 98.9 & 100.0 & 1.576 \\
			Stratified ($S=10$) & 0.070 & 0.090 & 0.195 & 0.103 & 0.328 & 99.1 & 100.0 & 1.727 \\
			Stratified ($S=15$) & 0.071 & 0.091 & 0.207 & 0.103 & 0.328 & 99.6 & 100.0 & 1.784 \\
			Stratified ($S=20$) & 0.071 & 0.091 & 0.205 & 0.103 & 0.329 & 99.6 & 100.0 & 1.772 \\
			Matched (refit PS) & 0.086 & 0.106 & 0.281 & 0.103 & 0.332 & 99.9 & 100.0 & 2.075 \\
			G-computation & 0.053 & 0.073 & 0.041 & 0.040 & 0.207 & 95.3 & 94.6 & 0.795 \\
			LTMLE & 0.396 & 0.416 & 0.452 & 0.380 & 0.733 & 90.1 & 91.1 & 1.688 \\
			SDR & 0.410 & 0.430 & 0.455 & 0.439 & 0.779 & 90.0 & 90.9 & 1.696 \\
			\addlinespace[3pt]
			\multicolumn{9}{l}{\itshape Dynamic 2} \\
			IPW & 0.173 & 0.236 & 4.843 & 5.984 & 2.451 & 87.8 & 86.7 & 7.203 \\
			Unstratified matched & -0.083 & -0.021 & 0.219 & 0.089 & 0.310 & 99.6 & 100.0 & 1.832 \\
			Stratified ($S=3$) & -0.083 & -0.020 & 0.160 & 0.089 & 0.310 & 98.6 & 100.0 & 1.566 \\
			Stratified ($S=5$) & -0.084 & -0.021 & 0.159 & 0.089 & 0.310 & 98.5 & 100.0 & 1.560 \\
			Stratified ($S=10$) & -0.085 & -0.022 & 0.198 & 0.089 & 0.309 & 99.1 & 100.0 & 1.738 \\
			Stratified ($S=15$) & -0.083 & -0.021 & 0.213 & 0.089 & 0.310 & 99.5 & 100.0 & 1.808 \\
			Stratified ($S=20$) & -0.084 & -0.022 & 0.211 & 0.089 & 0.310 & 99.6 & 100.0 & 1.799 \\
			Matched (refit PS) & -0.078 & -0.015 & 0.297 & 0.089 & 0.308 & 100.0 & 100.0 & 2.135 \\
			G-computation & 0.066 & 0.128 & 0.044 & 0.043 & 0.217 & 94.4 & 93.4 & 0.824 \\
			LTMLE & 0.463 & 0.526 & 0.448 & 0.372 & 0.765 & 85.9 & 85.6 & 1.686 \\
			SDR & 0.479 & 0.542 & 0.453 & 0.436 & 0.816 & 85.5 & 85.5 & 1.697 \\
			\hline\end{tabular}}
	\end{table}

\subsection{Inference for the augmented estimator}\label{app:boot}

We evaluated the augmented estimator on the original simulated datasets, matched samples and $S=5$ strata, with 1,000 replications in each of the four scenarios. Working outcome functions were fitted by unpenalized linear regression on the same prespecified basis used for matching and stratification, using only cohort members excluded from the matched sample. We also used the observed actions as main effects. 

At the second stage, we fitted one regression of the observed outcome $Y$ on the second-stage design basis and the observed actions $A_1$ and $A_2$. This regression was shared across all four regimes. For each regime $g$, we then generated $\widehat m_{g,2}$ for both training and matched individuals by setting $A_2=g_2(H_2)$ in the prediction inputs, while retaining each individual's observed $A_1$ and covariate history.

At the first stage, we used the training individuals' $\widehat m_{g,2}$ predictions as the response in a regression on the first-stage design basis and the observed action $A_1$. This gave four first-stage regressions with the same training individuals and predictors; the pseudo-response varied by regime. The first-stage predictors contained only information available at that decision point. For matched individuals, we obtained $\widehat m_{g,1}$ by setting $A_1=g_1(H_1)$ in the prediction inputs. The resulting $\widehat m_{g,1}$ and $\widehat m_{g,2}$ predictions were used to compute the stratified augmented estimator in Section~3.5.

We compared the Section~4.4 analytic interval with a normal interval based on 1,000 bootstrap resamples per replication. Each draw independently resampled the unmatched training individuals and resampled matched individuals within the original stratum-by-observed-treatment-path cells, keeping the cell sizes fixed. Both working regressions were refitted on the resampled training individuals; matching and stratification remained fixed. Resampling indices were shared across regimes and paired scenarios sharing a design. Both 95\% intervals were centered at the original augmented estimate, with half-width $1.96$ times the respective standard error. The bootstrap standard error was the standard deviation of the bootstrap estimates. The analytic calculation conditions on the matched sample, strata and fitted working functions, whereas this bootstrap also includes variation from resampling the training and matched individuals.

Table~\ref{tab:boot} uses the bias and coverage measures reported in the preceding simulation tables. In addition to the mean estimated variance and the Monte Carlo variance of the estimates, it reports the Monte Carlo variance of the error relative to each replication's matched-sample regime mean (MC error var.$_M$). The analytic and bootstrap intervals use the same point estimates, so their biases and Monte Carlo variances coincide.

Analytic matched-sample coverage was 96.5\%--96.9\% for the static regimes under LL and NL, but 81.2\%--91.1\% for the dynamic regimes across all four scenarios. For every dynamic regime, the mean analytic variance was below the Monte Carlo error variance, with ratios of 0.65--0.82. Residual bias also remained relevant: for Static~1 under LN, matched-sample bias was -0.109 and analytic coverage was 72.2\%.

Compared with the stratified H\'ajek estimator at $S=5$ in Appendix~\ref{app:sim_results}, augmentation reduced the absolute matched-sample bias in seven of the eight cells with a linear outcome, with a small increase in the remaining cell, from 0.008 to 0.010 for Dynamic~1 under NL. With the nonlinear outcome, it increased the absolute matched-sample bias in five of the eight cells, most for Static~1 under LN, from 0.071 to 0.109. Misspecified working models can therefore increase the bias of the augmented estimator relative to the H\'ajek estimator, even when covariate balance on the prespecified features is good.

The bootstrap intervals were wider, with mean widths from 0.671 to 0.999 compared with 0.132 to 0.450 for the analytic intervals, because they also reflect the sampling variability of the training and matched samples. They covered the matched-sample regime mean in 99.7\% to 100\% of replications. Coverage of $\mu_Q(g)$ ranged from 21.5\% to 57.0\% for the analytic intervals and from 72.5\% to 92.1\% for the bootstrap intervals. Neither interval reflects the variability from constructing the design or the difference between the matched-sample and population regime means.

\clearpage
\begin{table}[!htbp]\centering
	\caption{Augmented estimator at $S=5$: analytic and bootstrap intervals across four scenarios, with 1,000 replications per scenario and 1,000 bootstrap resamples per replication.}
	\label{tab:boot}
	\resizebox{\textwidth}{!}{
		\begin{tabular}{lrrrrrrrr}
			\hline
			Interval & Bias$_Q$ & Bias$_M$ & Est.\ var. & MC var. & MC error var.$_M$ & Coverage$_Q$ (\%) & Coverage$_M$ (\%) & Width \\
			\hline
			\multicolumn{9}{l}{\textbf{LL: linear treatment and linear outcome}} \\
			\multicolumn{9}{l}{\textit{Static 1 $(1,1)$}} \\
			Analytic & 0.034 & 0.001 & 0.00114 & 0.04978 & 0.00096 & 21.5 & 96.5 & 0.132 \\
			Bootstrap & 0.034 & 0.001 & 0.03165 & 0.04978 & 0.00096 & 88.0 & 100.0 & 0.695 \\
			\multicolumn{9}{l}{\textit{Static 2 $(0,0)$}} \\
			Analytic & 0.034 & 0.000 & 0.00113 & 0.04924 & 0.00096 & 21.6 & 96.8 & 0.132 \\
			Bootstrap & 0.034 & 0.000 & 0.03156 & 0.04924 & 0.00096 & 88.0 & 100.0 & 0.694 \\
			\multicolumn{9}{l}{\textit{Dynamic 1}} \\
			Analytic & -0.137 & 0.005 & 0.00265 & 0.04377 & 0.00408 & 30.4 & 88.9 & 0.202 \\
			Bootstrap & -0.137 & 0.005 & 0.02948 & 0.04377 & 0.00408 & 80.4 & 100.0 & 0.671 \\
			\multicolumn{9}{l}{\textit{Dynamic 2}} \\
			Analytic & -0.241 & -0.017 & 0.00336 & 0.05150 & 0.00455 & 21.7 & 90.3 & 0.227 \\
			Bootstrap & -0.241 & -0.017 & 0.03714 & 0.05150 & 0.00455 & 72.5 & 100.0 & 0.752 \\
			\midrule
			\multicolumn{9}{l}{\textbf{LN: linear treatment and nonlinear outcome}} \\
			\multicolumn{9}{l}{\textit{Static 1 $(1,1)$}} \\
			Analytic & -0.176 & -0.109 & 0.00595 & 0.06740 & 0.00558 & 34.6 & 72.2 & 0.302 \\
			Bootstrap & -0.176 & -0.109 & 0.04407 & 0.06740 & 0.00558 & 80.8 & 100.0 & 0.820 \\
			\multicolumn{9}{l}{\textit{Static 2 $(0,0)$}} \\
			Analytic & -0.026 & 0.006 & 0.00583 & 0.06385 & 0.00600 & 44.0 & 94.2 & 0.299 \\
			Bootstrap & -0.026 & 0.006 & 0.04323 & 0.06385 & 0.00600 & 87.6 & 100.0 & 0.812 \\
			\multicolumn{9}{l}{\textit{Dynamic 1}} \\
			Analytic & -0.151 & 0.072 & 0.00837 & 0.06747 & 0.01237 & 41.5 & 83.5 & 0.358 \\
			Bootstrap & -0.151 & 0.072 & 0.04656 & 0.06747 & 0.01237 & 84.7 & 99.7 & 0.843 \\
			\multicolumn{9}{l}{\textit{Dynamic 2}} \\
			Analytic & -0.217 & 0.053 & 0.00816 & 0.07305 & 0.00995 & 36.4 & 88.2 & 0.354 \\
			Bootstrap & -0.217 & 0.053 & 0.05339 & 0.07305 & 0.00995 & 81.0 & 100.0 & 0.902 \\
			\midrule
			\multicolumn{9}{l}{\textbf{NL: nonlinear treatment and linear outcome}} \\
			\multicolumn{9}{l}{\textit{Static 1 $(1,1)$}} \\
			Analytic & 0.045 & -0.007 & 0.00195 & 0.05090 & 0.00162 & 28.0 & 96.7 & 0.173 \\
			Bootstrap & 0.045 & -0.007 & 0.03677 & 0.05090 & 0.00162 & 90.3 & 100.0 & 0.751 \\
			\multicolumn{9}{l}{\textit{Static 2 $(0,0)$}} \\
			Analytic & 0.059 & 0.007 & 0.00194 & 0.05144 & 0.00165 & 27.5 & 96.9 & 0.173 \\
			Bootstrap & 0.059 & 0.007 & 0.03681 & 0.05144 & 0.00165 & 89.3 & 100.0 & 0.751 \\
			\multicolumn{9}{l}{\textit{Dynamic 1}} \\
			Analytic & -0.036 & 0.010 & 0.00461 & 0.05270 & 0.00626 & 44.7 & 91.1 & 0.266 \\
			Bootstrap & -0.036 & 0.010 & 0.03687 & 0.05270 & 0.00626 & 89.0 & 100.0 & 0.752 \\
			\multicolumn{9}{l}{\textit{Dynamic 2}} \\
			Analytic & -0.123 & -0.010 & 0.00567 & 0.06381 & 0.00857 & 41.1 & 88.4 & 0.295 \\
			Bootstrap & -0.123 & -0.010 & 0.04426 & 0.06381 & 0.00857 & 85.7 & 100.0 & 0.824 \\
			\midrule
			\multicolumn{9}{l}{\textbf{NN: nonlinear treatment and nonlinear outcome}} \\
			\multicolumn{9}{l}{\textit{Static 1 $(1,1)$}} \\
			Analytic & 0.008 & -0.042 & 0.00886 & 0.06727 & 0.00820 & 52.0 & 93.4 & 0.368 \\
			Bootstrap & 0.008 & -0.042 & 0.05311 & 0.06727 & 0.00820 & 91.7 & 100.0 & 0.902 \\
			\multicolumn{9}{l}{\textit{Static 2 $(0,0)$}} \\
			Analytic & 0.025 & -0.061 & 0.01002 & 0.06930 & 0.00850 & 53.6 & 93.0 & 0.392 \\
			Bootstrap & 0.025 & -0.061 & 0.05553 & 0.06930 & 0.00850 & 92.1 & 100.0 & 0.923 \\
			\multicolumn{9}{l}{\textit{Dynamic 1}} \\
			Analytic & 0.093 & 0.113 & 0.01322 & 0.08534 & 0.01602 & 52.2 & 81.2 & 0.450 \\
			Bootstrap & 0.093 & 0.113 & 0.05968 & 0.08534 & 0.01602 & 88.2 & 99.9 & 0.957 \\
			\multicolumn{9}{l}{\textit{Dynamic 2}} \\
			Analytic & -0.043 & 0.019 & 0.01293 & 0.08863 & 0.01691 & 57.0 & 90.3 & 0.445 \\
			Bootstrap & -0.043 & 0.019 & 0.06504 & 0.08863 & 0.01691 & 90.1 & 100.0 & 0.999 \\
			\hline
	\end{tabular}}
\end{table}

\section{Additional details for early retention studies}\label{app:application_support}
\subsection{More background}\label{app:ecls_details}
Eligibility required confirmed first-time kindergarten enrollment,
sufficient information to construct retention histories, and observed reading and mathematics outcomes. Students missing any of the four reading and mathematics scores used to define regimes at the two decision time points were excluded. These scores were not imputed. The resulting analytic cohorts contained
8,252 students in ECLS-K:1998 and 9,007 in ECLS-K:2011.

The covariates covered 21 domains at each time point, spanning prior achievement, noncognitive skills, demographic characteristics, family circumstances, and teacher, classroom, and school characteristics. General knowledge in ECLS-K:1998 and science in ECLS-K:2011 were cohort-specific achievement measures, and weapons incidents were measured at the school level.
We imputed covariate values still missing in the released ECLS data using means for quantitative variables and modes for categorical variables, separately within each cohort and time point. Indicators of missingness for each imputed covariate were added to the balance features at each time point, so that matching compares retained and promoted students with similar missingness patterns as well as similar observed covariate values.

Let $A_{i1}$ indicate kindergarten retention and $A_{i2}$ indicate retention in first or second grade. The second decision was active only when $A_{i1}=0$, yielding the histories $(0,0)$, $(0,1)$, and $(1,\mathrm{stop})$. After kindergarten retention, no further retention decision was made; subsequent experience followed the observed course. Retention in ECLS-K:1998 was identified from longitudinal grade progression. In ECLS-K:2011, the grade category ``other'' did not distinguish
retention from acceleration. To screen out possible acceleration,
we classified a child in this category as retained only when both
reading and mathematics scores were below their respective
90th-percentile cutoffs among children in the expected grade at
both the first- and second-grade assessments. This classification
remains an indirect measure of retention.

We used the item response theory (IRT) scale scores for the outcomes. Assessment forms varied with performance on routing items, but IRT scoring placed scores on a common scale within each cohort and subject \citep{tourangeau2009eclsk,tourangeau2019eclsk2011}. 

\subsection{Covariate balance}\label{app:application_balance}
\begin{figure}[!htbp]
	\centering
	\includegraphics[width=\textwidth,height=.69\textheight,keepaspectratio]{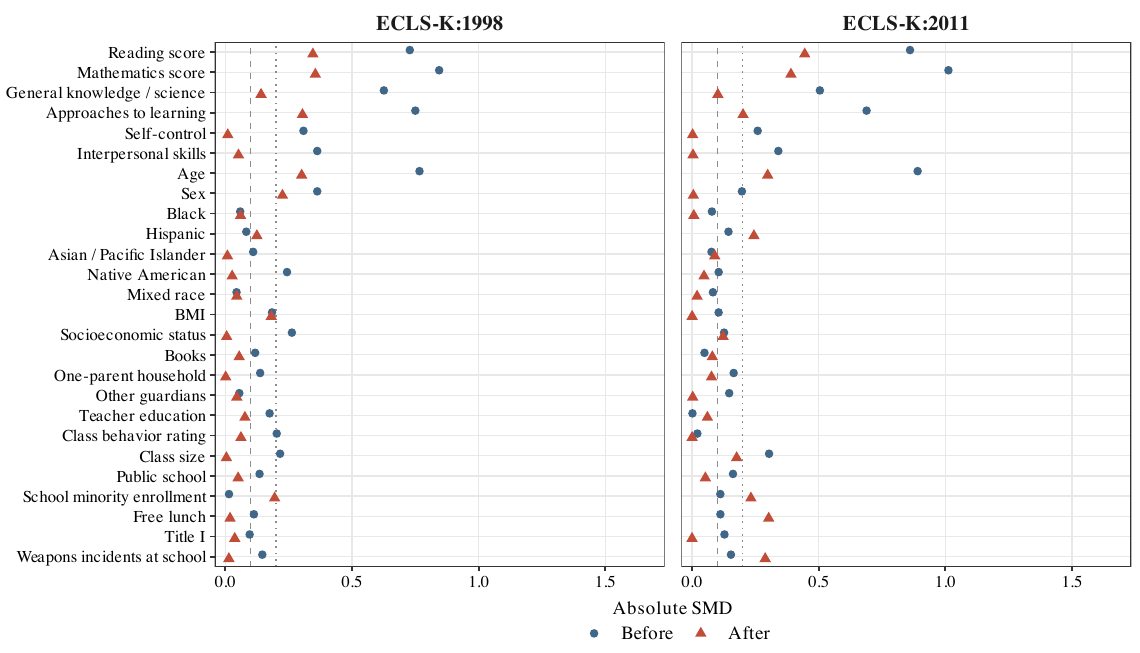}
	\caption{Absolute covariate SMDs before and after matching at time point 1. Dashed and dotted lines indicate 0.10 and 0.20. General knowledge applies to ECLS-K:1998 and science to ECLS-K:2011. }
	\label{fig:tp1}
\end{figure}

\begin{figure}[!htbp]
	\centering
	\includegraphics[width=.96\textwidth,height=.69\textheight,keepaspectratio]{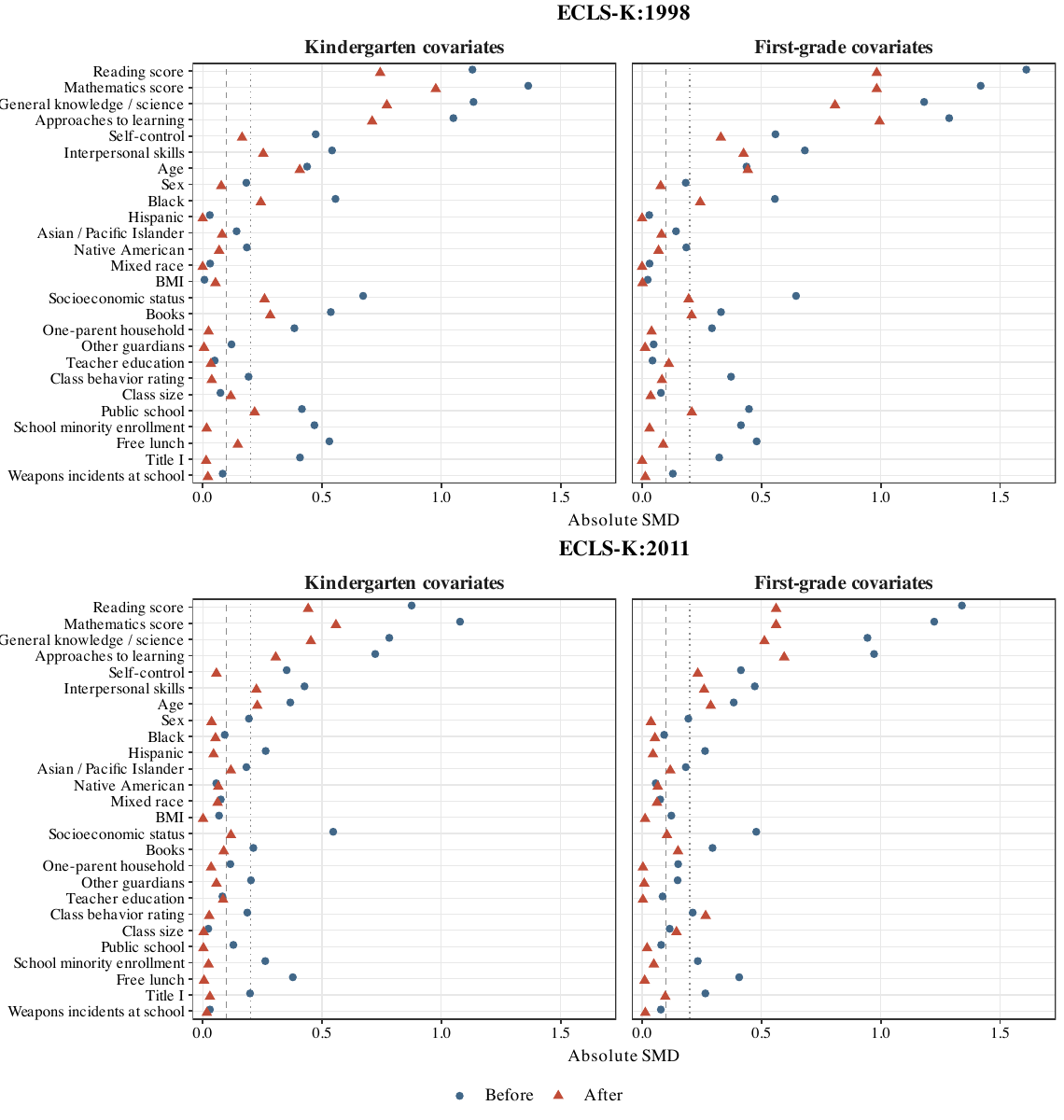}
	\caption{Absolute SMDs at time point 2 among children with no kindergarten retention. Each cohort displays kindergarten and first-grade covariates in the same order. Colors, markers, and reference lines are as in Figure~\ref{fig:tp1}. Denominators are pooled standard deviations from the corresponding eligible analytic-cohort groups.}
	\label{fig:tp2}
\end{figure}

Figure~\ref{fig:tp1} displays covariate balance at the first time point. Corresponding second-time-point diagnostics appear in Figure~\ref{fig:tp2}. These comparisons retain the pooled standard deviation from the eligible analytic cohort as the standardizing denominator.

\begin{figure}[H]
	\centering
	\includegraphics[width=\textwidth,height=.69\textheight,keepaspectratio]{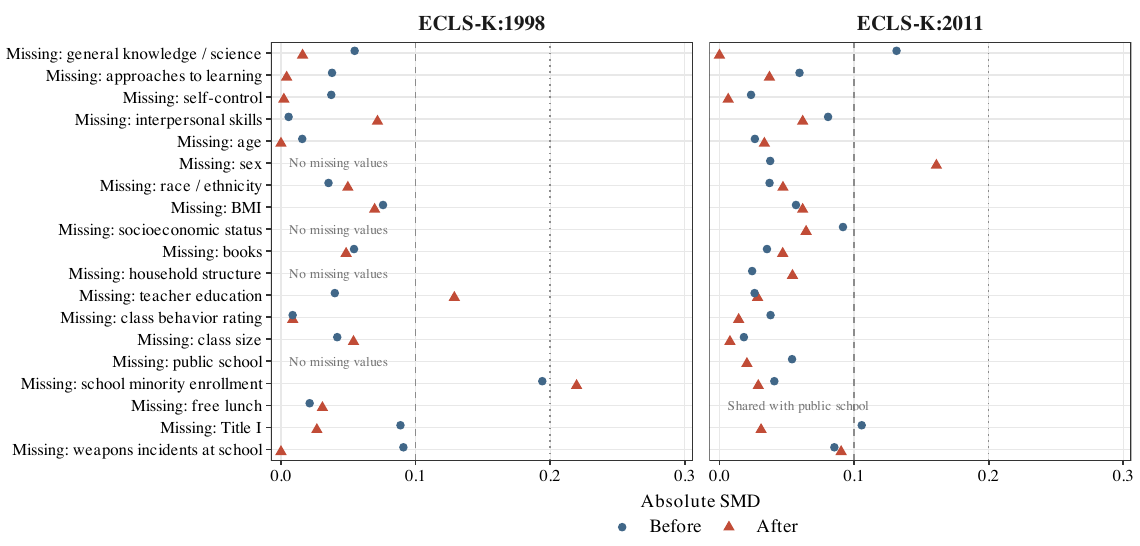}
	\caption{Absolute SMDs of missingness indicators before and after matching at time point 1. Dashed and dotted lines indicate 0.10 and 0.20. Indicators with no missing values in a cohort are labeled as such. In ECLS-K:2011, free lunch is missing exactly when public school is missing, and its indicator is omitted.}
	\label{fig:missing_balance_tp1}
\end{figure}

\begin{figure}[H]
	\centering
	\includegraphics[width=\textwidth,height=.69\textheight,keepaspectratio]{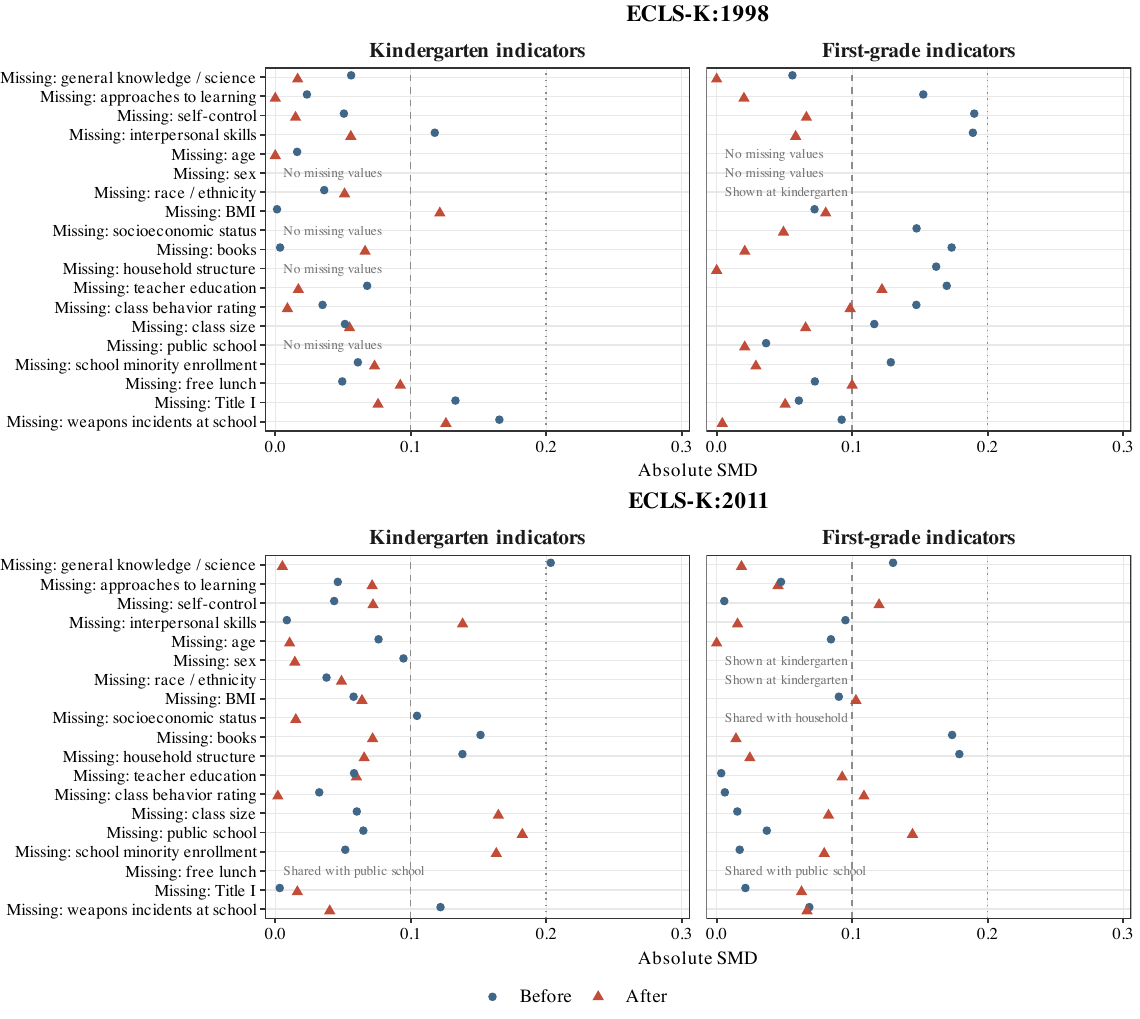}
	\caption{Absolute SMDs of missingness indicators at time point 2 among children with no kindergarten retention. Each cohort displays kindergarten and first-grade indicators in the same order. Colors, markers, and reference lines are as in Figure~\ref{fig:missing_balance_tp1}. First-grade indicators identical to the kindergarten ones are shown at kindergarten only, and indicators whose missingness coincides with that of another variable are labeled as shared. Denominators are pooled standard deviations from the corresponding eligible analytic-cohort groups.}
	\label{fig:missing_balance_tp2}
\end{figure}

Indicators of missingness for the imputed covariates were included among the balanced features. Figures~\ref{fig:missing_balance_tp1} and \ref{fig:missing_balance_tp2} report their absolute standardized mean differences before and after matching, in the same layout as Figures~\ref{fig:tp1} and \ref{fig:tp2}. Most values are below 0.10 after matching. The largest absolute SMD for a missingness indicator was 0.22, for school minority enrollment at the first time point in ECLS-K:1998.

\subsection{Support for additional retention rules}\label{app:application_support_details}
Requiring low scores in both subjects assigns retention less often than the rules that states actually use. For example, the test-based promotion policies previously used in Chicago and New York City required students to meet standards in both reading and mathematics, so a low score in either subject could lead to retention, and Florida's third-grade policy conditions primarily on reading.

Reading-only rules assign retention when reading is at or below its indicated percentile; the either-subject rule assigns retention when either reading or mathematics is at or below its 10th-percentile cutoff. Table~\ref{tab:diag} reports their support in the matched samples and strata used for the five primary regimes, with the same cohort-specific cutoffs.
\begin{table}[!htbp]
	\centering\fontsize{9.5}{12}\selectfont\setlength{\tabcolsep}{4pt}
	\caption{Retention assigned by each rule and follower support under the matched design. Time-point-1 and complete-follower percentages use all 2,400 matched students. Time-point-2 percentages are among children who were not retained in kindergarten and who followed the rule at time point 1; this denominator is shown as TP2 eligible $n$. Minimum cell $n$ is the smallest complete-follower count across the nine path-stratum cells. Percentages are unweighted.}
	\label{tab:diag}
	\begin{tabular}{lrrrrrrr}
		\toprule
		& \multicolumn{2}{c}{Time point 1 (\%)} & \multicolumn{2}{c}{Time point 2 (\%)} & Complete & TP2 & Minimum\\
		Rule & Assigned & Followers & Assigned & Followers & followers, $n$ (\%) & eligible $n$ & cell $n$\\
		\midrule
		\multicolumn{8}{l}{\textbf{ECLS-K:1998}}\\
		Both 10\% & 9.2 & 87.0 & 4.7 & 92.7 & 1936 (80.7) & 2073 & 4\\
		Both 20\% & 18.2 & 79.0 & 10.2 & 87.2 & 1657 (69.0) & 1870 & 2\\
		Reading 10\% & 15.0 & 81.8 & 7.2 & 90.4 & 1778 (74.1) & 1942 & 5\\
		Reading 20\% & 24.8 & 73.8 & 15.6 & 82.6 & 1472 (61.3) & 1729 & 3\\
		Either 10\% & 20.5 & 77.1 & 11.1 & 87.2 & 1618 (67.4) & 1819 & 6\\
		\midrule
		\multicolumn{8}{l}{\textbf{ECLS-K:2011}}\\
		Both 10\% & 12.1 & 85.1 & 7.4 & 88.9 & 1819 (75.8) & 2016 & 4\\
		Both 20\% & 22.8 & 75.6 & 11.8 & 84.2 & 1533 (63.9) & 1773 & 2\\
		Reading 10\% & 17.3 & 80.9 & 8.9 & 87.4 & 1702 (70.9) & 1903 & 4\\
		Reading 20\% & 28.7 & 70.7 & 13.1 & 84.0 & 1434 (59.8) & 1644 & 0\\
		Either 10\% & 22.4 & 75.8 & 9.0 & 87.3 & 1592 (66.3) & 1781 & 3\\
		\bottomrule
	\end{tabular}
\end{table}
The reading-only and either-subject rules had fewer complete followers than the corresponding both-subjects rules. For example, the reading-only 20\% rule had 1,472 complete followers in ECLS-K:1998 and 1,434 in ECLS-K:2011. Minimum path-stratum counts for these rules ranged from zero to six. In ECLS-K:2011, the reading-only 20\% rule had no later-retention followers in stratum 3, so the required within-cell variance cannot be estimated for that cell. Table~\ref{tab:diagcells} provides the counts for each path and stratum.

\begin{table}[!htbp]
	\centering
	\caption{Complete followers by observed path and stratum for the reading-only and either-subject rules. $(1,\mathrm{stop})$: kindergarten retention and no further active decision; $(0,1)$: no kindergarten retention followed by later retention; $(0,0)$: no retention at either time point. Every entry counts followers of the complete regime. Stratum labels are specific to each cohort.}
	\label{tab:diagcells}
	\resizebox*{0.8\textwidth}{!}{
	\begin{tabular}{llrrrr}
		\hline
		Rule & Observed path & Stratum 1 & Stratum 2 & Stratum 3 & Total\\
		\hline
		\multicolumn{6}{l}{\textbf{ECLS-K:1998}}\\
		Reading 10\% & $(1,\mathrm{stop})$ & 8 & 5 & 9 & 22\\
		& $(0,1)$ & 7 & 7 & 6 & 20\\
		& $(0,0)$ & 614 & 562 & 560 & 1736\\
		\addlinespace[2pt]
		Reading 20\% & $(1,\mathrm{stop})$ & 10 & 12 & 21 & 43\\
		& $(0,1)$ & 10 & 7 & 3 & 20\\
		& $(0,0)$ & 484 & 468 & 457 & 1409\\
		\addlinespace[2pt]
		Either 10\% & $(1,\mathrm{stop})$ & 11 & 6 & 14 & 31\\
		& $(0,1)$ & 8 & 6 & 6 & 20\\
		& $(0,0)$ & 547 & 516 & 504 & 1567\\
		\hline
		\multicolumn{6}{l}{\textbf{ECLS-K:2011}}\\
		Reading 10\% & $(1,\mathrm{stop})$ & 21 & 5 & 12 & 38\\
		& $(0,1)$ & 6 & 4 & 4 & 14\\
		& $(0,0)$ & 617 & 498 & 535 & 1650\\
		\addlinespace[2pt]
		Reading 20\% & $(1,\mathrm{stop})$ & 24 & 9 & 20 & 53\\
		& $(0,1)$ & 11 & 6 & 0 & 17\\
		& $(0,0)$ & 513 & 433 & 418 & 1364\\
		\addlinespace[2pt]
		Either 10\% & $(1,\mathrm{stop})$ & 21 & 5 & 12 & 38\\
		& $(0,1)$ & 3 & 3 & 4 & 10\\
		& $(0,0)$ & 577 & 481 & 486 & 1544\\
		\hline
	\end{tabular}}
\end{table}

\FloatBarrier
\subsection{Augmented estimator: working models and bootstrap}\label{app:application_augmentation}
For augmentation, we fitted sequential ridge outcome regressions separately for reading and mathematics using the eligible children outside the matched sample, 5,852 in ECLS-K:1998 and 6,607 in ECLS-K:2011. Each regression used the covariate, missingness, and regime-related terms available at its time point in the matching and stratification design. The second regression predicted the fifth-grade score from the history through first grade and both observed retention indicators. For each regime, the first regression used the second regression's prediction under that regime as its response and included kindergarten history and observed kindergarten retention as predictors. We selected the ridge penalties by five-fold cross-validation within the training sample. We then evaluated the fitted regressions under each regime for the 2,400 matched children in each cohort and combined their predictions with the reference-weighted outcome corrections.

Because substantial imbalance remained after matching, we also obtained augmented mean and contrast intervals from 1,000 bootstrap resamples per cohort. Training children were resampled individually, and matched children were resampled within stratum-by-observed-path cells, independently of the training sample. Both ridge models were refitted with renewed tuning, holding the design, strata, cutoffs, and preprocessing fixed. Bootstrap intervals used the original estimates and bootstrap standard errors, with paired resamples and Bonferroni correction for seven contrasts within each cohort and outcome.

\subsection{Results for math scores}\label{app:application_math}
Tables~\ref{tab:estimates_math} and \ref{tab:contrasts_math} report the regime means and contrasts for mathematics.
\begin{table}[!t]
	\caption{Regime support and outcome estimates with marginal 95\% confidence intervals for mathematics. Followers denotes complete-regime followers; Min. cell is the smallest applicable path-stratum follower count. The augmented point estimates are identical under analytic and bootstrap inference. Score scales differ across cohorts.}
	\label{tab:estimates_math}
	\resizebox*{\textwidth}{!}{
	\begin{tabular}{lrrccc}
		\hline
		& & & H\'ajek & \multicolumn{2}{c}{Augmented}\\
		\cline{5-6}
		Regime & Followers & Min. cell & Analytic & Analytic & Bootstrap\\
		\hline
		\multicolumn{6}{l}{\textbf{ECLS-K:1998, mathematics}}\\
		$g_1$ & 2166 & 678 & $125.85\,[125.53, 126.17]$ & $124.78\,[124.58, 124.99]$ & $124.78\,[123.78, 125.79]$\\
		$g_2$ & 1936 & 4 & $119.53\,[116.31, 122.75]$ & $125.56\,[123.95, 127.17]$ & $125.56\,[123.68, 127.43]$\\
		$g_3$ & 1657 & 2 & $120.34\,[117.07, 123.60]$ & $124.59\,[123.03, 126.15]$ & $124.59\,[122.75, 126.43]$\\
		$g_4$ & 1988 & 4 & $124.34\,[122.22, 126.45]$ & $124.79\,[123.89, 125.68]$ & $124.79\,[123.45, 126.12]$\\
		$g_5$ & 2067 & 9 & $119.31\,[116.36, 122.26]$ & $125.66\,[124.08, 127.25]$ & $125.66\,[123.84, 127.49]$\\
		\hline
		\multicolumn{6}{l}{\textbf{ECLS-K:2011, mathematics}}\\
		$g_1$ & 2166 & 584 & $119.93\,[119.67, 120.18]$ & $119.47\,[119.31, 119.62]$ & $119.47\,[118.66, 120.27]$\\
		$g_2$ & 1819 & 4 & $115.62\,[112.94, 118.29]$ & $118.94\,[117.17, 120.70]$ & $118.94\,[117.11, 120.76]$\\
		$g_3$ & 1533 & 2 & $115.89\,[112.99, 118.78]$ & $118.08\,[115.97, 120.19]$ & $118.08\,[115.94, 120.22]$\\
		$g_4$ & 1937 & 5 & $116.20\,[113.78, 118.63]$ & $118.05\,[116.60, 119.50]$ & $118.05\,[116.49, 119.62]$\\
		$g_5$ & 1945 & 5 & $118.97\,[117.14, 120.80]$ & $120.19\,[119.16, 121.23]$ & $120.19\,[118.78, 121.60]$\\
		\hline\end{tabular}}
	\end{table}

\begin{table}[!t]
	\centering
	\caption{Regime contrasts with multiplicity-adjusted 95\% confidence intervals for mathematics. Each entry gives the estimated mean under the first regime minus that under the second.}
	\label{tab:contrasts_math}
	\resizebox*{0.8\textwidth}{!}{
	\begin{tabular}{lccc}
		\hline
		& H\'ajek & \multicolumn{2}{c}{Augmented}\\
		\cline{3-4}
		Contrast & Analytic & Analytic & Bootstrap\\
		\hline
		\multicolumn{4}{l}{\textbf{ECLS-K:1998, mathematics}}\\
		$g_2-g_1$ & $-6.32\,[-10.97, -1.67]$ & $0.77\,[-1.61, 3.16]$ & $0.77\,[-1.51, 3.06]$\\
		$g_3-g_1$ & $-5.51\,[-10.22, -0.81]$ & $-0.19\,[-2.52, 2.13]$ & $-0.19\,[-2.53, 2.14]$\\
		$g_4-g_1$ & $-1.51\,[-4.71, 1.68]$ & $0.00\,[-1.44, 1.45]$ & $0.00\,[-1.30, 1.30]$\\
		$g_5-g_1$ & $-6.54\,[-10.84, -2.24]$ & $0.88\,[-1.47, 3.23]$ & $0.88\,[-1.32, 3.08]$\\
		$g_2-g_4$ & $-4.81\,[-11.81, 2.20]$ & $0.77\,[-2.52, 4.06]$ & $0.77\,[-1.18, 2.72]$\\
		$g_2-g_5$ & $0.22\,[-7.89, 8.33]$ & $-0.11\,[-4.30, 4.09]$ & $-0.11\,[-1.63, 1.42]$\\
		$g_4-g_5$ & $5.03\,[-1.63, 11.69]$ & $-0.88\,[-4.14, 2.38]$ & $-0.88\,[-3.37, 1.62]$\\
		\hline
		\multicolumn{4}{l}{\textbf{ECLS-K:2011, mathematics}}\\
		$g_2-g_1$ & $-4.31\,[-8.17, -0.46]$ & $-0.53\,[-3.05, 1.99]$ & $-0.53\,[-2.94, 1.88]$\\
		$g_3-g_1$ & $-4.04\,[-8.18, 0.10]$ & $-1.39\,[-4.36, 1.59]$ & $-1.39\,[-4.25, 1.48]$\\
		$g_4-g_1$ & $-3.73\,[-7.25, -0.20]$ & $-1.42\,[-3.52, 0.69]$ & $-1.42\,[-3.32, 0.49]$\\
		$g_5-g_1$ & $-0.96\,[-3.70, 1.78]$ & $0.72\,[-0.84, 2.29]$ & $0.72\,[-1.07, 2.52]$\\
		$g_2-g_4$ & $-0.59\,[-7.29, 6.12]$ & $0.89\,[-3.33, 5.11]$ & $0.89\,[-0.69, 2.46]$\\
		$g_2-g_5$ & $-3.35\,[-9.28, 2.57]$ & $-1.25\,[-4.93, 2.42]$ & $-1.25\,[-3.15, 0.64]$\\
		$g_4-g_5$ & $-2.77\,[-8.36, 2.82]$ & $-2.14\,[-5.40, 1.12]$ & $-2.14\,[-4.76, 0.48]$\\
		\hline\end{tabular}}\end{table}
	
\FloatBarrier
\subsection{Model-based estimators in the grade-retention application}
\label{app:additional_estimators}

We applied IPW, g-computation, LTMLE, and SDR to the full analytic cohorts of 8,252 and 9,007 children. Each fitted model used the time-specific basis from matching and stratification, including covariates, missingness indicators, and regime-related terms. G-computation, LTMLE, and SDR used unpenalized sequential linear outcome regressions with redundant columns removed explicitly. These regressions included the observed retention indicators through the relevant time point.

IPW, LTMLE, and SDR used ridge logistic treatment models, with penalties selected by five-fold cross-validation within the data used for each fit, using binomial deviance. IPW used a single fit to the full cohort, whereas LTMLE and SDR used five-fold cross-fitting with the same folds. We used ridge penalties because the unpenalized second-time-point treatment models gave fitted probabilities of numerically 0 or 1 in both cohorts and some cross-fitting folds did not converge. The second treatment model included only children without kindergarten retention. IPW used normalized complete-path weights. LTMLE applied logistic targeting on the rescaled outcome, and SDR used sequential residual corrections.

We used joint stacked-sandwich covariances for g-computation and IPW. The latter included ridge penalties in the estimating equations and derivatives, treating selected penalties as fixed. LTMLE and SDR used cross-fitted influence-function covariances. Contrasts accounted for covariance between regime estimates, with Bonferroni correction for seven comparisons within each cohort, outcome, and estimator.

In Table~\ref{tab:addl_estimates}, g-computation placed the five regime means within 1.30 points of one another for each cohort and outcome. Always no retention gave its highest estimate in all four comparisons. Ten of fourteen g-computation contrast intervals in each cohort excluded zero after adjustment in Table~\ref{tab:addl_contrasts}. The two-time-point 20\% rule gave the largest estimated decreases from the benchmark, at 1.29 and 0.72 points for reading and mathematics in ECLS-K:1998 and 0.79 and 0.67 points in ECLS-K:2011.

IPW also gave its highest estimates under always no retention. The two-time-point 20\% rule had lower estimates than the benchmark after correction for both outcomes in 1998 and for reading in 2011. Its remaining adjusted contrasts included zero. LTMLE and SDR yielded regime means on the observed score scales, with standard errors ranging from 0.20 to 1.77 points across both cohorts and outcomes. All of their adjusted contrast intervals included zero.

\begin{table}[!htbp]
	\centering
	\caption{Regime means from IPW, g-computation, LTMLE, and SDR in the full analytic cohorts, with marginal 95\% confidence intervals. Regimes are defined in Section~\ref{sec:application_design}.}
	\label{tab:addl_estimates}
	\resizebox*{0.8\textwidth}{!}{
	\begin{tabular}{llrr}
		\hline
		Method & Regime & Reading & Mathematics\\
		\hline
		\multicolumn{4}{l}{\textbf{ECLS-K:1998}}\\
		IPW & $g_1$ & $154.07\,[153.36, 154.78]$ & $126.43\,[125.74, 127.11]$\\
		& $g_2$ & $151.47\,[149.48, 153.47]$ & $124.03\,[121.98, 126.09]$\\
		& $g_3$ & $150.24\,[147.68, 152.81]$ & $122.64\,[119.88, 125.41]$\\
		& $g_4$ & $152.19\,[150.34, 154.03]$ & $124.93\,[123.43, 126.43]$\\
		& $g_5$ & $153.05\,[151.83, 154.27]$ & $125.46\,[123.74, 127.17]$\\
		\addlinespace[4pt]
		G-computation & $g_1$ & $154.14\,[153.59, 154.68]$ & $126.58\,[126.05, 127.10]$\\
		& $g_2$ & $153.54\,[152.99, 154.10]$ & $126.24\,[125.72, 126.77]$\\
		& $g_3$ & $152.84\,[152.21, 153.48]$ & $125.86\,[125.26, 126.45]$\\
		& $g_4$ & $153.79\,[153.24, 154.35]$ & $126.39\,[125.87, 126.92]$\\
		& $g_5$ & $153.83\,[153.29, 154.37]$ & $126.39\,[125.87, 126.91]$\\
		\addlinespace[4pt]
		LTMLE & $g_1$ & $154.07\,[153.49, 154.66]$ & $126.50\,[125.97, 127.04]$\\
		& $g_2$ & $153.54\,[150.15, 156.92]$ & $126.13\,[124.14, 128.12]$\\
		& $g_3$ & $152.70\,[149.25, 156.16]$ & $125.47\,[123.38, 127.56]$\\
		& $g_4$ & $153.44\,[152.66, 154.22]$ & $126.12\,[125.44, 126.81]$\\
		& $g_5$ & $154.03\,[150.70, 157.37]$ & $126.49\,[124.54, 128.43]$\\
		\addlinespace[4pt]
		SDR & $g_1$ & $153.89\,[153.30, 154.48]$ & $126.39\,[125.86, 126.93]$\\
		& $g_2$ & $155.24\,[151.82, 158.66]$ & $127.22\,[125.22, 129.22]$\\
		& $g_3$ & $154.04\,[150.57, 157.50]$ & $126.20\,[124.10, 128.31]$\\
		& $g_4$ & $153.37\,[152.61, 154.14]$ & $126.10\,[125.41, 126.79]$\\
		& $g_5$ & $155.75\,[152.36, 159.13]$ & $127.58\,[125.63, 129.53]$\\
		\hline
		\multicolumn{4}{l}{\textbf{ECLS-K:2011}}\\
		IPW & $g_1$ & $137.17\,[136.67, 137.67]$ & $120.73\,[120.21, 121.25]$\\
		& $g_2$ & $135.64\,[134.31, 136.96]$ & $119.04\,[117.31, 120.77]$\\
		& $g_3$ & $134.93\,[133.51, 136.36]$ & $118.81\,[117.01, 120.61]$\\
		& $g_4$ & $135.87\,[134.54, 137.20]$ & $119.38\,[117.66, 121.09]$\\
		& $g_5$ & $136.82\,[136.24, 137.40]$ & $120.32\,[119.65, 120.98]$\\
		\addlinespace[4pt]
		G-computation & $g_1$ & $137.28\,[136.97, 137.60]$ & $120.83\,[120.48, 121.19]$\\
		& $g_2$ & $136.92\,[136.59, 137.24]$ & $120.53\,[120.16, 120.89]$\\
		& $g_3$ & $136.49\,[136.11, 136.86]$ & $120.16\,[119.74, 120.58]$\\
		& $g_4$ & $136.96\,[136.63, 137.29]$ & $120.54\,[120.17, 120.90]$\\
		& $g_5$ & $137.23\,[136.92, 137.54]$ & $120.82\,[120.47, 121.18]$\\
		\addlinespace[4pt]
		LTMLE & $g_1$ & $137.22\,[136.83, 137.60]$ & $120.75\,[120.22, 121.29]$\\
		& $g_2$ & $137.08\,[136.17, 137.98]$ & $120.62\,[119.94, 121.29]$\\
		& $g_3$ & $136.65\,[135.51, 137.80]$ & $120.59\,[119.60, 121.57]$\\
		& $g_4$ & $137.01\,[136.14, 137.88]$ & $120.63\,[119.89, 121.37]$\\
		& $g_5$ & $137.33\,[136.90, 137.76]$ & $120.82\,[120.39, 121.24]$\\
		\addlinespace[4pt]
		SDR & $g_1$ & $137.12\,[136.73, 137.51]$ & $120.54\,[120.00, 121.08]$\\
		& $g_2$ & $137.24\,[136.37, 138.11]$ & $120.52\,[119.91, 121.12]$\\
		& $g_3$ & $136.98\,[135.87, 138.09]$ & $120.71\,[119.74, 121.69]$\\
		& $g_4$ & $137.23\,[136.33, 138.13]$ & $120.52\,[119.85, 121.19]$\\
		& $g_5$ & $137.35\,[136.92, 137.78]$ & $120.88\,[120.46, 121.31]$\\
		\hline
	\end{tabular}}
\end{table}
\clearpage

\begin{table}[p]
	\centering
	\caption{Regime contrasts from IPW, g-computation, LTMLE, and SDR with Bonferroni-adjusted 95\% confidence intervals. Each entry gives the estimated mean under the first regime minus that under the second.}
	\label{tab:addl_contrasts}
	\resizebox*{0.6\textwidth}{!}{
	\begin{tabular}{llrr}
		\hline
		Method & Contrast & Reading & Mathematics\\
		\hline
		\multicolumn{4}{l}{\textbf{ECLS-K:1998}}\\
		IPW & $g_2-g_1$ & $-2.60\,[-5.22, 0.02]$ & $-2.40\,[-5.10, 0.31]$\\
		& $g_3-g_1$ & $-3.83\,[-7.28, -0.38]$ & $-3.78\,[-7.51, -0.06]$\\
		& $g_4-g_1$ & $-1.89\,[-4.30, 0.53]$ & $-1.50\,[-3.45, 0.45]$\\
		& $g_5-g_1$ & $-1.02\,[-2.55, 0.51]$ & $-0.97\,[-3.21, 1.27]$\\
		& $g_2-g_4$ & $-0.71\,[-2.01, 0.58]$ & $-0.90\,[-2.90, 1.11]$\\
		& $g_2-g_5$ & $-1.58\,[-3.88, 0.73]$ & $-1.42\,[-3.25, 0.40]$\\
		& $g_4-g_5$ & $-0.86\,[-3.67, 1.95]$ & $-0.52\,[-3.44, 2.39]$\\
		\addlinespace[4pt]
		G-computation & $g_2-g_1$ & $-0.59\,[-0.84, -0.35]$ & $-0.33\,[-0.56, -0.11]$\\
		& $g_3-g_1$ & $-1.29\,[-1.84, -0.74]$ & $-0.72\,[-1.23, -0.20]$\\
		& $g_4-g_1$ & $-0.34\,[-0.55, -0.14]$ & $-0.18\,[-0.38, 0.01]$\\
		& $g_5-g_1$ & $-0.31\,[-0.45, -0.16]$ & $-0.18\,[-0.31, -0.06]$\\
		& $g_2-g_4$ & $-0.25\,[-0.37, -0.13]$ & $-0.15\,[-0.25, -0.05]$\\
		& $g_2-g_5$ & $-0.29\,[-0.49, -0.08]$ & $-0.15\,[-0.34, 0.04]$\\
		& $g_4-g_5$ & $-0.04\,[-0.27, 0.20]$ & $0.00\,[-0.22, 0.22]$\\
		\addlinespace[4pt]
		LTMLE & $g_2-g_1$ & $-0.54\,[-5.16, 4.09]$ & $-0.38\,[-3.04, 2.29]$\\
		& $g_3-g_1$ & $-1.37\,[-6.09, 3.35]$ & $-1.04\,[-3.86, 1.78]$\\
		& $g_4-g_1$ & $-0.63\,[-1.46, 0.19]$ & $-0.38\,[-1.02, 0.26]$\\
		& $g_5-g_1$ & $-0.04\,[-4.60, 4.52]$ & $-0.02\,[-2.62, 2.58]$\\
		& $g_2-g_4$ & $0.10\,[-4.46, 4.65]$ & $0.00\,[-2.59, 2.60]$\\
		& $g_2-g_5$ & $-0.50\,[-1.25, 0.25]$ & $-0.36\,[-1.00, 0.28]$\\
		& $g_4-g_5$ & $-0.59\,[-5.20, 4.02]$ & $-0.36\,[-3.03, 2.31]$\\
		\addlinespace[4pt]
		SDR & $g_2-g_1$ & $1.35\,[-3.34, 6.03]$ & $0.83\,[-1.85, 3.51]$\\
		& $g_3-g_1$ & $0.14\,[-4.59, 4.88]$ & $-0.19\,[-3.02, 2.65]$\\
		& $g_4-g_1$ & $-0.52\,[-1.31, 0.27]$ & $-0.29\,[-0.94, 0.35]$\\
		& $g_5-g_1$ & $1.85\,[-2.78, 6.49]$ & $1.19\,[-1.43, 3.81]$\\
		& $g_2-g_4$ & $1.86\,[-2.76, 6.49]$ & $1.12\,[-1.49, 3.73]$\\
		& $g_2-g_5$ & $-0.51\,[-1.26, 0.24]$ & $-0.36\,[-0.99, 0.27]$\\
		& $g_4-g_5$ & $-2.37\,[-7.05, 2.31]$ & $-1.48\,[-4.17, 1.20]$\\
		\hline
		\multicolumn{4}{l}{\textbf{ECLS-K:2011}}\\
		IPW & $g_2-g_1$ & $-1.53\,[-3.36, 0.29]$ & $-1.69\,[-4.04, 0.65]$\\
		& $g_3-g_1$ & $-2.24\,[-4.21, -0.27]$ & $-1.92\,[-4.37, 0.53]$\\
		& $g_4-g_1$ & $-1.30\,[-3.00, 0.40]$ & $-1.35\,[-3.61, 0.90]$\\
		& $g_5-g_1$ & $-0.35\,[-1.18, 0.48]$ & $-0.41\,[-1.31, 0.48]$\\
		& $g_2-g_4$ & $-0.23\,[-0.92, 0.45]$ & $-0.34\,[-1.09, 0.41]$\\
		& $g_2-g_5$ & $-1.18\,[-2.88, 0.51]$ & $-1.28\,[-3.51, 0.95]$\\
		& $g_4-g_5$ & $-0.95\,[-2.81, 0.91]$ & $-0.94\,[-3.34, 1.46]$\\
		\addlinespace[4pt]
		G-computation & $g_2-g_1$ & $-0.37\,[-0.53, -0.20]$ & $-0.31\,[-0.48, -0.13]$\\
		& $g_3-g_1$ & $-0.79\,[-1.14, -0.45]$ & $-0.67\,[-1.04, -0.31]$\\
		& $g_4-g_1$ & $-0.32\,[-0.46, -0.18]$ & $-0.30\,[-0.45, -0.15]$\\
		& $g_5-g_1$ & $-0.05\,[-0.15, 0.04]$ & $-0.01\,[-0.11, 0.09]$\\
		& $g_2-g_4$ & $-0.04\,[-0.12, 0.03]$ & $-0.01\,[-0.09, 0.07]$\\
		& $g_2-g_5$ & $-0.31\,[-0.45, -0.18]$ & $-0.29\,[-0.44, -0.15]$\\
		& $g_4-g_5$ & $-0.27\,[-0.43, -0.11]$ & $-0.29\,[-0.46, -0.11]$\\
		\addlinespace[4pt]
		LTMLE & $g_2-g_1$ & $-0.14\,[-1.37, 1.09]$ & $-0.14\,[-1.12, 0.85]$\\
		& $g_3-g_1$ & $-0.56\,[-2.14, 1.01]$ & $-0.17\,[-1.58, 1.25]$\\
		& $g_4-g_1$ & $-0.21\,[-1.30, 0.89]$ & $-0.12\,[-0.90, 0.66]$\\
		& $g_5-g_1$ & $0.11\,[-0.43, 0.66]$ & $0.06\,[-0.60, 0.73]$\\
		& $g_2-g_4$ & $0.07\,[-0.43, 0.56]$ & $-0.01\,[-0.61, 0.59]$\\
		& $g_2-g_5$ & $-0.25\,[-1.38, 0.88]$ & $-0.20\,[-0.99, 0.59]$\\
		& $g_4-g_5$ & $-0.32\,[-1.53, 0.89]$ & $-0.19\,[-1.17, 0.80]$\\
		\addlinespace[4pt]
		SDR & $g_2-g_1$ & $0.12\,[-1.06, 1.31]$ & $-0.02\,[-0.91, 0.87]$\\
		& $g_3-g_1$ & $-0.14\,[-1.67, 1.38]$ & $0.17\,[-1.22, 1.57]$\\
		& $g_4-g_1$ & $0.11\,[-1.03, 1.25]$ & $-0.02\,[-0.65, 0.62]$\\
		& $g_5-g_1$ & $0.23\,[-0.31, 0.77]$ & $0.34\,[-0.32, 1.01]$\\
		& $g_2-g_4$ & $0.01\,[-0.52, 0.53]$ & $0.00\,[-0.68, 0.67]$\\
		& $g_2-g_5$ & $-0.11\,[-1.19, 0.97]$ & $-0.37\,[-1.03, 0.30]$\\
		& $g_4-g_5$ & $-0.12\,[-1.37, 1.13]$ & $-0.36\,[-1.24, 0.52]$\\
		\hline
	\end{tabular}}
\end{table}

	\FloatBarrier
	\section{Technical Details and Proofs}
		Since $K$ and the 
	matching ratios are fixed, we have 
	$$\varepsilon=\min_{1\le k\le K}\min\{q_k,1-q_k\} \in(0,1/2].$$
	Therefore, the reference probabilities $q_k$ and $1-q_k$ are uniformly bounded away from zero, and
	$$
	0
	\le
	W_i^{\mathrm{ref}}(g)
	\le
	\varepsilon^{-K}
	$$
	for every $i$ and $g\in\cG$.
	
	\subsection{Proofs for Proposition~\ref{prop:target_error_decomposition},
		Lemma~\ref{lem:design_component_bounds}, and
		Theorem~\ref{thm:overall_bias_consistency}}
	\label{app:proof_overall_bias_consistency}

	\begin{proof}[Proof of Proposition~\ref{prop:target_error_decomposition}]
		Fix $g\in\cG$, and recall the empirical average $\mathbb P_{\mathcal M}$ over the common
		matched sample, backward outcome functions, cumulative
		reference weights, sequential residuals, and functions $\zeta_{g,k}$
		defined in Section~\ref{sec:bias_consistency}. Positivity ensures that the
		conditioning events have positive probability on regime-compatible histories. The recursion for $m_{g,k}$ is defined on histories compatible with $g$ through decision point $k-1$, where regime-specific positivity applies. We assume its conditional expectations are finite and use arbitrary finite extensions off this support. Terms multiplied by a zero regime-following weight are defined as zero. Work on
		$\mathcal E_g$, so that all H\'ajek ratios in the proposition are well
		defined.
		
		For $k=1,\ldots,K$, define
		$$
		B_k^{\mathrm{ref}}(g)
		=
		\frac{
			\mathbb I\{A_k=g_k(H_k)\}
		}{
			q_k^{g_k(H_k)}
			(1-q_k)^{1-g_k(H_k)}
		}.
		$$
		By the definition of the cumulative reference weights,
		$$
		W_k^{\mathrm{ref}}(g)
		=
		W_{k-1}^{\mathrm{ref}}(g)B_k^{\mathrm{ref}}(g).
		$$
		
		We first derive an exact expansion of the matched H\'ajek estimator.
		For each $k$,
		$$
		\begin{aligned}
			&
			W_k^{\mathrm{ref}}(g)
			\{m_{g,k+1}(H_{k+1})-\mu_Q(g)\}
			-
			W_{k-1}^{\mathrm{ref}}(g)
			\{m_{g,k}(H_k)-\mu_Q(g)\}
			\\
			={}&
			W_k^{\mathrm{ref}}(g)
			\big[
			m_{g,k+1}(H_{k+1})-\mu_Q(g)
			-
			\{m_{g,k}(H_k)-\mu_Q(g)\}
			\big]
			\\
			&+
			\{W_k^{\mathrm{ref}}(g)
			-
			W_{k-1}^{\mathrm{ref}}(g)\}
			\{m_{g,k}(H_k)-\mu_Q(g)\}
			\\
			={}&
			W_k^{\mathrm{ref}}(g)
			\{m_{g,k+1}(H_{k+1})-m_{g,k}(H_k)\}+
			W_{k-1}^{\mathrm{ref}}(g)
			(B_k^{\mathrm{ref}}(g)-1)
			\{m_{g,k}(H_k)-\mu_Q(g)\}.
		\end{aligned}
		$$
		
		Because $A_k$ and $g_k(H_k)$ are binary,
		$$
		\mathbb I\{A_k=g_k(H_k)\}
		=
		g_k(H_k)A_k
		+
		\{1-g_k(H_k)\}(1-A_k).
		$$
		Hence
		$$
		B_k^{\mathrm{ref}}(g)
		=
		g_k(H_k)\frac{A_k}{q_k}
		+
		\{1-g_k(H_k)\}\frac{1-A_k}{1-q_k}.
		$$
		Subtracting one gives
		$$
		\begin{aligned}
			B_k^{\mathrm{ref}}(g)-1
			={}&
			g_k(H_k)
			\left(\frac{A_k}{q_k}-1\right)
			+
			\{1-g_k(H_k)\}
			\left(\frac{1-A_k}{1-q_k}-1\right)
			\\
			={}&
			g_k(H_k)\frac{A_k-q_k}{q_k}
			-
			\{1-g_k(H_k)\}\frac{A_k-q_k}{1-q_k}
			\\
			={}&
			(A_k-q_k)
			\left\{
			\frac{g_k(H_k)}{q_k}
			-
			\frac{1-g_k(H_k)}{1-q_k}
			\right\}.
		\end{aligned}
		$$
		Therefore,
		$$
		W_{k-1}^{\mathrm{ref}}(g)
		(B_k^{\mathrm{ref}}(g)-1)
		\{m_{g,k}(H_k)-\mu_Q(g)\}=
		(A_k-q_k)\zeta_{g,k}(H_k).
		$$
		
		Summing the preceding recursive identity over $k=1,\ldots,K$, the
		intermediate boundary terms cancel:
		$$
		\begin{aligned}
			&
			\sum_{k=1}^K
			\Big[
			W_k^{\mathrm{ref}}(g)
			\{m_{g,k+1}(H_{k+1})-\mu_Q(g)\}
			-
			W_{k-1}^{\mathrm{ref}}(g)
			\{m_{g,k}(H_k)-\mu_Q(g)\}
			\Big]
			\\
			={}&
			W_K^{\mathrm{ref}}(g)
			\{m_{g,K+1}-\mu_Q(g)\}
			-
			W_0^{\mathrm{ref}}(g)
			\{m_{g,1}(H_1)-\mu_Q(g)\}.
		\end{aligned}
		$$
		Using
		$$
		W_K^{\mathrm{ref}}(g)=W^{\mathrm{ref}}(g),
		\qquad
		m_{g,K+1}=Y,
		\qquad
		W_0^{\mathrm{ref}}(g)=1,
		$$
		and moving the initial boundary term to the right-hand side gives
		$$
		\begin{aligned}
			W^{\mathrm{ref}}(g)\{Y-\mu_Q(g)\}
			={}&
			m_{g,1}(H_1)-\mu_Q(g)
			+
			\sum_{k=1}^K
			W_k^{\mathrm{ref}}(g)
			\{m_{g,k+1}(H_{k+1})-m_{g,k}(H_k)\}
			\\
			&+
			\sum_{k=1}^K
			(A_k-q_k)\zeta_{g,k}(H_k)
			\\
			={}&
			\sum_{k=0}^K R_{g,k}
			+
			\sum_{k=1}^K
			(A_k-q_k)\zeta_{g,k}(H_k),
		\end{aligned}
		$$
		where the last line uses the definition of the sequential residuals.
		
		Taking matched-sample empirical averages and dividing by
		$\widehat d_g=\mathbb P_{\mathcal M}\{W^{\mathrm{ref}}(g)\}$, the
		left-hand side becomes
		$$
		\frac{
			\mathbb P_{\mathcal M}
			\left[
			W^{\mathrm{ref}}(g)\{Y-\mu_Q(g)\}
			\right]
		}{
			\widehat d_g
		}
		=
		\frac{
			\mathbb P_{\mathcal M}
			\{W^{\mathrm{ref}}(g)Y\}
		}{
			\mathbb P_{\mathcal M}
			\{W^{\mathrm{ref}}(g)\}
		}
		-
		\mu_Q(g)
		=
		\widehat\mu_{\mathrm{match}}(g)-\mu_Q(g),
		$$
		and the right-hand side becomes
		$\mathcal S_{\mathcal M,Q}(g)+\mathcal B_{\mathcal M,Q}(g)$. This
		proves $\widehat\mu_{\mathrm{match}}(g)-\mu_Q(g)=\mathcal B_{\mathcal M,Q}(g)+\mathcal S_{\mathcal M,Q}(g)$. Adding and subtracting
		$\widehat\mu_{\mathrm{match}}(g)$ gives
		(\ref{eq:direct_stratified_target_decomposition}).
	\end{proof}
	
	Throughout,
	$N\to\infty$, while $K$, $S$, the feature dimensions,
	and the candidate regime are fixed. The Step 1 and Step 2 programs are assumed feasible at the discrepancy caps prespecified in Section~\ref{sec:matching}, so that the constructed design satisfies every constraint in \eqref{eq:step_k_matching} and \eqref{eq:stratification_assignment}. We call this design feasibility. In addition, the
	following matched-sample regularity conditions are used for Lemma~\ref{lem:design_component_bounds} and Theorem~\ref{thm:overall_bias_consistency}.
	
	\begin{assumption}[Matched-sample regularity conditions]
		\label{ass:matched_sample_regularity}
		\begin{enumerate}
			\item For some $d_g^{\mathcal M}\ge c_d>0$,
			$$
			\widehat d_g
			=
			\mathbb P_{\mathcal M}\{W^{\mathrm{ref}}(g)\}
			\overset{p}{\longrightarrow}
			d_g^{\mathcal M}.
			$$
			\item For some $c_s>0$,
			$$
			\min_{1\le s\le S}
			\frac{n_s}{N}
			\ge c_s
			$$
			with probability tending to one, and
			$$
			\max_{1\le s\le S}
			\frac{1}{N}
			\sum_{i\in\mathcal M}
			\widehat Z_{is}
			W_i^{\mathrm{ref}}(g)Y_i^2
			=
			O_p(1).
			$$
		\end{enumerate}
	\end{assumption}
	
	\begin{lemma}[Rates for the components controlled by the design]
		\label{lem:design_component_bounds}
		Fix $g\in\cG$. Suppose that the positivity condition in
		Assumption~\ref{ass:identification_target},
		Assumption~\ref{ass:sequential_design_representation},
		Assumption~\ref{ass:matched_sample_regularity}, and design feasibility
		hold. Then we have 
		$$
		\mathcal B_{\mathcal M,Q}(g)=O_p(N^{-1}),
		\qquad
		\widehat\mu_{\mathrm{strat}}(g)-\widehat\mu_{\mathrm{match}}(g)
		=O_p(N^{-1}),
		$$
		and hence
		\begin{equation}
			\label{eq:target_error_characterization}
			\widehat\mu_{\mathrm{strat}}(g)-\mu_Q(g)
			=
			\mathcal S_{\mathcal M,Q}(g)
			+O_p(N^{-1}).
		\end{equation}
	\end{lemma}
	
	\begin{proof}[Proof of Lemma~\ref{lem:design_component_bounds}]
		\textbf{Residual design imbalance.}
		For $\ba\in\cA_{k-1}^Q$, let
		$$
		I^{(k,\ba)}
		=
		\mathbb I\{\bA_{k-1}=\ba\}.
		$$
		Since $\zeta_{g,k}(H_k)=0$ unless $W^{\mathrm{ref}}_{k-1}(g)>0$, only
		branches compatible with $g$ through decision point $k-1$ contribute,
		and each such branch observed in the matched sample is $Q$-supported.
		Hence,
		$$
		\zeta_{g,k}(H_k)
		=
		\sum_{\ba\in\cA_{k-1}^Q}
		I^{(k,\ba)}\zeta_{g,k}(H_k).
		$$
		Assumption~\ref{ass:sequential_design_representation} therefore gives
		$$
		\begin{aligned}
			&
			\mathbb P_{\mathcal M}
			\left[
			(A_k-q_k)\zeta_{g,k}(H_k)
			\right]
			\\
			={}&
			\sum_{\ba\in\cA_{k-1}^Q}
			\gamma_{k,\ba,0}^{(g)}
			\mathbb P_{\mathcal M}
			\left[
			I^{(k,\ba)}(A_k-q_k)
			\right]
			+
			\sum_{\ba\in\cA_{k-1}^Q}
			\sum_{j=1}^{p_k^{(\mathrm{bal})}}
			\gamma_{k,\ba,j}^{(g)}
			\mathbb P_{\mathcal M}
			\left[
			I^{(k,\ba)}(A_k-q_k)\bX_{k,j}
			\right].
		\end{aligned}
		$$
		
		Because the step-$K$ optimization reimposes the matching-ratio and
		covariate balance constraints for all $k\le K$, the final matched
		sample satisfies
		$$
		\sum_{i\in\mathcal M}
		I_i^{(k,\ba)}(A_{ik}-q_k)
		=
		0.
		$$
		Dividing by $N$ shows that
		$$
		\mathbb P_{\mathcal M}
		\left[
		I^{(k,\ba)}(A_k-q_k)
		\right]
		=
		0,
		$$
		so all intercept terms vanish.
		
		By the definition of the achieved within-branch balance discrepancy and  $\beta_k/\alpha_k=(1-q_k)/q_k$,
		$$
		\cD_{j}^{(k,\ba,\mathrm{bal})}
		=
		\frac{1}{q_k}
		\sum_{i\in\mathcal M}
		I_i^{(k,\ba)}
		(A_{ik}-q_k)\bx_{ik,j}.
		$$
		Thus,
		$$
		\mathbb P_{\mathcal M}
		\left[
		I^{(k,\ba)}(A_k-q_k)\bX_{k,j}
		\right]
		=
		\frac{1}{N}
		\sum_{i\in\mathcal M}
		I_i^{(k,\ba)}
		(A_{ik}-q_k)\bx_{ik,j}
		=
		\frac{
			q_k\cD_{j}^{(k,\ba,\mathrm{bal})}
		}{
			N
		}.
		$$
		The matching optimization bounds the balance discrepancies by the
		prespecified constant $C_{\mathrm{bal}}$, so
		$$
		\max_{k,\ba,j}
		|\cD_{j}^{(k,\ba,\mathrm{bal})}|
		\le
		C_{\mathrm{bal}}
		=
		O(1).
		$$
		Because the coefficients in
		Assumption~\ref{ass:sequential_design_representation} are bounded and
		the number of branches and covariates is fixed,
		$$
		\mathbb P_{\mathcal M}
		\left[
		(A_k-q_k)\zeta_{g,k}(H_k)
		\right]
		=
		O(N^{-1}),
		\qquad k=1,\ldots,K.
		$$ Since $K$ is fixed and
		$1/\widehat d_g=O_p(1)$,
		$$
		\mathcal B_{\mathcal M,Q}(g)
		=
		O_p(N^{-1}).
		$$
		
		\textbf{Stratification discrepancy.}
		Let
		$$
		e_{gs}
		=
		\cW_{gs}-n_s\widehat d_g.
		$$
		By the regime-weight balance constraint,
		$$
		|e_{gs}|
		\le
		\delta_{gs}^{\mathrm{reg}}
		\le
		C_{\mathrm{reg}},
		$$
		so $e_{gs}=O_p(1)$ uniformly over the fixed number of strata.
		
		The matched H\'ajek estimator can be written as
		$$
		\widehat\mu_{\mathrm{match}}(g)
		=
		\sum_{s=1}^S
		\frac{\cW_{gs}}{N\widehat d_g}
		\widehat\mu_s(g).
		$$
		Since
		$
		\cW_{gs}
		=
		n_s\widehat d_g+e_{gs}
		$,
		we have
		$$
		\frac{\cW_{gs}}{N\widehat d_g}
		=
		\frac{n_s}{N}
		+
		\frac{e_{gs}}{N\widehat d_g}.
		$$
		Therefore,
		$$
		\widehat\mu_{\mathrm{strat}}(g)
		-
		\widehat\mu_{\mathrm{match}}(g)
		=
		\sum_{s=1}^S
		\left\{
		\frac{n_s}{N}
		-
		\frac{\cW_{gs}}{N\widehat d_g}
		\right\}
		\widehat\mu_s(g)
		=
		-
		\frac{1}{N\widehat d_g}
		\sum_{s=1}^S
		e_{gs}\widehat\mu_s(g).
		$$
		
		It remains to establish that the stratum-specific estimators are
		stochastically bounded. Assumption~\ref{ass:matched_sample_regularity}
		implies
		$$
		\min_s\frac{n_s}{N}
		\ge c_s>0
		$$
		with probability tending to one. Moreover,
		$$
		\frac{\cW_{gs}}{N}
		=
		\frac{n_s}{N}\widehat d_g
		+
		\frac{e_{gs}}{N}.
		$$
		Because
		$
		\widehat d_g\overset p\longrightarrow d_g^{\mathcal M}\ge c_d>0
		$
		and $e_{gs}/N=o_p(1)$, we have
		$$
		\min_s\frac{\cW_{gs}}{N}
		\ge
		\frac{c_sc_d}{2}
		$$
		with probability tending to one.
		
		By weighted Cauchy-Schwarz,
		$$
		\left|
		\sum_{i\in\mathcal M}
		\widehat Z_{is}W_i^{\mathrm{ref}}(g)Y_i
		\right|^2
		\le
		\left\{
		\sum_{i\in\mathcal M}
		\widehat Z_{is}W_i^{\mathrm{ref}}(g)
		\right\}
		\left\{
		\sum_{i\in\mathcal M}
		\widehat Z_{is}W_i^{\mathrm{ref}}(g)Y_i^2
		\right\}.
		$$
		The first factor is $\cW_{gs}$. Dividing both sides by $\cW_{gs}^2$
		gives
		$$
		|\widehat\mu_s(g)|^2
		\le
		\frac{
			\sum_{i\in\mathcal M}
			\widehat Z_{is}W_i^{\mathrm{ref}}(g)Y_i^2
		}{
			\cW_{gs}
		}.
		$$
		The numerator divided by $N$ is $O_p(1)$, while
		$\cW_{gs}/N$ is bounded away from zero with probability
		tending to one. Hence
		$$
		\max_{1\le s\le S}
		|\widehat\mu_s(g)|
		=
		O_p(1).
		$$
		Because $S$ is fixed, $e_{gs}=O_p(1)$, and
		$1/\widehat d_g=O_p(1)$,
		$$
		\widehat\mu_{\mathrm{strat}}(g)
		-
		\widehat\mu_{\mathrm{match}}(g)
		=
		O_p(N^{-1}).
		$$
		
		Substituting the two bounds into
		(\ref{eq:direct_stratified_target_decomposition}) gives
		(\ref{eq:target_error_characterization}).
	\end{proof}
	
	\begin{proof}[Proof of Theorem~\ref{thm:overall_bias_consistency}]
		Under Assumption~\ref{ass:identification_target}, consistency and
		sequential exchangeability, applied by backward induction through
		$m_{g,K},\ldots,m_{g,1}$, give
		$$
		\mathbb E_QR_{g,0}
		=
		\mathbb E_Q\{m_{g,1}(H_1)-\mu_Q(g)\}
		=0.
		$$
		For $k\ge1$, however, no identification argument is needed. By the
		definition of $m_{g,k}$,
		$$
		\mathbb E_Q\!\left[
		m_{g,k+1}(H_{k+1})-m_{g,k}(H_k)
		\mid H_k,A_k=g_k(H_k)
		\right]=0,
		$$
		so iterated expectation directly gives
		$$
		\mathbb E_QR_{g,k}=0.
		$$
		Thus only the mean-zero statement for $R_{g,0}$ invokes
		Assumption~\ref{ass:identification_target}.
		Assumption~\ref{ass:selected_sample_representativeness} therefore implies
		$\max_{0\le k\le K}|\mathbb P_{\mathcal M}R_{g,k}|=o_p(1)$. Since $K$
		is fixed and $1/\widehat d_g=O_p(1)$,
		$$
		\mathcal S_{\mathcal M,Q}(g)
		=
		\frac{1}{\widehat d_g}
		\sum_{k=0}^K
		\mathbb P_{\mathcal M}R_{g,k}
		=
		o_p(1).
		$$
		The conclusion follows from (\ref{eq:target_error_characterization}),
		established in Lemma~\ref{lem:design_component_bounds}.
	\end{proof}
	
	\subsection{Approximate sequential design representation}
	\label{app:approximate_representations}
	
	Assumption~\ref{ass:sequential_design_representation} requires an exact representation.
	This appendix records the corresponding bound when the representation
	holds only up to a remainder, and shows that the exact case is the special
	case in which the remainder vanishes.
	
	\textbf{Sequential-design approximation.}
	Suppose that, in place of
	Assumption~\ref{ass:sequential_design_representation}, on the branch
	$\bA_{k-1}=\ba$,
	$$
	\zeta_{g,k}(H_k)
	=
	\gamma_{k,\ba,0}^{(g)}
	+
	\sum_{j=1}^{p_k^{(\mathrm{bal})}}
	\gamma_{k,\ba,j}^{(g)}\bX_{k,j}
	+
	r_{g,k,\ba}(H_k),
	$$
	with bounded coefficients. The intercept and linear terms are handled as in
	the proof of Lemma~\ref{lem:design_component_bounds}: the matching-ratio
	constraints eliminate the former, and the covariate balance constraints
	bound the latter by $C_{\mathrm{bal}}/N$ up to a constant. For
	the remainder, using $|A_k-q_k|\le1$,
	$$
	\left|
	\mathbb P_{\mathcal M}
	\left[
	I^{(k,\ba)}(A_k-q_k)r_{g,k,\ba}(H_k)
	\right]
	\right|
	\le
	\mathbb P_{\mathcal M}
	\left[
	I^{(k,\ba)}|r_{g,k,\ba}(H_k)|
	\right].
	$$
	Hence, 
	$$
	|\mathcal B_{\mathcal M,Q}(g)|
	\le
	\frac{1}{\widehat d_g}
	\Bigg\{
	\frac{C_gC_{\mathrm{bal}}}{N}
	+
	\sum_{k=1}^K
	\sum_{\ba\in\cA_{k-1}^{Q}}
	\mathbb P_{\mathcal M}
	\left[
	I^{(k,\ba)}
	|r_{g,k,\ba}(H_k)|
	\right]
	\Bigg\},
	$$
	where $C_g$ depends only on the bounded coefficients and the fixed numbers
	of decision points, branches, and covariates.
	
	\textbf{Consequence.}
	The exact representation corresponds to $r_{g,k,\ba}=0$.
	Under the sequential-design approximation, the matched-sample
	average of $|r_{g,k,\ba}(H_k)|$ enters the bound on
	$\mathcal B_{\mathcal M,Q}(g)$, so Theorem~\ref{thm:overall_bias_consistency} continues to hold when
	that average is $o_p(1)$.
	
	\subsection{A sufficient condition for Assumption~\ref{ass:selected_sample_representativeness}}
	\label{app:selection_sufficient}
	
	One sufficient setting is asymptotic equivalence of the adaptive selection rule to a fixed history-based inclusion rule. In this setting, suppose that the
	original observations are independent and identically distributed under $Q$,
	and let $m^\star\in\{0,1\}$ denote the fixed limiting inclusion rule.
	Write $m_i$ and $m_i^\star$ for the adaptive and limiting indicators in the
	original sample of size $n$. Suppose that
	$n^{-1}\sum_{i=1}^n|m_i-m_i^\star|=o_p(1)$, the residuals are uniformly
	bounded, and
	$$
	\mathbb E_Q(m^\star)>0,
	\qquad
	\mathbb E_Q(m^\star R_{g,k})=0,
	\quad k=0,\ldots,K.
	$$
	The ordinary law of large numbers applies to $m_i^\star$ and
	$m_i^\star R_{g,k,i}$. If $|R_{g,k,i}|\le C_R$, then
	$$
	\left|\frac{1}{n}\sum_{i=1}^n(m_i-m_i^\star)R_{g,k,i}\right|
	\le \frac{C_R}{n}\sum_{i=1}^n|m_i-m_i^\star|=o_p(1),
	$$
	and the corresponding denominator difference is also $o_p(1)$.
	Thus $N/n\overset p\longrightarrow\mathbb E_Q(m^\star)>0$,
	and the ratio of the two empirical averages gives
	$$
	\mathbb P_{\mathcal M}R_{g,k}
	\overset{p}{\longrightarrow}
	\frac{\mathbb E_Q(m^\star R_{g,k})}
	{\mathbb E_Q(m^\star)}
	=0.
	$$
	Each $R_{g,k}$ has mean zero under $Q$, for $k=0$ under
	Assumption~\ref{ass:identification_target} and for $k\ge1$ by the
	definition of $m_{g,k}$ (see the proof of
	Theorem~\ref{thm:overall_bias_consistency}). This limit therefore implies
	Assumption~\ref{ass:selected_sample_representativeness}, and the displayed
	condition requires the limiting inclusion indicator to be uncorrelated with
	the sequential residuals. It is weaker
	than requiring conditional mean zero given the features determining
	selection. That stronger condition is restrictive when those features
	include the baseline history, because $R_{g,0}$ is then a function of
	them and the condition would require $m_{g,1}(H_1)=\mu_Q(g)$ almost
	surely.

	\subsection{Proof of Theorem~\ref{thm:first_order_hajek_variance}}
	\label{app:proof_variance}
	For cells in the constructed observational design, $n_{k,\ba,s}^{\mathrm{str}}$ is the treated count produced by Step~2. Under the oracle design, earlier assignments can differ from the observed ones, so the cells at later decision points can differ from those built in Step~2. For such cells, the counts are chosen by a fixed, outcome-blind coordinated rounding rule satisfying the discrepancy bound and the branch totals $\sum_{s=1}^S n_{k,\ba,s}^{\mathrm{str}}=q_kN_{k,\ba}$. For example, when the cap permits, round down within cells and allocate the remaining treated places to cells with the largest fractional remainders, using a fixed tie-breaking rule. The oracle results assume that such counts can be chosen at every reachable history of each reference design. Preserving the branch totals makes subsequent branch sizes compatible with the unstratified reference design. For cells with nonvanishing shares, $|q_{k,\ba,s}^{\mathrm{str}}-q_k|\le C_{\mathrm{rat}}/N_{k,\ba,s}=O(N^{-1})$, and $C_{\mathrm{rat}}=0$ gives the exact-$q_k$ stratified design when the counts are integers.
	
	\begin{assumption}[Reference-design regularity]
		\label{ass:variance_comparison}
		Fix $g\in\cG$, and let $K$ and $S$ be fixed as
		$N\to\infty$. There exist constants
		$c_{\mathrm{br}},c_{\mathrm{cell}},c_{\mathrm{fol}}>0$ and
		$C_Y<\infty$, not depending on $N$, such that, along the oracle-history sequence under consideration:
		\begin{enumerate}
			\item[(i)] $N_{k,\ba}/N\ge c_{\mathrm{br}}$ and
			$N_{k,\ba,s}/N_{k,\ba}\ge c_{\mathrm{cell}}$ for every
			decision-eligible branch and its branch-stratum cells;
			\item[(ii)] $N^{(g)}_{k,\ba,s}/N_{k,\ba,s}\ge c_{\mathrm{fol}}$ for
			every regime-relevant, decision-eligible branch-stratum cell, where
			$N^{(g)}_{k,\ba,s}$ is the number of regime followers in
			$\mathcal I_{k,\ba,s}$;
			\item[(iii)] $\max_{i\in\mathcal M}|Y_i(g)|\le C_Y$;
			\item[(iv)] $q_kN_{k,\ba}\in\{1,\ldots,N_{k,\ba}-1\}$ for every
			decision-eligible branch and
			$q_{k,\ba,s}^{\mathrm{str}}N_{k,\ba,s}\in\{1,\ldots,N_{k,\ba,s}-1\}$
			for every decision-eligible branch-stratum cell.
		\end{enumerate}
	\end{assumption}
	
	Here (i) concerns decision-eligible branches and their cells; at baseline it
	also ensures that every stratum has a nonvanishing share of the sample.
	The second part of (iv) requires both treatment arms in every decision-eligible
	branch-stratum cell, which is the treatment-support check applied to the
	constructed partition in Section~\ref{sec:multi_time_stratification}.
	Condition (i), the bound $\varepsilon\le q_k\le1-\varepsilon$ from
	the beginning of this appendix, and the bounded treatment-ratio discrepancy imply
	that $q_{k,\ba,s}^{\mathrm{str}}$ is uniformly bounded away from zero and
	one for all sufficiently large $N$. This bound holds uniformly
	over the oracle histories: at each eligible split, coordinated rounding gives
	each child cell at least $\varepsilon$ times its parent size minus a fixed
	constant. Iterating over fixed $K$ preserves nonvanishing cell sizes and
	uniformly bounded inverse assignment factors. Stopped branches undergo no
	further split. Condition (ii) is the
	asymptotic counterpart of the proportional follower-count constraint in
	\eqref{eq:stratification_assignment}. In the constructed design, that
	constraint enforces the cell share whenever the overall follower share in
	each regime-relevant branch is nonvanishing; condition (ii) requires it
	along every oracle history. It makes the within-cell moment estimators of
	Appendix~\ref{app:proof_variance_estimator_consistency} informative, since
	those estimators are supported only on regime followers.
	
Consider a sequential linear statistic
$$
Z_{d,N}
=
\sum_{k=1}^K
\frac{1}{N}
\sum_{i\in\mathcal M}
a_{ik}\{A_{ik}-p_{ik}^d\},
\qquad d\in\{\mathrm{unstr},\mathrm{str}\},
$$
where $a_{ik}$ is measurable with respect to $\mathcal F_{k-1}$ and is uniformly bounded. Let $\Omega_k\in\mathcal F_{k-1}$ denote the event that conditions (i), (iii), and (iv) of Assumption~\ref{ass:variance_comparison} hold at stages $1,\ldots,k$, let $\tau=\min\{k:\Omega_k\ \text{fails}\}$, with $\tau=K+1$ if no stage fails, and define the stopped statistic
$$
Z_{d,N}^{\tau}
=
\sum_{k=1}^K
\mathbb I(\tau>k)\,
\frac{1}{N}
\sum_{i\in\mathcal M}
a_{ik}\{A_{ik}-p_{ik}^d\}.
$$
Refine the stagewise filtration by exposing the random permutations that generate the complete randomizations within the current branch or branch-stratum cells, and let $\mathcal G_{N,r}$ denote the refined filtration. We call the Doob martingale of $\sqrt{N}Z_{d,N}^{\tau}$ with respect to $\mathcal G_{N,r}$ the exposure martingale, and write $D_{N,r}$ for its increments.

\begin{lemma}[Exposure-martingale bounds]
	\label{lem:exposure_martingale_bounds}
	Conditionally on the fixed finite-population potential quantities, the following hold.
	\begin{enumerate}
		\item[(i)] The exposure martingale has maximum increment $O(N^{-1/2})$.
		\item[(ii)] There are constants $C_1,C_2>0$ such that
		$$
		\mathbb{P}_d\{|Z_{d,N}^{\tau}|>t\}
		\le
		C_1\exp(-C_2Nt^2),
		\qquad t>0,
		$$
		and $\mathbb E_d|Z_{d,N}^{\tau}|^4=O(N^{-2})$. Both bounds also hold for $Z_{d,N}$ without stopping, for any well-defined complete-randomization law with the same bounded coefficients.
		\item[(iii)] The predictable quadratic variation satisfies
		$$
		\sum_r
		\mathbb E_d(D_{N,r}^2\mid\mathcal G_{N,r-1})
		-
		N\sum_{k=1}^K
		\mathbb I(\tau>k)\,
		\operatorname{Var}_d
		\left\{
		\frac{1}{N}
		\sum_{i\in\mathcal M}
		a_{ik}(A_{ik}-p_{ik}^d)
		\mathrel{\Big|}\mathcal F_{k-1}
		\right\}
		\overset{p}{\longrightarrow}0.
		$$
	\end{enumerate}
\end{lemma}

If Assumption~\ref{ass:variance_comparison} holds along the oracle-history sequence, then $\tau=K+1$ and the conclusions of Lemma~\ref{lem:exposure_martingale_bounds} hold for $Z_{d,N}$ itself. If it holds with probability tending to one, then $\mathbb P_d(\tau=K+1)\to1$ and $Z_{d,N}^{\tau}=Z_{d,N}$ on that event.
	
	\begin{proof}[Proof of Lemma~\ref{lem:exposure_martingale_bounds}]
		Since $\{\tau>k\}\in\mathcal F_{k-1}$,
		multiplying the stage-$k$ increments by $\mathbb I(\tau>k)$
		preserves the martingale property under the complete-randomization law,
		and every stage included in $Z_{d,N}^{\tau}$ satisfies the cell-size
		and assignment-probability bounds of
		Assumption~\ref{ass:variance_comparison}. In particular, on every
		included stage the assignment probabilities are bounded away from zero
		and one and every randomization cell has size proportional to $N$.
		For the increment and moment bounds, the argument also applies to the
		unstopped statistic. A cell assigned entirely to one arm contributes
		zero and requires no exposures.
		
		Conditional on the information before the stage, consider one eligible
		randomization cell of size $m$, with $t$ treated units and
		$p=t/m$. Its fixed coefficients are $a_1,\ldots,a_m$. Generate the
		treated set by the first $t$ entries of a uniform random permutation
		$\pi$, and reveal those entries in order. If
		$\overline a_{\mathrm{rem},j-1}$ is the mean of the $m-j+1$
		coefficients remaining just before entry $j$, the Doob increment for
		the scaled cell statistic is
		$$
		D_j=\frac{m-t}{\sqrt N(m-j)}
		\{a_{\pi_j}-\overline a_{\mathrm{rem},j-1}\},
		\qquad j=1,\ldots,t.
		$$
		Future stage statistics have conditional mean zero given their own
		preassignment histories, and hence also given any current exposure.
		Conditional independence between the current randomization cells therefore
		makes these cellwise increments the increments of the exposure martingale
		for the full statistic, with zero increments at excluded stages when
		stopping is used, even when later coefficients depend on
		earlier assignments. Since $(m-t)/(m-j)\le1$, bounded coefficients
		give $\max_j|D_j|\le C/\sqrt N$. There are at most $KN$
		exposures. Azuma-Hoeffding consequently gives the stated tail bound
		for both statistics. Integrating the tail bounds gives the fourth-moment
		bounds. The predictable-variation argument below concerns only included
		stages, where the cell-size and assignment-probability bounds hold.
		
		Let $v_{\mathrm{rem},j-1}$ be the empirical variance of the remaining
		coefficients, with divisor $m-j+1$. Then
		$$
		\mathbb E_d(D_j^2\mid\mathcal G_{j-1})
		=\frac{(m-t)^2}{N(m-j)^2}v_{\mathrm{rem},j-1}.
		$$
		For $b_i=a_i$ and $b_i=a_i^2$, the process
		$$
		M_j^{(b)}=
		\frac{\sum_{u=1}^j(b_{\pi_u}-\overline b)}{m-j},
		\qquad 0\le j\le t,
		$$
		is a martingale, and the remaining mean differs from $\overline b$
		by $-M_j^{(b)}$. If $S_b^2$ is the finite-population variance
		with divisor $m-1$, sampling without replacement gives
		$$
		\mathbb E_d|M_t^{(b)}|^2
		=\frac{tS_b^2}{m(m-t)}=O(m^{-1}).
		$$
		Doob's maximal inequality thus makes both remaining first and second
		moments uniformly within $O_p(m^{-1/2})$ of their cell moments.
		This uses the uniform bound away from one for $p$, so at least a
		fixed fraction of the cell remains at every exposure. It follows that
		$\max_{j\le t}|v_{\mathrm{rem},j-1}-v_a|=O_p(m^{-1/2})$,
		where $v_a=m^{-1}\sum_i(a_i-\overline a)^2$. Using
		$(m-t)^2\sum_{j=1}^t(m-j)^{-2}=mp(1-p)+O(1)$
		and $v_a=(m-1)S_a^2/m$, we obtain
		$$
		\sum_{j=1}^t \mathbb E_d(D_j^2\mid\mathcal G_{j-1})
		=\frac{1}{N}\{mp(1-p)+O(1)\}\{v_a+O_p(m^{-1/2})\}
		=\frac{mp(1-p)}{N}S_a^2+O_p(N^{-1/2}),
		$$
		where the last step uses $m\le N$ and bounded coefficients.
		The leading expression is exactly the scaled conditional variance of the
		cell statistic. The bounds are uniform over the included stages.
		Summing over the fixed numbers of stages and cells proves the
		predictable-variation assertion, in which the indicator
		$\mathbb I(\tau>k)$ records which stages are included. Ineligible
		cells have no randomization and contribute zero.
	\end{proof}

	\begin{proof}[Proof of Theorem~\ref{thm:first_order_hajek_variance}]
		Let $\mathcal F_{k-1}$ denote the information fixed immediately
		before the decision-$k$ oracle reference treatment assignment. For each
		represented branch and branch-stratum cell, let
		$V_{c,k,\ba}^2(g)$ and $V_{c,k,\ba,s}^2(g)$ denote the
		finite-population variances of the corresponding linearized
		coefficients, with divisors $N_{k,\ba}-1$ and $N_{k,\ba,s}-1$,
		respectively, and write
		$$
		\nu_{k,\ba}
		=
		\frac{N_{k,\ba}}{N},
		\qquad
		\nu_{s\mid k,\ba}
		=
		\frac{N_{k,\ba,s}}{N_{k,\ba}}.
		$$
		Fix $k$ and condition on $\mathcal F_{k-1}$, so the branch
		memberships, stratum labels, and coefficients $c_{ik}(g)$ are fixed.
		Under the unstratified reference treatment assignment, treatment is completely
		randomized with fraction $q_k$ within each branch. Independence of the
		reference treatment assignments across branches gives
		$$
		\operatorname{Var}_{\mathrm{unstr}}
		\{L_{\mathrm{unstr},k}(g)\mid\mathcal F_{k-1}\}
		=
		\frac{q_k(1-q_k)}{N^2}
		\sum_{\ba\in\cA_{k-1}^{\mathcal M}}
		N_{k,\ba}V_{c,k,\ba}^2(g).
		$$
		Under the stratified reference treatment assignment, treatment is completely
		randomized within each branch-stratum cell, and hence
		$$
		\operatorname{Var}_{\mathrm{str}}
		\{L_{\mathrm{str},k}(g)\mid\mathcal F_{k-1}\}
		=
		\frac{1}{N^2}
		\sum_{\ba\in\cA_{k-1}^{\mathcal M}}
		\sum_{s=1}^S
		N_{k,\ba,s}
		q_{k,\ba,s}^{\mathrm{str}}
		(1-q_{k,\ba,s}^{\mathrm{str}})
		V_{c,k,\ba,s}^2(g).
		$$
		The bounded treatment-ratio discrepancy and the nonvanishing cell
		shares imply
		$$
		q_{k,\ba,s}^{\mathrm{str}}
		(1-q_{k,\ba,s}^{\mathrm{str}})
		=
		q_k(1-q_k)
		+
		O(N_{k,\ba,s}^{-1})
		$$
		uniformly over the finitely many represented cells. Because the
		within-cell variances are uniformly bounded,
		$$
		\operatorname{Var}_{\mathrm{str}}
		\{L_{\mathrm{str},k}(g)\mid\mathcal F_{k-1}\}
		=
		\frac{q_k(1-q_k)}{N^2}
		\sum_{\ba\in\cA_{k-1}^{\mathcal M}}
		\sum_{s=1}^S
		N_{k,\ba,s}V_{c,k,\ba,s}^2(g)
		+
		O(N^{-2}).
		$$
		
		For each represented branch, the finite-population variance
		decomposition gives
		$$
		V_{c,k,\ba}^2(g)
		=
		\sum_{s=1}^S
		\frac{N_{k,\ba,s}-1}{N_{k,\ba}-1}
		V_{c,k,\ba,s}^2(g)
		+
		\sum_{s=1}^S
		\frac{N_{k,\ba,s}}{N_{k,\ba}-1}
		\left\{
		\overline c_{k,\ba,s}(g)
		-
		\overline c_{k,\ba}(g)
		\right\}^2.
		$$
		Subtracting the cell-size-weighted within-cell variance from both sides
		yields the exact identity
		$$
		\begin{aligned}
			&V_{c,k,\ba}^2(g)
			-
			\sum_{s=1}^S
			\nu_{s\mid k,\ba}V_{c,k,\ba,s}^2(g)
			\\
			&\qquad =
			\sum_{s=1}^S
			\frac{N_{k,\ba,s}}{N_{k,\ba}-1}
			\left\{
			\overline c_{k,\ba,s}(g)
			-
			\overline c_{k,\ba}(g)
			\right\}^2
			-
			\sum_{s=1}^S
			\frac{N_{k,\ba}-N_{k,\ba,s}}
			{N_{k,\ba}(N_{k,\ba}-1)}
			V_{c,k,\ba,s}^2(g).
		\end{aligned}
		$$
		Because $S$ is fixed, the cell shares are nonvanishing, and the
		within-cell variances are uniformly bounded, this identity implies
		$$
		V_{c,k,\ba}^2(g)
		-
		\sum_{s=1}^S
		\nu_{s\mid k,\ba}V_{c,k,\ba,s}^2(g)
		=
		\sum_{s=1}^S
		\nu_{s\mid k,\ba}
		\left\{
		\overline c_{k,\ba,s}(g)
		-
		\overline c_{k,\ba}(g)
		\right\}^2
		+
		O(N_{k,\ba}^{-1}).
		$$
		Multiplying by
		$q_k(1-q_k)N_{k,\ba}/N^2$, summing over the
		finitely many branches, and using
		$N_{k,\ba}/N=\nu_{k,\ba}$ proves
		$$
		\begin{aligned}
			&\operatorname{Var}_{\mathrm{unstr}}
			\{L_{\mathrm{unstr},k}(g)\mid\mathcal F_{k-1}\}
			-
			\operatorname{Var}_{\mathrm{str}}
			\{L_{\mathrm{str},k}(g)\mid\mathcal F_{k-1}\}
			\\
			&\qquad =
			\frac{q_k(1-q_k)}{N}
			\sum_{\ba\in\cA_{k-1}^{\mathcal M}}
			\nu_{k,\ba}
			\sum_{s=1}^S
			\nu_{s\mid k,\ba}
			\left\{
			\overline c_{k,\ba,s}(g)
			-
			\overline c_{k,\ba}(g)
			\right\}^2
			+
			O(N^{-2}).
		\end{aligned}
		$$
		
		Now evaluate both conditional variance expressions at the same realized
		sequence of predictable histories, as specified by the same-history
		oracle comparison in the main text. Summing the stagewise identity over
		the fixed number $K$ of decision points gives the pathwise comparison
		$$
		V_{\mathrm{unstr},N}(g)
		-
		V_{\mathrm{str},N}(g)
		=
		\frac{1}{N}
		\sum_{k=1}^Kq_k(1-q_k)
		\Delta_{k,N}(g)
		+
		O(N^{-2}).
		$$
		This proves the first assertion of
		Theorem~\ref{thm:first_order_hajek_variance}. Multiplying by
		$N$ and imposing the theorem's positive-liminf condition
		gives
		$$
		\liminf_{N\to\infty}
		N
		\left\{
		V_{\mathrm{unstr},N}(g)
		-
		V_{\mathrm{str},N}(g)
		\right\}>0.
		$$
		
		To relate the cumulative conditional variances to unconditional variances, define the cumulative martingale linearization by 
		$$
		\mathcal L_{d,K}(g)=\sum_{k=1}^K L_{d,k}(g),
		\qquad d\in\{\mathrm{unstr},\mathrm{str}\}.
		$$
		Since $c_{ik}(g)$ is $\mathcal F_{k-1}$-measurable and
		$$
		\mathbb E_d
		(A_{ik}-p_{ik}^d\mid\mathcal F_{k-1})
		=
		0,
		$$
		we have
		$$
		\mathbb E_d
		\{L_{d,k}(g)\mid\mathcal F_{k-1}\}
		=
		0.
		$$
		Thus the stagewise increments form a martingale-difference sequence.
		For $\ell<k$, $L_{d,\ell}(g)$ is
		$\mathcal F_{k-1}$-measurable, and therefore
		$$
		\mathbb E_d
		\{L_{d,\ell}(g)L_{d,k}(g)\}
		=
		\mathbb E_d
		\left[
		L_{d,\ell}(g)
		\mathbb E_d
		\{L_{d,k}(g)\mid\mathcal F_{k-1}\}
		\right]
		=
		0.
		$$
		It follows that
		$$
		\operatorname{Var}_d\{\mathcal L_{d,K}(g)\}
		=
		\sum_{k=1}^K
		\mathbb E_d
		\left[
		\operatorname{Var}_d
		\{L_{d,k}(g)\mid\mathcal F_{k-1}\}
		\right].
		$$
		By the definition of $V_{d,N}(g)$, this is
		$$
		\operatorname{Var}_d\{\mathcal L_{d,K}(g)\}
		=
		\mathbb E_d
		\left\{
		V_{d,N}(g)
		\right\}.
		$$
		
		The pathwise comparison above does not take expectations under a common artificial law.
		Indeed, for $K\ge2$,
		$$
		\operatorname{Var}_{\mathrm{unstr}}\{\mathcal L_{\mathrm{unstr},K}(g)\}
		=
		\mathbb E_{\mathrm{unstr}}
		\left\{
		V_{\mathrm{unstr},N}(g)
		\right\},
		\qquad
		\operatorname{Var}_{\mathrm{str}}\{\mathcal L_{\mathrm{str},K}(g)\}
		=
		\mathbb E_{\mathrm{str}}
		\left\{
		V_{\mathrm{str},N}(g)
		\right\},
		$$
		and the two outer expectations generally average over different laws for
		the subsequent treatment and covariate histories. Thus the pathwise
		comparison of cumulative conditional variances does not, by itself, imply an unconditional
		variance ordering between the two full sequential designs. When $K=1$,
		the baseline information $\mathcal F_0$ is common, so the
		stagewise comparison is directly a conditional variance comparison for
		$\widehat\mu_{\mathrm{match}}(g)$ under the two assignment mechanisms.
		
		It remains to connect the martingale sum to the H\'ajek ratio over the
		whole matched sample.
		Let
		$$
		\dot Y_i(g)
		=
		Y_i(g)-\overline Y_{\mathcal M}(g),
		\qquad
		B_{ik}^{\mathrm{ref}}(g)
		=
		\frac{
			\mathbb I\{A_{ik}=g_k(H_{ik})\}
		}{
			e_{ik}^{\mathrm{ref}}(g)
		}.
		$$
		Then
		$$
		W_{i,k}^{\mathrm{ref}}(g)
		=
		W_{i,k-1}^{\mathrm{ref}}(g)
		B_{ik}^{\mathrm{ref}}(g)
		$$
		and the binary-treatment identity gives
		$$
		B_{ik}^{\mathrm{ref}}(g)-1
		=
		(A_{ik}-q_k)
		\left\{
		\frac{g_k(H_{ik})}{q_k}
		-
		\frac{1-g_k(H_{ik})}{1-q_k}
		\right\}.
		$$
		Summing the recursive identity over $k$ and using
		$\sum_{i\in\mathcal M}\dot Y_i(g)=0$ therefore yields the exact identity
		$$
		\frac{1}{N}
		\sum_{i\in\mathcal M}
		W_i^{\mathrm{ref}}(g)\dot Y_i(g)
		=
		\sum_{k=1}^K
		\frac{1}{N}
		\sum_{i\in\mathcal M}
		c_{ik}(g)(A_{ik}-q_k).
		$$
		Under the unstratified design, $p_{ik}^{\mathrm{unstr}}=q_k$, so the
		right-hand side is $\mathcal L_{\mathrm{unstr},K}(g)$. Under the
		stratified design,
		it equals
		$$
		\mathcal L_{\mathrm{str},K}(g)
		+
		R_{\mathrm{rat},K}(g),
		$$
		where
		$$
		R_{\mathrm{rat},K}(g)
		=
		\sum_{k=1}^K
		\frac{1}{N}
		\sum_{i\in\mathcal M}
		c_{ik}(g)(p_{ik}^{\mathrm{str}}-q_k).
		$$
		The bounded outcomes, reference probabilities, and fixed $K$ make
		the coefficients $c_{ik}(g)$ uniformly bounded by some constant
		$C_c$. Partitioning the inner sum into branch-stratum cells gives
		$$
		\begin{aligned}
			|R_{\mathrm{rat},K}(g)|
			&\le
			\frac{1}{N}
			\sum_{k=1}^K
			\sum_{\ba\in\cA_{k-1}^{\mathcal M}}
			\sum_{s=1}^S
			\left|q_{k,\ba,s}^{\mathrm{str}}-q_k\right|
			\sum_{i\in\mathcal I_{k,\ba,s}}
			|c_{ik}(g)|
			\\
			&\le
			\frac{C_cC_{\mathrm{rat}}}{N}
			\sum_{k=1}^K
			\sum_{\ba\in\cA_{k-1}^{\mathcal M}}
			\sum_{s=1}^S 1
			=
			O(N^{-1}),
		\end{aligned}
		$$
		where the last equality uses fixed $K$ and $S$. Thus
		$$
		R_{\mathrm{rat},K}(g)
		=
		O(N^{-1}).
		$$
		
		Under the stratified design, denote the same whole-sample ratio by
		$$
		\widehat\mu_{\mathrm{str},\mathrm{glob}}(g)
		=
		\frac{
			\sum_{i\in\mathcal M}W_i^{\mathrm{ref}}(g)Y_i
		}{
			\sum_{i\in\mathcal M}W_i^{\mathrm{ref}}(g)
		}.
		$$
		To control the H\'ajek denominator, write
		$$
		\overline W_d(g)
		=
		\frac{1}{N}
		\sum_{i\in\mathcal M}W_i^{\mathrm{ref}}(g).
		$$
		The same recursive identity, now applied without $\dot Y_i(g)$, gives
		$$
		\overline W_d(g)-1
		=
		\sum_{k=1}^K
		\frac{1}{N}
		\sum_{i\in\mathcal M}
		W_{i,k-1}^{\mathrm{ref}}(g)\xi_{ik}^{\mathrm{ref}}(g)(A_{ik}-q_k).
		$$
		For each $k$, split
		$A_{ik}-q_k=(A_{ik}-p_{ik}^d)+(p_{ik}^d-q_k)$.
		The first component is a complete-randomization linear statistic with
		bounded coefficients and conditional variance
		$O(N^{-1})$; the second is zero under
		$\mathrm{unstr}$ and is $O(N^{-1})$ under
		$\mathrm{str}$ by the same cellwise bound used for
		$R_{\mathrm{rat},K}(g)$. Since $K$ is fixed,
		$$
		\overline W_d(g)
		=
		1+O_p(N^{-1/2}).
		$$
		For the variance comparison, this probability bound must be
		strengthened to an $L_2$ bound for the ratio remainder. 
		Write $\overline W_d(g)-1=Z_{d,N}+\rho_{d,N}$, where $Z_{d,N}$ is
		the sequential linear statistic of Lemma~\ref{lem:exposure_martingale_bounds} with coefficients $W^{\mathrm{ref}}_{i,k-1}(g)\xi^{\mathrm{ref}}_{ik}(g)$ and $\rho_{d,N}=\sum_k N^{-1}\sum_i
		W^{\mathrm{ref}}_{i,k-1}(g)\xi^{\mathrm{ref}}_{ik}(g)(p^d_{ik}-q_k)$ is
		identically zero under $\mathrm{unstr}$ and $O(N^{-1})$
		uniformly over the oracle histories under $\mathrm{str}$. For $N$ large enough that
		$|\rho_{d,N}|\le1/4$, the unstopped tail bound of Lemma~\ref{lem:exposure_martingale_bounds} gives constants
		$C_1,C_2>0$ with
		$$
		\PP_d\{|\overline W_d(g)-1|>1/2\}
		\le \PP_d\{|Z_{d,N}|>1/4\}
		\le C_1\exp(-C_2N).
		$$
		The same lemma gives $$\mathbb E_d \left|\overline W_d(g)-1\right|^4=O(N^{-2}).$$
		Define the centered weighted numerator
		$$
		T_d(g)
		=
		\frac{1}{N}
		\sum_{i\in\mathcal M}
		W_i^{\mathrm{ref}}(g)\dot Y_i(g).
		$$
		The preceding expansion shows that
		$T_{\mathrm{unstr}}(g)=\mathcal L_{\mathrm{unstr},K}(g)$ and
		$T_{\mathrm{str}}(g)=\mathcal L_{\mathrm{str},K}(g)
		+R_{\mathrm{rat},K}(g)$. Applying
		the unstopped fourth-moment bound in Lemma~\ref{lem:exposure_martingale_bounds} yields
		$$
		\mathbb E_d|T_d(g)|^4
		=
		O(N^{-2}).
		$$
		
		Let
		$$
		\mathcal G_d
		=
		\left\{
		\left|\overline W_d(g)-1\right|\le\frac12
		\right\}.
		$$
		On $\mathcal G_d$, the H\'ajek ratio remainder satisfies
		$$
		|R_{H,d}(g)|
		=
		\left|
		T_d(g)\{\overline W_d(g)^{-1}-1\}
		\right|
		\le
		2|T_d(g)|
		|\overline W_d(g)-1|.
		$$
		Hence, by Cauchy-Schwarz,
		$$
		\mathbb E_d
		\left[
		R_{H,d}^2(g)\mathbb I(\mathcal G_d)
		\right]
		\le
		4
		\left\{\mathbb E_d|T_d(g)|^4\right\}^{1/2}
		\left[
		\mathbb E_d
		\left|\overline W_d(g)-1\right|^4
		\right]^{1/2}
		=
		O(N^{-2}).
		$$
		On $\mathcal G_d^c$, set the ratio to zero when its denominator is zero. Whenever its denominator is positive,
		the ratio is a weighted average of bounded outcomes. Moreover,
		$|T_d(g)|\le2C_Y\varepsilon^{-K}$. Thus $R_{H,d}(g)$ is uniformly
		bounded on $\mathcal G_d^c$, and the exponential probability bound
		gives
		$$
		\mathbb E_d
		\left[
		R_{H,d}^2(g)\mathbb I(\mathcal G_d^c)
		\right]
		=
		O\{\exp(-C_2N)\}.
		$$
		Consequently, we have 
		$$
		\mathbb E_d\{R_{H,d}^2(g)\}
		=
		O(N^{-2}).
		$$
		Since
		$R_{\mathrm{rat},K}(g)=O(N^{-1})$, this establishes the
		following expansions
		$$
		\begin{aligned}
			\widehat\mu_{\mathrm{match}}(g)
			-
			\overline Y_{\mathcal M}(g)
			&=
			\mathcal L_{\mathrm{unstr},K}(g)
			+
			O_p(N^{-1}),
			\\
			\widehat\mu_{\mathrm{str},\mathrm{glob}}(g)
			-
			\overline Y_{\mathcal M}(g)
			&=
			\mathcal L_{\mathrm{str},K}(g)
			+
			O_p(N^{-1}).
		\end{aligned}
		$$
		
		Let $Q_d(g)$ denote the total remainder, so that
		$\widehat\mu_{\mathrm{match}}(g)-\overline Y_{\mathcal M}(g)
		=\mathcal L_{\mathrm{unstr},K}(g)+Q_{\mathrm{unstr}}(g)$ and
		$\widehat\mu_{\mathrm{str},\mathrm{glob}}(g)-\overline Y_{\mathcal M}(g)
		=\mathcal L_{\mathrm{str},K}(g)+Q_{\mathrm{str}}(g)$, with
		$\mathbb E_d\{Q_d(g)^2\}=O(N^{-2})$ by the bounds just
		established. Since
		$\operatorname{Var}_d\{\mathcal L_{d,K}(g)\}=\mathbb E_d\{V_{d,N}(g)\}
		=O(N^{-1})$ by the bounded coefficients, the
		Cauchy-Schwarz inequality gives
		$$
		\left|\operatorname{Cov}_d\{\mathcal L_{d,K}(g),Q_d(g)\}\right|
		\le
		\left[\operatorname{Var}_d\{\mathcal L_{d,K}(g)\}\right]^{1/2}
		\left[\mathbb E_d\{Q_d(g)^2\}\right]^{1/2}
		=O(N^{-3/2}),
		$$
		and therefore
		\begin{align*}
			\left|\operatorname{Var}_d\{\mathcal L_{d,K}(g)+Q_d(g)\}
			-\operatorname{Var}_d\{\mathcal L_{d,K}(g)\}\right|
			&\le
			\operatorname{Var}_d\{Q_d(g)\}
			+2\left|\operatorname{Cov}_d\{\mathcal L_{d,K}(g),Q_d(g)\}\right|\\
			&=O(N^{-3/2})\\
			&=o(N^{-1}).
		\end{align*}
		Hence, we have
		\begin{align*}
			\left|\operatorname{Var}_{\mathrm{unstr}}\{\widehat\mu_{\mathrm{match}}(g)\}
			-\operatorname{Var}_{\mathrm{unstr}}\{\mathcal L_{\mathrm{unstr},K}(g)\}\right|
			&=o(N^{-1}),\\
			\left|\operatorname{Var}_{\mathrm{str}}\{\widehat\mu_{\mathrm{str},\mathrm{glob}}(g)\}
			-\operatorname{Var}_{\mathrm{str}}\{\mathcal L_{\mathrm{str},K}(g)\}\right|
			&=o(N^{-1}).
		\end{align*}
		
		Consequently, the comparison of cumulative conditional variances applies to the first-order linearizations of $\widehat\mu_{\mathrm{match}}(g)$ under the two assignment mechanisms. This completes the proof.
	\end{proof}
	
	\subsection{Proof of Theorem~\ref{thm:asymptotic_normality}}
	\label{app:proof_asymptotic_normality}
	\label{app:proof_variance_estimator_consistency}
	
	We first record the technical quantities used in the linearization and in
	the variance-estimator argument. Recall
	$e_{ik}^{\mathrm{str}}(g)$ and $\xi_{ik}^{\mathrm{ref}}(g)$ from
	Section~\ref{sec:asymptotic_normality} and $p_{ik}^{\mathrm{str}}$ from
	Section~\ref{sec:oracle_variance}. For $i\in\mathcal I_{k,\ba,s}$, define
	$$
	\overline Y_{\mathcal M,s}(g)
	=
	\frac{1}{n_s}
	\sum_{i\in\mathcal M:s_i=s}Y_i(g)
	\qquad\text{and}\qquad
	c_{ik}^{\mathrm{str}}(g)
	=
	W_{i,k-1}^{\mathrm{ref}}(g)
	\{Y_i(g)-\overline Y_{\mathcal M,s_i}(g)\}
	\xi_{ik}^{\mathrm{ref}}(g).
	$$
	Define the stage-$k$ linearization increment by
	$$
	\widetilde L_{\mathrm{str},k}(g)
	=
	\frac{1}{N}
	\sum_{i\in\mathcal M}
	c_{ik}^{\mathrm{str}}(g)
	\{A_{ik}-p_{ik}^{\mathrm{str}}\}.
	$$
	For $r=1,\ldots,K$, define the partial-sum process
	$$
	\widetilde{\mathcal L}_{\mathrm{str},r}(g)
	=
	\sum_{k=1}^r\widetilde L_{\mathrm{str},k}(g).
	$$
	Let $V_{c,k,\ba,s}^{2,\mathrm{str}}(g)$ denote the finite-population
	variance of $c_{ik}^{\mathrm{str}}(g)$ in
	$\mathcal I_{k,\ba,s}$, with divisor $N_{k,\ba,s}-1$, and let
	$\nu_{k,\ba}$ and $\nu_{s\mid k,\ba}$ be as
	in Section~\ref{sec:asymptotic_normality}. The scaled cumulative
	conditional variance has the cellwise form
	$$
	\begin{aligned}
		\sigma_{\mathrm{str},g,N}^2
		&=
		N\sum_{k=1}^K
		\operatorname{Var}_{\mathrm{str}}
		\{\widetilde L_{\mathrm{str},k}(g)\mid\mathcal F_{k-1}\}\\
		&=
		\sum_{k=1}^{K}
		\sum_{\ba\in\cA_{k-1}^{\mathcal M}}
		\nu_{k,\ba}
		\sum_{s=1}^{S}
		\nu_{s\mid k,\ba}
		q_{k,\ba,s}^{\mathrm{str}}
		(1-q_{k,\ba,s}^{\mathrm{str}})
		V_{c,k,\ba,s}^{2,\mathrm{str}}(g).
	\end{aligned}
	$$
	
	\begin{proof}[Proof of Theorem~\ref{thm:asymptotic_normality}]
		Let $\tau$ be the stopping time of
		Lemma~\ref{lem:exposure_martingale_bounds}, and for any sequential
		linear statistic write a superscript $\tau$ for its stopped version.
		By hypothesis, Assumption~\ref{ass:variance_comparison} holds with
		probability tending to one under $\mathrm{str}$, so
		$\mathbb P_{\mathrm{str}}(\tau=K+1)\to1$, and on that event every
		stopped statistic below equals its unstopped counterpart. We apply
		Lemma~\ref{lem:exposure_martingale_bounds} to the stopped
		linearization under the complete-randomization law of
		$\mathrm{str}$ and transfer the resulting
		in-probability and in-distribution conclusions to the unstopped
		statistics through this event.
		
		\textbf{Step 1: Linearization and unstudentized normal limit.}
		For the stratified estimator, write
		$$
		\overline W_s(g)
		=
		\frac{1}{n_s}
		\sum_{i\in\mathcal M:s_i=s}
		W_i^{\mathrm{ref}}(g).
		$$
		By consistency and the definition of
		$\overline Y_{\mathcal M,s}(g)$,
		$$
		\widehat\mu_s(g)
		-
		\overline Y_{\mathcal M,s}(g)
		=
		\frac{
			n_s^{-1}
			\sum_{i:s_i=s}
			W_i^{\mathrm{ref}}(g)
			\{Y_i(g)-\overline Y_{\mathcal M,s}(g)\}
		}{
			\overline W_s(g)
		}
		\qquad\text{when }\overline W_s(g)>0.
		$$
		Summing the recursive identity for the reference weights within
		stratum $s$ gives
		$$
		\frac{1}{n_s}
		\sum_{i:s_i=s}
		W_i^{\mathrm{ref}}(g)
		\{Y_i(g)-\overline Y_{\mathcal M,s}(g)\}=
		\sum_{k=1}^K
		\frac{1}{n_s}
		\sum_{i:s_i=s}
		c_{ik}^{\mathrm{str}}(g)(A_{ik}-q_k).
		$$
		Define the centered weighted numerator in stratum $s$ by
		$$
		T_s(g)=\frac{1}{n_s}\sum_{i:\,s_i=s}W_i^{\mathrm{ref}}(g)\{Y_i(g)-\overline Y_{\mathcal M,s}(g)\},
		$$
		so that
		$$
		\widehat\mu_s(g)-\overline Y_{\mathcal M,s}(g)
		=T_s(g)+T_s(g)\{\overline W_s(g)^{-1}-1\}
		\qquad\text{when }\overline W_s(g)>0.
		$$
		Splitting $A_{ik}-q_k=(A_{ik}-p^{\mathrm{str}}_{ik})+(p^{\mathrm{str}}_{ik}-q_k)$
		in the recursive identity, the bounded ratio discrepancy and the fixed
		number of retained cells give
		$$
		\sum_{s=1}^S\frac{n_s}{N}T_s(g)
		=\widetilde{\mathcal L}_{\mathrm{str},K}(g)+\rho_N(g),
		$$
		where $\rho_N(g)$ collects the cellwise treatment-ratio discrepancies
		and is bounded in absolute value by $C/N$ uniformly over
		the oracle histories. Similarly, within each stratum write
		$\overline W_s(g)-1=Z_{s,N}+\rho_{s,N}$ and
		$T_s(g)=Z'_{s,N}+\rho'_{s,N}$, where $Z_{s,N}$ and $Z'_{s,N}$
		are sequential linear statistics of the form in
		Lemma~\ref{lem:exposure_martingale_bounds}, with coefficients
		$(N/n_s)\mathbb I(s_i=s)W^{\mathrm{ref}}_{i,k-1}(g)\xi^{\mathrm{ref}}_{ik}(g)$
		and
		$(N/n_s)\mathbb I(s_i=s)c^{\mathrm{str}}_{ik}(g)$,
		respectively, and $\rho_{s,N}$, $\rho'_{s,N}$ are the corresponding
		ratio-discrepancy terms, each $O(N^{-1})$ uniformly over
		the oracle histories. The coefficients are $\mathcal F_{k-1}$-measurable. They are uniformly bounded by the bounded outcomes and reference weights and the nonvanishing stratum shares; the latter are fixed by the constructed design, so this bound does not depend on the oracle assignments.
		
		The unstopped bounds of Lemma~\ref{lem:exposure_martingale_bounds}
		and the uniform bounds on the discrepancy terms give
		$$
		\EE_{\mathrm{str}}|T_s(g)|^4+
		\EE_{\mathrm{str}}|\overline W_s(g)-1|^4
		=O(N^{-2}),
		\qquad
		\PP_{\mathrm{str}}\{|\overline W_s(g)-1|>1/2\}
		\le C_1\exp(-C_2N)
		$$
		uniformly in $s$. These bounds concern the actual reference weights.
		Set $\widehat\mu_s(g)=0$ when $\overline W_s(g)=0$, and define
		$R^H_s(g)=\widehat\mu_s(g)-\overline Y_{\mathcal M,s}(g)-T_s(g)$.
		On $\{|\overline W_s(g)-1|\le1/2\}$,
		$|R^H_s(g)|\le2|T_s(g)||\overline W_s(g)-1|$, so Cauchy--Schwarz
		bounds its second-moment contribution by $O(N^{-2})$.
		On the complement, the ratio is either zero or a weighted average of
		bounded outcomes with nonnegative weights. The centered numerator is
		bounded by $2C_Y\varepsilon^{-K}$, so the complementary contribution
		is exponentially small. Hence $\EE_{\mathrm{str}}\{R^H_s(g)^2\}
		=O(N^{-2})$. Weighting the stratum expansions by
		$n_s/N$ gives
		$$
		\widehat\mu_{\mathrm{strat}}(g)-\overline Y_{\mathcal M}(g)
		=\widetilde{\mathcal L}_{\mathrm{str},K}(g)+Q_N(g),
		\qquad \EE_{\mathrm{str}}\{Q_N(g)^2\}=O(N^{-2}).
		$$
		
		We next establish the normal limit of the leading term. Conditional
		on the information available before each decision, the assignments are
		complete randomizations within the branch-stratum cells under
		$\mathrm{str}$. Use the refined exposure filtration from
		Lemma~\ref{lem:exposure_martingale_bounds}, denoted by
		$\{\mathcal G_{N,r}:r=0,\ldots,R_N\}$. At a stage boundary it
		contains the stagewise history and any revealed permutation order.
		Subsequent randomizations use fresh permutations. Pad each row with
		zero increments up to $KN$ if needed. By the lemma, applied to
		$\widetilde{\mathcal L}^{\,\tau}_{\mathrm{str},K}(g)$ with
		coefficients $c^{\mathrm{str}}_{ik}(g)$, the largest increment of the
		scaled martingale
		$\sqrt{N}\widetilde{\mathcal L}^{\,\tau}_{\mathrm{str},K}(g)$
		is $O(N^{-1/2})$, which gives the conditional Lindeberg
		condition. Let $D_{N,r}(g)$ denote its increments. The
		predictable-variation conclusion of
		Lemma~\ref{lem:exposure_martingale_bounds} gives
		$$
		\sum_{r=1}^{R_N}
		\mathbb E_{\mathrm{str}}
		\{D_{N,r}^2(g)\mid\mathcal G_{N,r-1}\}
		-
		N\sum_{k=1}^K
		\mathbb I(\tau>k)\,
		\operatorname{Var}_{\mathrm{str}}
		\{\widetilde L_{\mathrm{str},k}(g)\mid\mathcal F_{k-1}\}
		\overset{p}{\longrightarrow}0.
		$$
		On $\{\tau=K+1\}$ the second term equals
		$\sigma_{\mathrm{str},g,N}^2$, and
		$\mathbb P_{\mathrm{str}}(\tau=K+1)\to1$, so by
		Assumption~\ref{ass:asymptotic_normality} the predictable quadratic
		variation converges in probability to $\sigma_{\mathrm{str},g}^2$.
		The martingale central limit theorem for arrays with a deterministic
		limiting variance \citep[Chapter~3]{hall1980martingale} gives
		$\sqrt{N}\widetilde{\mathcal L}^{\,\tau}_{\mathrm{str},K}(g)
		/\sigma_{\mathrm{str},g}\to_d N(0,1)$. Slutsky's theorem permits
		replacing $\sigma_{\mathrm{str},g}$ by $\sigma_{\mathrm{str},g,N}$. Since
		$\widetilde{\mathcal L}^{\,\tau}_{\mathrm{str},K}(g)
		=\widetilde{\mathcal L}_{\mathrm{str},K}(g)$ on an event of
		probability tending to one, the same limit holds for the unstopped
		linearization, and the ratio expansion above gives
		$$
		\frac{\sqrt{N}\{\widehat\mu_{\mathrm{strat}}(g)-\overline Y_{\mathcal M}(g)\}}
		{\sigma_{\mathrm{str},g,N}}
		\overset{d}{\longrightarrow}N(0,1)
		\qquad\text{under $\mathrm{str}$}.
		$$
		Also, the finite-population variance formula bounds
		$\sigma_{\mathrm{str},g,N}^2$ uniformly, so its
		convergence in probability implies convergence in expectation. By
		martingale orthogonality and the mean-square bound on $Q_N(g)$,
		$N\operatorname{Var}_{\mathrm{str}}\{\widehat\mu_{\mathrm{strat}}(g)\}
		\to\sigma_{\mathrm{str},g}^2$.
		
		\textbf{Step 2: Variance-estimator consistency.}
		Recall the cell moments, cell variance estimators, and
		variance estimator defined in
		\eqref{eq:variance_estimator} and the preceding displays.
		
		Fix a cell $\mathcal I_{k,\ba,s}$ of size $m=N_{k,\ba,s}$ on
		$\{\tau>k\}$, where $m$ is proportional to $N$.
		On $\{\tau=K+1\}$, the product of the past reference weight and
		the remaining oracle weight is positive only for complete followers.
		Consistency then permits replacing $Y_i$ by $Y_i(g)$ in the
		true-centered cell moment. To bound the difference from the
		finite-population moment, take
		$f_i=\mathbb I(i\in\mathcal I_{k,\ba,s})\{c_{ik}^{\mathrm{str}}(g)\}^r$
		for $r=1,2$. This is $\mathcal F_{k-1}$-measurable.
		
		Start $U_{i,k-1}^{\tau}=1$. At each eligible stage $\ell\ge k$
		with $\tau>\ell$, multiply by
		$\mathbb I\{A_{i\ell}=g_\ell(H_{i\ell})\}/e_{i\ell}^{\mathrm{str}}(g)$.
		At all other stages multiply by one. The active multiplier has
		conditional expectation one, and
		$$
		\frac1m\sum_i f_i(U_{i,K}^{\tau}-1)
		=\sum_{\ell=k}^K\frac{\mathbb I(\tau>\ell)}{m}
		\sum_i f_iU_{i,\ell-1}^{\tau}\xi_{i\ell}^{\mathrm{str}}(g)
		\{A_{i\ell}-p_{i\ell}^{\mathrm{str}}\},
		$$
		where $\xi_{i\ell}^{\mathrm{str}}(g)=
		g_\ell(H_{i\ell})/p_{i\ell}^{\mathrm{str}}
		-\{1-g_\ell(H_{i\ell})\}/(1-p_{i\ell}^{\mathrm{str}})$
		at included eligible decisions and is zero otherwise. Each stage on
		the right is a martingale difference with bounded predictable
		coefficients. Conditional independence of the randomization cells
		and the complete-randomization variance formula bound its conditional
		variance by $CN/m^2$. Orthogonality therefore gives
		$$
		\EE_{\mathrm{str}}\!\left[
		\left\{\frac1m\sum_i f_i(U_{i,K}^{\tau}-1)\right\}^2
		\,\Big|\,\mathcal F_{k-1}\right]
		\le \frac{C}{N}
		\qquad\text{on }\{\tau>k\}.
		$$
		On $\{\tau=K+1\}$, $m^{-1}\sum_i f_iU_{i,K}^{\tau}$ equals the
		cell moment with $\overline Y_{\mathcal M,s}(g)$ as its center.
		Thus each true-centered cell moment converges to its finite-population
		counterpart. Condition~(ii) of
		Assumption~\ref{ass:variance_comparison} additionally rules out vanishing
		follower support for these cell moments.
		The stratum-specific ratio expansion in Step~1 and fixed
		$S$ give
		$$
		\max_{1\le s\le S}
		\left|
		\widehat\mu_s(g)-\overline Y_{\mathcal M,s}(g)
		\right|
		=
		O_p(N^{-1/2}),
		$$
		so replacing the unknown finite-population centering values by their
		corresponding H\'ajek
		estimators changes each first or second empirical moment by $o_p(1)$.
		Consequently, uniformly over the fixed collection of cells,
		$$
		\widehat M_{r,k,\ba,s}^{\mathrm{str}}(g)
		-
		\frac{1}{N_{k,\ba,s}}
		\sum_{i\in\mathcal I_{k,\ba,s}}
		\{c_{ik}^{\mathrm{str}}(g)\}^r
		=o_p(1),
		\qquad r=1,2.
		$$
		It follows from the finite-population variance identity that
		$$
		\widehat V_{c,k,\ba,s}^{2,\mathrm{str}}(g)
		-
		V_{c,k,\ba,s}^{2,\mathrm{str}}(g)
		=o_p(1).
		$$
		The positive-part operation does not alter this conclusion. Since $K$,
		$S$, and the number of represented branches are fixed,
		$$
		\widehat\sigma_{\mathrm{str},g}^2
		-
		\sigma_{\mathrm{str},g,N}^2
		=o_p(1).
		$$
		Assumption~\ref{ass:asymptotic_normality} therefore yields
		$
		\widehat\sigma_{\mathrm{str},g}^2
		\overset{p}{\longrightarrow}\sigma_{\mathrm{str},g}^2
		$.
		
		\textbf{Step 3: Studentization.}
		Combining this variance-consistency result with the unstudentized normal
		limit in Step~1 and Slutsky's theorem yields
		$$
		\frac{
			\sqrt{N}
			\{\widehat\mu_{\mathrm{strat}}(g)
			-\overline Y_{\mathcal M}(g)\}
		}{\widehat\sigma_{\mathrm{str},g}}
		\overset{d}{\longrightarrow}N(0,1)
		\qquad\text{under $\mathrm{str}$}.
		$$
		This completes the proof of Theorem~\ref{thm:asymptotic_normality}.
	\end{proof}
	
	\subsection{Transfer to the target population mean}
	\label{app:target_transfer}
	
	To connect $\overline Y_{\mathcal M}(g)$ to $\mu_Q(g)$, we use conditions
	linking target preservation to outcome-relevant features under $Q$. Let
	$\mu_j^{(k,\ba)}=\mathbb E_Q\{X_{kj}(\ba)\}$ as in
	Section~\ref{sec:sequential_matching}.
	
	\begin{assumption}[Target population outcome representation]
		\label{ass:target_transport}
		Fix $g\in\cG$. There exist constants $\alpha_g$ and $\beta^{(g)}_{k,\ba,j}$ such that
		$$
		\mathbb E_Q\left\{Y(g)\mid X_k(\ba),\ k=1,\ldots,K,\ \ba\in\cA_{k-1}^Q\right\}
		=
		\alpha_g
		+
		\sum_{k=1}^K
		\sum_{\ba\in\cA_{k-1}^Q}
		\sum_{j=1}^{p_k}
		\beta_{k,\ba,j}^{(g)}
		\{X_{kj}(\ba)-\mu_j^{(k,\ba)}\}.
		$$
	\end{assumption}
	
	The conditioning set collects the potential covariates under all $Q$-supported preceding treatment histories. Taking expectations under $Q$ gives $\alpha_g=\mu_Q(g)$.
	Consider constructed designs in which every $Q$-supported branch is
	represented in the common matched sample, and for each
	$\ba\in\cA_{k-1}^Q$ write
	$$
	N_{k,\ba}
	=
	\sum_{i\in\mathcal M}I_i^{(k,\ba)},
	\qquad
	\overline X_{\mathcal M,j}^{(k,\ba)}
	=
	\frac{
		\sum_{i\in\mathcal M}I_i^{(k,\ba)}x_{ikj}
	}{
		N_{k,\ba}
	}
	$$
	for the branch size and the branch covariate mean in the matched sample, where $I_i^{(k,\ba)}$ is the branch indicator of Section~\ref{sec:sequential_matching}.
	Define the outcome representation of
	Assumption~\ref{ass:target_transport} evaluated at these branch means by
	$$\widehat m_{\mathcal M,Q}(g)=\alpha_g+\sum_{k=1}^K\sum_{\ba\in\cA_{k-1}^Q}\sum_{j=1}^{p_k}\beta^{(g)}_{k,\ba,j}\{\overline X^{(k,\ba)}_{\mathcal M,j}-\mu^{(k,\ba)}_j\},$$ so that $\widehat m_{\mathcal M,Q}(g)-\mu_Q(g)$ is a weighted sum of the branch moment differences $\overline X^{(k,\ba)}_{\mathcal M,j}-\mu^{(k,\ba)}_j$.
	Adding and subtracting $\widehat m_{\mathcal M,Q}(g)$ gives the exact bridge
	\begin{equation}
		\label{eq:finite_population_target_bridge}
		\overline Y_{\mathcal M}(g)-\mu_Q(g)
		=
		\{\widehat m_{\mathcal M,Q}(g)-\mu_Q(g)\}
		+
		\{\overline Y_{\mathcal M}(g)-\widehat m_{\mathcal M,Q}(g)\}.
	\end{equation}
	The first term is the target calibration discrepancy. For each
	represented branch and feature, its underlying moment difference satisfies
	\begin{equation}
		\label{eq:target_calibration_split}
		\overline X_{\mathcal M,j}^{(k,\ba)}-
		\mu_j^{(k,\ba)}
		=
		\{\overline X_{\mathcal M,j}^{(k,\ba)}-
		\widehat\mu_j^{(k,\ba)}\}
		+
		\{\widehat\mu_j^{(k,\ba)}-
		\mu_j^{(k,\ba)}\}.
	\end{equation}
	The target preservation constraints bound the first term on the right by $C_{\mathrm{tar}}/N_{k,\ba}$. The second is the target moment approximation error, the gap between the recursive benchmark and the corresponding interventional moment under $Q$; it reflects the covariate comparability discussed in Section~\ref{sec:sequential_matching} as well as estimation error. Thus, for branches with nonvanishing matched-sample shares, the design contributes $O(N^{-1})$ deterministically; the attainable rate of the target calibration discrepancy is otherwise limited by the accuracy of the target moments.
	
	The second term in \eqref{eq:finite_population_target_bridge} is the selected-sample representativeness discrepancy. Under Assumption~\ref{ass:target_transport}, it has two parts: the differences between the average of each potential covariate $X_{kj}(\ba)$ over every unit in $\mathcal M$, including units whose observed history is not $\ba$, and the observable branch mean $\overline X_{\mathcal M,j}^{(k,\ba)}$, weighted by the coefficients $\beta^{(g)}_{k,\ba,j}$; and the matched-sample average of the outcome-representation residual, the difference between $Y_i(g)$ and the conditional mean in Assumption~\ref{ass:target_transport}. Both parts involve unobserved potential quantities, so this term is used for theoretical characterization, not as a directly computable diagnostic.
	
	\begin{corollary}[Special-case transfer to the target population mean]
		\label{cor:target_centered_normality}
		Suppose that Assumption~\ref{ass:target_transport} holds. Under the
		conditions of Theorem~\ref{thm:asymptotic_normality}, consider
		any sequence of constructed designs such that
		$$
		\widehat m_{\mathcal M,Q}(g)-\mu_Q(g)
		=
		o(N^{-1/2}),
		\qquad
		\overline Y_{\mathcal M}(g)-\widehat m_{\mathcal M,Q}(g)
		=
		o(N^{-1/2}).
		$$
		Then, conditionally under the stratified reference treatment assignment
		$\mathrm{str}$,
		$$
		\frac{
			\sqrt{N}
			\{\widehat\mu_{\mathrm{strat}}(g)-\mu_Q(g)\}
		}{
			\widehat\sigma_{\mathrm{str},g}
		}
		\overset{d}{\longrightarrow}N(0,1).
		$$
	\end{corollary}
	
	\begin{proof}[Proof of Corollary~\ref{cor:target_centered_normality}]
		The two conditions
		of the corollary and the bridge
		\eqref{eq:finite_population_target_bridge} give
		$
		\sqrt{N}
		\{\overline Y_{\mathcal M}(g)-\mu_Q(g)\}
		\to0
		$
		along the stated sequence of constructed designs. Replacing
		$\overline Y_{\mathcal M}(g)$ by $\mu_Q(g)$ in the studentized
		statistic of Theorem~\ref{thm:asymptotic_normality} therefore follows by one further conditional application of
		Slutsky's theorem under $\mathrm{str}$.
	\end{proof}
	
	More generally, the corollary requires only that the sum of the two terms
	on the right side of \eqref{eq:finite_population_target_bridge} be
	$o(N^{-1/2})$. The separate conditions above are stronger,
	but are retained because they rule out cancellation and distinguish the two sources of this difference.
	
	The split in \eqref{eq:target_calibration_split} shows that the first
	condition may hold when the target moments are known or are
	estimated from an independent auxiliary sample whose size grows faster than
	$N$, while the target preservation discrepancies remain
	bounded.
	For example, if the matched sample is a vanishing fraction of the original cohort and the full-cohort benchmarks estimate the interventional moments with $O_p(n^{-1/2})$ error, then this error is $o_p(N^{-1/2})$. A small matched fraction alone does not establish that the recursive benchmarks estimate the interventional moments at that rate.
	The second is a
	selection-dependent representativeness condition distinct from
	Assumption~\ref{ass:selected_sample_representativeness}: that assumption
	concerns reference-weighted sequential residuals among regime followers,
	whereas the second condition concerns unweighted potential-covariate and
	outcome-residual averages over the matched sample. Neither condition implies
	the other, and neither is implied by outcome
	blindness. Because the matched sample is selected without reference to outcomes, the second condition is not one the design can enforce; under sampling from $Q$ the residual average is $O_p(N^{-1/2})$, so the condition holds only in special cases, for example when the representation has no residual and the weighted sum of the potential-covariate mean differences above is $o(N^{-1/2})$. 
	These requirements are stronger than the rate
	generally delivered by ordinary sampling from $Q$: with a target sample of
	comparable size, the corresponding terms are typically only
	$O_p(N^{-1/2})$. Without these conditions, Theorem~\ref{thm:asymptotic_normality} provides inference under the reference design for
	$\overline Y_{\mathcal M}(g)$ rather than $\mu_Q(g)$. Across samples, the discrepancy $\overline Y_{\mathcal M}(g)-\mu_Q(g)$ can contain selection bias and sampling variation. The latter can be of the same order as the oracle assignment variation \citep{abadie2020sampling}.
	
	\textbf{Target population outcome-representation approximation.}
	Write $\mathbb X^\star=\{X_k(\ba):k=1,\ldots,K,\ \ba\in\cA_{k-1}^Q\}$ for the conditioning set in Assumption~\ref{ass:target_transport} and $m_g^Q(\mathbb X^\star)$ for the linear function on its right side.
	Suppose that, in place of Assumption~\ref{ass:target_transport},
	$$
	\mathbb E_Q\{Y(g)\mid\mathbb X^\star\}
	=
	m_g^Q(\mathbb X^\star)
	+
	r_g^Q(\mathbb X^\star),
	$$
	where $r_g^Q$ is integrable. Taking expectations under $Q$ and using
	$\mu_j^{(k,\ba)}=\mathbb E_Q\{X_{kj}(\ba)\}$, which makes the centered
	covariates mean-zero under $Q$, gives
	$$
	\mu_Q(g)
	=
	\alpha_g
	+
	\mathbb E_Q\{r_g^Q(\mathbb X^\star)\}.
	$$
	Let $b_g$ be the sum of the branch moment differences weighted by the signed coefficients $\beta_{k,\ba,j}^{(g)}$. Then the signed calibration discrepancy is $\widehat m_{\mathcal M,Q}(g)-\mu_Q(g)=b_g-\mathbb E_Q\{r_g^Q(\mathbb X^\star)\}$. In particular,
	$$
	\left|\widehat m_{\mathcal M,Q}(g)-\mu_Q(g)\right|
	\le
	\sum_{k=1}^K
	\sum_{\ba\in\cA_{k-1}^Q}
	\sum_{j=1}^{p_k}
	|\beta_{k,\ba,j}^{(g)}|
	\left|
	\overline X_{\mathcal M,j}^{(k,\ba)}
	-
	\mu_j^{(k,\ba)}
	\right|
	+
	\eta_g^{\mathrm{tr}},
	\qquad
	\eta_g^{\mathrm{tr}}
	=
	\left|
	\mathbb E_Q\{r_g^Q(\mathbb X^\star)\}
	\right|.
	$$
	Thus only the mean of the remainder enters the target calibration
	discrepancy. The bridge \eqref{eq:finite_population_target_bridge} remains
	an exact identity, with the outcome-representation residual
	$Y_i(g)-m_g^Q(\mathbb X_i^\star)$ in its second term now also absorbing
	$r_g^Q(\mathbb X_i^\star)$.
	The exact representation corresponds to $r_g^Q=0$. Under the outcome-representation approximation,
	the separate calibration condition of Corollary~\ref{cor:target_centered_normality}
	requires $b_g-\mathbb E_Q\{r_g^Q(\mathbb X^\star)\}=o(N^{-1/2})$.
	If $b_g$ already has this rate, the mean remainder must have it as well.
	For the combined condition, the signed contribution of the approximation
	remainder is its matched-sample mean minus its mean under $Q$.
	
	\textbf{Augmented estimator.}
	Under the conditions of Proposition~\ref{prop:augmented_reference_design}(iii), Corollary~\ref{cor:target_centered_normality} holds with $\widehat\mu_{\mathrm{strat}}(g)$ and $\widehat\sigma_{\mathrm{str},g}$ replaced by $\widehat\mu_{\mathrm{aug}}(g)$ and $\widehat\sigma_{\mathrm{aug},g}$. The transfer to $\mu_Q(g)$ uses only the bridge \eqref{eq:finite_population_target_bridge} and Slutsky's theorem, and is unchanged.

	\subsection{Proof of Proposition~\ref{prop:augmented_reference_design}}
	\label{app:proof_augmented}
	
	We first define the quantities used in Appendix~\ref{app:augmented_theory}. 	The variance estimator replaces the H\'ajek centering in the cell moments by a residual centering. For stratum $s$ and decision point $k$, let
	$$
	\widehat r_{s,k}(g)
	=
	\frac{
		\sum_{i\in\mathcal M}\widehat Z_{is}W^{\mathrm{ref}}_i(g)
		\{Y_i-\widehat m_{g,k}(H_{ik})\}
	}{
		\cW_{gs}
	}
	$$
	be the reference-weighted mean of the observed stage-$k$ residual among complete followers in stratum $s$. For $r=1,2$, define the cell moments
	\begin{equation}
		\label{eq:augmented_variance_estimator}
		\widehat M^{\mathrm{aug}}_{r,k,\ba,s}(g)
		=
		\frac{1}{N_{k,\ba,s}}
		\sum_{i\in\mathcal I_{k,\ba,s}}
		\widetilde W^{\mathrm{str}}_{i,k:K}(g)
		\left[
		W^{\mathrm{ref}}_{i,k-1}(g)
		\{Y_i-\widehat m_{g,k}(H_{ik})-\widehat r_{s,k}(g)\}
		\xi^{\mathrm{ref}}_{ik}(g)
		\right]^r,
	\end{equation}
	and let $\widehat\sigma^2_{\mathrm{aug},g}$ be the variance estimator \eqref{eq:variance_estimator} computed from these moments. When $\widehat m_{g,k}\equiv0$, $\widehat r_{s,k}(g)=\widehat\mu_s(g)$ and $\widehat\sigma^2_{\mathrm{aug},g}=\widehat\sigma^2_{\mathrm{str},g}$. The estimated first-order variance of $\widehat\mu_{\mathrm{aug}}(g)$ under the reference design is $\widehat\sigma^2_{\mathrm{aug},g}/N$. For unit $i$, let $H_{ik}(g)$ denote the history at decision point $k$ generated by following $g$ through decision point $k-1$, with covariates given by the potential covariates held fixed in the oracle experiment, so that $H_{i1}(g)=H_{i1}$. A unit that follows $g$ through decision point $k-1$ in the oracle experiment has $H_{ik}=H_{ik}(g)$. Define the stage-$k$ residual and its stratum and sample means by
	$$
	r_{ik}(g)
	=
	Y_i(g)-\widehat m_{g,k}(H_{ik}(g)),
	\quad
	\overline r_{\mathcal M,s,k}(g)
	=
	\frac{1}{n_s}\sum_{i\in\mathcal M:s_i=s}r_{ik}(g),
	\quad
	\overline r_{\mathcal M,k}(g)
	=
	\frac{1}{N}\sum_{i\in\mathcal M}r_{ik}(g),
	$$
	and the augmented linearized coefficients by
	$$
	c^{\mathrm{aug}}_{ik}(g)
	=
	W^{\mathrm{ref}}_{i,k-1}(g)
	\{r_{ik}(g)-\overline r_{\mathcal M,k}(g)\}
	\xi^{\mathrm{ref}}_{ik}(g)$$ and 
	$$
	c^{\mathrm{aug},\mathrm{str}}_{ik}(g)
	=
	W^{\mathrm{ref}}_{i,k-1}(g)
	\{r_{ik}(g)-\overline r_{\mathcal M,s_i,k}(g)\}
	\xi^{\mathrm{ref}}_{ik}(g).
	$$
	These are the coefficients $c_{ik}(g)$ of Section~\ref{sec:oracle_variance} and $c^{\mathrm{str}}_{ik}(g)$ of Appendix~\ref{app:proof_asymptotic_normality} with $Y_i(g)$ replaced by $r_{ik}(g)$. The quantities $\Delta^{\mathrm{aug}}_{k,N}(g)$, $V^{\mathrm{aug}}_{d,N}(g)$, and $\sigma^2_{\mathrm{aug},g,N}$ are $\Delta_{k,N}(g)$, $V_{d,N}(g)$, and $\sigma^2_{\mathrm{str},g,N}$ computed from these coefficients, and $\widehat V^{2,\mathrm{aug}}_{c,k,\ba,s}(g)$ is the cell variance estimator built from the cell moments \eqref{eq:augmented_variance_estimator}. The stagewise linearization used in the proof is
	$$
	\widetilde{\mathcal L}^{\mathrm{aug}}_{\mathrm{str},K}(g)
	=
	\sum_{k=1}^K\frac{1}{N}\sum_{i\in\mathcal M}
	c^{\mathrm{aug},\mathrm{str}}_{ik}(g)\{A_{ik}-p^{\mathrm{str}}_{ik}\}.
	$$
	
\begin{proof}[Proof of Proposition~\ref{prop:augmented_reference_design}]
	 Throughout, condition on the constructed design and on the working functions, which are fixed under Assumption~\ref{ass:fixed_working_models}, and write $m_k=\widehat m_{g,k}$. Define the stage-$k$ increments of the working functions along the regime,
	$$
	D_{ik}
	=
	m_{k+1}(H_{i,k+1}(g))-m_k(H_{ik}(g)),
	\qquad k=1,\ldots,K,
	\qquad
	m_{K+1}(H_{i,K+1}(g))=Y_i(g).
	$$
	These are fixed finite-population quantities. Summing them gives the telescoping identities
	\begin{equation}
		\label{eq:aug_telescoping}
		m_1(H_{i1})+\sum_{k=1}^K D_{ik}=Y_i(g),
		\qquad
		\sum_{k=\ell}^K D_{ik}=r_{i\ell}(g),
		\qquad \ell=1,\ldots,K.
	\end{equation}
	If $W^{\mathrm{ref}}_{i,k}(g)>0$, then unit $i$ follows $g$ through decision point $k$, so $H_{i,k+1}=H_{i,k+1}(g)$ and, when $k=K$, $Y_i=Y_i(g)$ by consistency. Hence
	$$
	W^{\mathrm{ref}}_{i,k}(g)
	\{\widehat m_{g,k+1}(H_{i,k+1})-\widehat m_{g,k}(H_{ik})\}
	=
	W^{\mathrm{ref}}_{i,k}(g)D_{ik}
	$$
	for every $i$ and $k$, and the stratum-specific augmented estimator can be written as
	$$
	\widehat\mu^{\mathrm{aug}}_s(g)
	=
	\frac{1}{n_s}\sum_{i\in\mathcal M}\widehat Z_{is}m_1(H_{i1})
	+
	\sum_{k=1}^K
	\frac{
		\sum_{i\in\mathcal M}\widehat Z_{is}W^{\mathrm{ref}}_{i,k}(g)D_{ik}
	}{
		\sum_{i\in\mathcal M}\widehat Z_{is}W^{\mathrm{ref}}_{i,k}(g)
	}.
	$$
	At stopped decisions the conventions of Appendix~\ref{app:stopped_decisions} apply: $W^{\mathrm{ref}}_{i,k}(g)=W^{\mathrm{ref}}_{i,k-1}(g)$ and $\xi^{\mathrm{ref}}_{ik}(g)=0$, while $D_{ik}$ need not vanish.
	
	\textbf{Step 1: Exact identity for the stage sums.}
	The recursive identity for the reference weights, $B^{\mathrm{ref}}_{ik}(g)-1=\xi^{\mathrm{ref}}_{ik}(g)(A_{ik}-q_k)$, gives
	\begin{equation}
		\label{eq:aug_weight_expansion}
		W^{\mathrm{ref}}_{i,k}(g)-1
		=
		\sum_{\ell=1}^k
		W^{\mathrm{ref}}_{i,\ell-1}(g)\xi^{\mathrm{ref}}_{i\ell}(g)(A_{i\ell}-q_\ell),
		\qquad k=1,\ldots,K,
	\end{equation}
	with zero contributions from stopped decisions. For stratum $s$ and decision point $k$, define
	$$
	\begin{aligned}
		\overline D_{s,k}
		&=\frac{1}{n_s}\sum_{i:s_i=s}D_{ik},
		\qquad
		\overline W_{s,k}(g)
		=\frac{1}{n_s}\sum_{i:s_i=s}W^{\mathrm{ref}}_{i,k}(g),\\
		T_{s,k}(g)
		&=\frac{1}{n_s}\sum_{i:s_i=s}W^{\mathrm{ref}}_{i,k}(g)
		\{D_{ik}-\overline D_{s,k}\}.
	\end{aligned}
	$$
	The stage-$k$ weighted mean equals $\overline D_{s,k}+T_{s,k}(g)+R_{s,k}(g)$,
	with the remainder defined by
	$$
	R_{s,k}(g)=
	\begin{cases}
		T_{s,k}(g)\{\overline W_{s,k}(g)^{-1}-1\}, & \overline W_{s,k}(g)>0,\\
		-\overline D_{s,k}, & \overline W_{s,k}(g)=0.
	\end{cases}
	$$
	In the second case, the weighted mean is defined as zero and $T_{s,k}(g)=0$. Summing over $k$ and using the first identity in \eqref{eq:aug_telescoping}, the plug-in term and the means $\overline D_{s,k}$ sum to $\overline Y_{\mathcal M,s}(g)$, and therefore
	\begin{equation}
		\label{eq:aug_stratum_expansion}
		\widehat\mu^{\mathrm{aug}}_s(g)-\overline Y_{\mathcal M,s}(g)
		=
		\sum_{k=1}^K T_{s,k}(g)
		+
		\sum_{k=1}^K R_{s,k}(g).
	\end{equation}
	Since $\sum_i\widehat Z_{is}\{D_{ik}-\overline D_{s,k}\}=0$, the weight $W^{\mathrm{ref}}_{i,k}(g)$ in $T_{s,k}(g)$ can be replaced by $W^{\mathrm{ref}}_{i,k}(g)-1$. Substituting \eqref{eq:aug_weight_expansion}, interchanging the order of summation, and using the second identity in \eqref{eq:aug_telescoping} gives
	\begin{equation}
		\label{eq:aug_linearization_identity}
		\begin{aligned}
			\sum_{k=1}^K T_{s,k}(g)
			&=
			\frac{1}{n_s}\sum_{i\in\mathcal M}\widehat Z_{is}
			\sum_{\ell=1}^K
			W^{\mathrm{ref}}_{i,\ell-1}(g)\xi^{\mathrm{ref}}_{i\ell}(g)(A_{i\ell}-q_\ell)
			\sum_{k=\ell}^K\{D_{ik}-\overline D_{s,k}\}
			\\
			&=
			\sum_{\ell=1}^K
			\frac{1}{n_s}\sum_{i\in\mathcal M:s_i=s}
			c^{\mathrm{aug},\mathrm{str}}_{i\ell}(g)(A_{i\ell}-q_\ell).
		\end{aligned}
	\end{equation}
	This is the counterpart of the identity for $T_s(g)$ in Step~1 of the proof of Theorem~\ref{thm:asymptotic_normality}, with $Y_i(g)-\overline Y_{\mathcal M,s}(g)$ replaced by $r_{i\ell}(g)-\overline r_{\mathcal M,s,\ell}(g)$ at decision point $\ell$. When $m_k\equiv0$ for all $k$, both $T_{s,k}(g)$ and $R_{s,k}(g)$ are
	zero for $k<K$, and the last stage recovers the H\'ajek expansion.
	
	\textbf{Step 2: Ratio remainders and part (i).}
	The coefficients $c^{\mathrm{aug},\mathrm{str}}_{i\ell}(g)$ are $\mathcal F_{\ell-1}$-measurable, since $W^{\mathrm{ref}}_{i,\ell-1}(g)$ is determined by the assignments before decision point $\ell$, $\xi^{\mathrm{ref}}_{i\ell}(g)$ by the history at decision point $\ell$, and $r_{i\ell}(g)$ is a fixed finite-population quantity. By condition (iii) and the working-function bound, bounded reference weights, and fixed $K$, they are bounded by $2(C_Y+C_m)\varepsilon^{-K}$. Splitting $A_{i\ell}-q_\ell=(A_{i\ell}-p^{\mathrm{str}}_{i\ell})+(p^{\mathrm{str}}_{i\ell}-q_\ell)$ in \eqref{eq:aug_linearization_identity} and weighting by $n_s/N$ gives
	$$
	\sum_{s=1}^S\frac{n_s}{N}\sum_{k=1}^K T_{s,k}(g)
	=
	\widetilde{\mathcal L}^{\mathrm{aug}}_{\mathrm{str},K}(g)
	+
	\rho^{\mathrm{aug}}_N(g),
	$$
	where $\rho^{\mathrm{aug}}_N(g)$ collects the cellwise treatment-ratio discrepancies and is bounded in absolute value by $C/N$ uniformly over the oracle histories, exactly as for $\rho_N(g)$ in the proof of Theorem~\ref{thm:asymptotic_normality}.
	
	For the ratio remainders, apply \eqref{eq:aug_weight_expansion} through decision point $k$ to write
	$\overline W_{s,k}(g)-1=Z_{s,k,N}+\rho_{s,k,N}$ and
	$T_{s,k}(g)=Z'_{s,k,N}+\rho'_{s,k,N}$, where $Z_{s,k,N}$ and $Z'_{s,k,N}$ are sequential linear statistics of the form in Lemma~\ref{lem:exposure_martingale_bounds}, with coefficients
	$(N/n_s)\mathbb I(s_i=s)W^{\mathrm{ref}}_{i,\ell-1}(g)\xi^{\mathrm{ref}}_{i\ell}(g)$
	and
	$(N/n_s)\mathbb I(s_i=s)W^{\mathrm{ref}}_{i,\ell-1}(g)\xi^{\mathrm{ref}}_{i\ell}(g)\{D_{ik}-\overline D_{s,k}\}$
	at decision points $\ell\le k$ and zero coefficients at decision points $\ell>k$, and where $\rho_{s,k,N}$ and $\rho'_{s,k,N}$ are the corresponding ratio-discrepancy terms, each $O(N^{-1})$ uniformly over the oracle histories. The coefficients are predictable and uniformly bounded. Apply the
	unstopped fourth-moment and tail bounds of
	Lemma~\ref{lem:exposure_martingale_bounds} as in the proof of
	Theorem~\ref{thm:asymptotic_normality}. For each $(s,k)$, the fourth
	moments of $T_{s,k}(g)$ and $\overline W_{s,k}(g)-1$ are $O(N^{-2})$,
	and $\PP_{\mathrm{str}}\{|\overline W_{s,k}(g)-1|>1/2\}$ is
	exponentially small. On the event that this denominator is within $1/2$
	of one, Cauchy--Schwarz bounds the second moment of the product in
	$R_{s,k}(g)$ by $O(N^{-2})$. On the complement the ratio is either zero
	or a weighted average of the bounded $D_{ik}$ with nonnegative weights,
	so the remainder is uniformly bounded. Consequently
	$\EE_{\mathrm{str}}\{R_{s,k}(g)^2\}=O(N^{-2})$.
	Weighting \eqref{eq:aug_stratum_expansion} by $n_s/N$ and using
	$\sum_s(n_s/N)\overline Y_{\mathcal M,s}(g)=\overline Y_{\mathcal M}(g)$
	gives
	$$
	\widehat\mu_{\mathrm{aug}}(g)-\overline Y_{\mathcal M}(g)
	=\widetilde{\mathcal L}^{\mathrm{aug}}_{\mathrm{str},K}(g)
	+Q_N^{\mathrm{aug}}(g),
	\qquad
	\EE_{\mathrm{str}}\{Q_N^{\mathrm{aug}}(g)^2\}=O(N^{-2}).
	$$
	The complete-randomization variance formula and bounded coefficients give
	$$
	\operatorname{Var}_{\mathrm{str}}\{
	\widetilde{\mathcal L}^{\mathrm{aug}}_{\mathrm{str},K}(g)\}=O(N^{-1}),
	$$
	which proves part (i).
	
	\textbf{Step 3: Part (ii).}
	The proof of Theorem~\ref{thm:first_order_hajek_variance} uses the linearized coefficients only through their $\mathcal F_{k-1}$-measurability and uniform boundedness. With $c^{\mathrm{aug}}_{ik}(g)$ in place of $c_{ik}(g)$, the stagewise conditional variance computations under the two designs and the finite-population variance decomposition within each branch are unchanged, and they give
	$$
	V^{\mathrm{aug}}_{\mathrm{unstr},N}(g)-V^{\mathrm{aug}}_{\mathrm{str},N}(g)
	=
	\frac{1}{N}\sum_{k=1}^Kq_k(1-q_k)\Delta^{\mathrm{aug}}_{k,N}(g)
	+O(N^{-2})
	$$
	along the oracle-history sequence, together with the positive-liminf statement. To connect the linearization to $\widehat\mu^{\mathrm{aug}}_{\mathrm{match}}(g)$, apply Steps~1 and~2 with a single stratum. Under $\mathrm{unstr}$, $p^{\mathrm{unstr}}_{ik}=q_k$, so the ratio-discrepancy terms vanish and
	$\widehat\mu^{\mathrm{aug}}_{\mathrm{match}}(g)-\overline Y_{\mathcal M}(g)
	=\mathcal L^{\mathrm{aug}}_{\mathrm{unstr},K}(g)+Q^{\mathrm{aug}}_{\mathrm{unstr}}(g)$,
	where $\mathcal L^{\mathrm{aug}}_{d,K}(g)=\sum_kN^{-1}\sum_ic^{\mathrm{aug}}_{ik}(g)\{A_{ik}-p^d_{ik}\}$. Under $\mathrm{str}$, the same expansion holds with the $O(N^{-1})$ ratio-discrepancy term absorbed into $Q^{\mathrm{aug}}_{\mathrm{str}}(g)$. The unstopped bounds in Step~2 give $\EE_d\{Q^{\mathrm{aug}}_d(g)^2\}=O(N^{-2})$ under each law. The Cauchy-Schwarz covariance argument at the end of the proof of Theorem~\ref{thm:first_order_hajek_variance} then shows that the variance of $\widehat\mu^{\mathrm{aug}}_{\mathrm{match}}(g)$ under each design differs from $\operatorname{Var}_d\{\mathcal L^{\mathrm{aug}}_{d,K}(g)\}=\EE_d\{V^{\mathrm{aug}}_{d,N}(g)\}$ by $o(N^{-1})$. This proves part (ii).
	
	\textbf{Step 4: Part (iii).}
	Let $\tau$ be the stopping time from Lemma~\ref{lem:exposure_martingale_bounds}.
	For the normal limit, apply the lemma to $\widetilde{\mathcal L}^{\mathrm{aug},\tau}_{\mathrm{str},K}(g)$ with coefficients $c^{\mathrm{aug},\mathrm{str}}_{ik}(g)$. The largest increment of the scaled exposure martingale is $O(N^{-1/2})$, which gives the conditional Lindeberg condition, and the predictable-variation conclusion of the lemma, the event $\{\tau=K+1\}$, and the hypothesis $\sigma^2_{\mathrm{aug},g,N}\to_p\sigma^2_{\mathrm{aug},g}$ give convergence of the predictable quadratic variation. The deterministic-variance martingale central limit theorem gives a normal limit for the stopped linearization scaled by $\sqrt N/\sigma_{\mathrm{aug},g}$. The stopped and unstopped linearizations agree with probability tending to one. By Step~2 and Slutsky's theorem,
	$\sqrt N\{\widehat\mu_{\mathrm{aug}}(g)-\overline Y_{\mathcal M}(g)\}/\sigma_{\mathrm{aug},g,N}\to_d N(0,1)$ under $\mathrm{str}$.
	
	For the variance estimator, fix a cell $\mathcal I_{k,\ba,s}$ and $i$ in it.
	On $\{\tau=K+1\}$, the product
	$\widetilde W^{\mathrm{str}}_{i,k:K}(g)W^{\mathrm{ref}}_{i,k-1}(g)$ is zero unless unit $i$ follows $g$ over the complete treatment path, in which case $H_{ik}=H_{ik}(g)$ and $Y_i=Y_i(g)$, so that
	$Y_i-\widehat m_{g,k}(H_{ik})=r_{ik}(g)$. With the finite-population
	center $\overline r_{\mathcal M,s,k}(g)$, the cell moment
	therefore equals the oracle-weighted moment of
	$\{c^{\mathrm{aug},\mathrm{str}}_{ik}(g)\}^r$ on $\{\tau=K+1\}$.
	The conditional law of large numbers in Step~2 of the proof of
	Theorem~\ref{thm:asymptotic_normality} applies with
	$f_i=\mathbb I(i\in\mathcal I_{k,\ba,s})
	\{c^{\mathrm{aug},\mathrm{str}}_{ik}(g)\}^r$ for $r=1,2$. It remains to replace $\overline r_{\mathcal M,s,k}(g)$ by $\widehat r_{s,k}(g)$. The statistic $\widehat r_{s,k}(g)$ is the stratum-specific H\'ajek ratio of the observed variable $Y_i-\widehat m_{g,k}(H_{ik})$, which equals $r_{ik}(g)$ and is bounded by $C_Y+C_m$ on complete followers. The ratio expansion in Step~1 of the proof of Theorem~\ref{thm:asymptotic_normality}, with $Y_i(g)$ replaced by $r_{ik}(g)$, gives
	$\max_{s,k}|\widehat r_{s,k}(g)-\overline r_{\mathcal M,s,k}(g)|=O_p(N^{-1/2})$, so the replacement changes each first or second cell moment by $o_p(1)$. Hence $\widehat\sigma^2_{\mathrm{aug},g}-\sigma^2_{\mathrm{aug},g,N}=o_p(1)$, and the hypothesis on $\sigma^2_{\mathrm{aug},g,N}$ gives $\widehat\sigma^2_{\mathrm{aug},g}\to_p\sigma^2_{\mathrm{aug},g}$. Slutsky's theorem proves the studentized limit. 
	\end{proof}
    
	\textbf{Extension to cross-fitted working models.} 
	Partition $\mathcal M$ into a fixed number $F$ of folds before oracle
	randomization and write $\phi_i$ for unit $i$'s fold. Use complete
	randomization in each eligible branch-stratum-fold cell. Prespecify the
	treated count for every such cell from its initial stratum and fold sizes
	and treatment-history index. The cell sizes at later stages can be
	computed recursively from these counts because eligibility depends only
	on treatment history. Assume that the quotas can be chosen with bounded
	treatment-ratio discrepancies and with sums equal to the branch-stratum
	totals. Use fresh independent permutations across cells and stages.
	The entire assignment process in each fold is then independent of the
	other folds' processes, conditional on the constructed design and fixed
	potential quantities.
	
	In this experiment impose the cell-size and treatment-support conditions
	of Assumption~\ref{ass:variance_comparison} on the branch-stratum-fold
	cells, and the follower-support condition on the corresponding
	regime-relevant cells with probability tending to one. Use the
	fold-cell assignment probabilities in the remaining regime-following
	weights. The finite-population variances, cell moments, and
	variance sums in \eqref{eq:variance_estimator} and
	\eqref{eq:augmented_variance_estimator} are computed at the
	branch-stratum-fold level, while the H\'ajek ratios and residual centers
	still use the original strata. Each fold cell contributes its share of
	$\mathcal M$ times its Bernoulli variance factor and its within-cell
	coefficient variance. The proofs for fixed functions in parts (i) and
	(iii) apply to this experiment because the randomization arguments
	use the actual cells and the ratio expansions use the original strata.
	
	For fold $f$, let $\widehat m^{(-f)}_{g,k}$ be fitted using only units
	outside $f$, with any auxiliary fitting randomness fixed independently
	of the assignment processes. Assume the fitted functions are bounded
	by $C_m$ on the potential regime histories. Suppose there are fixed
	functions $\overline m_{g,k}$, bounded by the same constant, such that
	for each fold $f$ and decision point $k$,
	\begin{equation}
		\label{eq:aug_crossfit_condition}
		\frac{1}{|f|}\sum_{i\in f}
		\left\{
		\widehat m^{(-f)}_{g,k}(H_{ik}(g))-\overline m_{g,k}(H_{ik}(g))
		\right\}^2
		\overset{p}{\longrightarrow}0
	\end{equation}
	under this oracle design. No convergence rate is required. Denote the
	cross-fitted and fixed-function augmented estimators by
	$\widehat\mu_{\mathrm{aug}}(g;\widehat m)$ and
	$\widehat\mu_{\mathrm{aug}}(g;\overline m)$. Write
	$\delta_{ik}=\widehat m^{(-\phi_i)}_{g,k}(H_{ik}(g))
	-\overline m_{g,k}(H_{ik}(g))$ for $k\le K$ and $\delta_{i,K+1}=0$.
	
	Subtracting \eqref{eq:aug_linearization_identity} for the two sets
	of functions, the difference of the sums of the centered stage numerators
	in stratum $s$ is
	$$
	\sum_{\ell=1}^K\frac{1}{n_s}\sum_{i:\,s_i=s}
	W^{\mathrm{ref}}_{i,\ell-1}(g)\xi^{\mathrm{ref}}_{i\ell}(g)
	(A_{i\ell}-q_\ell)\{-\delta_{i\ell}+\overline\delta_{s,\ell}\},
	\qquad
	\overline\delta_{s,\ell}=\frac1{n_s}\sum_{i:\,s_i=s}\delta_{i\ell}.
	$$
	By Cauchy--Schwarz and \eqref{eq:aug_crossfit_condition},
	$\max_{s,\ell}|\overline\delta_{s,\ell}|=o_p(1)$. For each $\ell$,
	its multiplier in the display is $O_p(N^{-1/2})$ by the complete-
	randomization variance bound and the $O(N^{-1})$ rounding bound.
	For the term with $\delta_{i\ell}$, fix $f$ and condition on the
	constructed design, the auxiliary fitting randomness, and the
	outside-fold assignments. The $\delta_{i\ell}$ for $i\in f$ are
	then fixed. Independence of the full fold processes preserves the
	sequential randomization law within $f$. Splitting
	$A_{i\ell}-q_\ell$ at the fold-cell probability leaves a drift
	bounded by $C/N$. The complete-randomization variance formula and
	martingale orthogonality bound the conditional variance of the centered
	fold contribution by
	$Cn_s^{-2}\sum_{i\in f}\sum_\ell\delta_{i\ell}^2=o_p(N^{-1})$.
	Conditional Chebyshev, with its probability bound truncated at one,
	and fixed $F$, $S$, and $K$ give a total difference of $o_p(N^{-1/2})$.
	
	The denominators $\overline W_{s,k}(g)$ are common to both estimators
	and satisfy $\overline W_{s,k}(g)-1=O_p(N^{-1/2})$. For each
	$(s,k)$, the same conditional variance and rounding argument applied
	to the expansion \eqref{eq:aug_weight_expansion} with the centered
	difference of $D_{ik}$, formed from $\delta_{i,k+1}-\delta_{ik}$,
	shows that the difference of $T_{s,k}(g)$ is $o_p(N^{-1/2})$.
	All denominators are positive with probability tending to one. On
	that event, the difference of the ratio remainders is the product
	of this numerator difference and $\overline W_{s,k}(g)^{-1}-1$.
	Equation~\eqref{eq:aug_stratum_expansion} gives
	$\widehat\mu_{\mathrm{aug}}(g;\widehat m)
	-\widehat\mu_{\mathrm{aug}}(g;\overline m)=o_p(N^{-1/2})$.
	
	For the variance estimator, the two residuals differ
	among complete followers by $-\delta_{ik}$. The corresponding
	stratum center difference is their reference-weighted average.
	On the event that the stratum denominator is bounded below by
	$n_s/2$, its absolute value is at most
	$2\varepsilon^{-K}n_s^{-1}\sum_{i:\,s_i=s}|\delta_{ik}|=o_p(1)$.
	The remaining weights are uniformly bounded on the regularity event.
	Since every included fold cell has size proportional to $N$, its
	normalized weighted sums of $|\delta_{ik}|$ and $\delta_{ik}^2$ are
	bounded by constants times the corresponding full-sample averages,
	which are $o_p(1)$ by \eqref{eq:aug_crossfit_condition}. Bounded
	residuals then give an $o_p(1)$ difference in each first and second
	cell moment and in the resulting variance estimator. If the
	fold-cell variance estimator for $\overline m$ has a positive
	deterministic limit as in part (iii), Slutsky's theorem transfers
	the fixed-function studentized limit to the cross-fitted estimator.
	The root-$N$ consistency in part (i) transfers by the same
	estimator comparison.
	
	\subsection{Stopped treatment decisions}
	\label{app:stopped_decisions}
	
	The displayed formulas assume a treatment decision at each of the $K$
	stages. They extend to absorbing stopping rules as follows. Eligibility
	$J_k(H_k)$ is determined by the preceding treatment history, so it is
	constant within a treatment-history branch, and remains zero after stopping.
	Set $A_k=g_k(H_k)=0$ at an ineligible stage, and define the stagewise
	reference-weight multiplier by
	$$
	B_{ik}^{\mathrm{ref}}(g)=
	\begin{cases}
		\mathbb I\{A_{ik}=g_k(H_{ik})\}/
		\{q_k^{g_k(H_{ik})}(1-q_k)^{1-g_k(H_{ik})}\},&J_k(H_{ik})=1,\\
		1,&J_k(H_{ik})=0.
	\end{cases}
	$$
	Thus $W_{i,k}^{\mathrm{ref}}(g)=\prod_{\ell=1}^k
	B_{i\ell}^{\mathrm{ref}}(g)$. Define the oracle-stratified multiplier
	analogously, replacing $q_k$ by $p_{ik}^{\mathrm{str}}$ only at
	eligible decisions. At ineligible decisions set
	$e_{ik}^{\mathrm{ref}}(g)=e_{ik}^{\mathrm{str}}(g)=1$,
	$p_{ik}^{\mathrm{unstr}}=p_{ik}^{\mathrm{str}}=0$, and
	$\xi_{ik}^{\mathrm{ref}}(g)=\xi_{ik}^{\mathrm{str}}(g)=0$.
	Also set $\zeta_{g,k}=0$ at an ineligible stage.
	All reference and remaining-weight products then include a factor of one at
	stopped stages, and the linearized coefficients and assignment-randomization
	increments at those stages are zero. Treatment-ratio and covariate balance
	constraints, two-arm support checks, and branch-stratum variance sums concern
	eligible branches only. Complete regime-follower counts still include units
	whose regime-assigned treatment path has stopped.
	
	The backward functions are defined by the same recursion, with the padded
	treatment deterministic at a stopped stage and subsequent outcomes generated
	without further intervention. Unavailable covariate entries after stopping
	may be assigned fixed placeholders so that the feature representation remains
	defined. Importantly, a sequential outcome residual
	$m_{g,k+1}(H_{k+1})-m_{g,k}(H_k)$ need not vanish at a stopped stage:
	only the assignment-randomization increment vanishes.
	
	To verify the extension of the proofs, observe that the stagewise weight
	identity at an eligible decision is unchanged, whereas at an ineligible
	decision
	$$
	B_{ik}^{\mathrm{ref}}(g)-1
	=\xi_{ik}^{\mathrm{ref}}(g)(A_{ik}-q_k)=0.
	$$
	The add-and-subtract and telescoping identities in
	Appendix~\ref{app:proof_overall_bias_consistency} therefore remain valid,
	including their sequential residual terms. In the oracle experiment there
	are no permutation exposures at ineligible stages. The concentration and
	predictable-variation arguments in Appendix~\ref{app:proof_variance} apply
	to the remaining eligible cells, and the remaining-weight martingale argument in
	Appendix~\ref{app:proof_asymptotic_normality} uses a unit multiplier at
	each stopped stage. With the regularity conditions imposed on eligible
	cells, all bounds and normal limits are unchanged. The bridge
	\eqref{eq:finite_population_target_bridge} is an algebraic identity for the specified potential features and
	also remains unchanged.
	
	For the grade-retention application, $J_1=1$ and $J_2=1-A_1$.
	A student retained at the first decision completes the regime if that
	retention agrees with the regime’s first decision, and its reference weight has
	only the first-stage inverse-probability factor. There is no second-stage
	factor for that student, and only the $A_1=0$ branch contributes to the
	second-stage assignment variance.

\end{document}